\documentclass[11pt,letterpaper,reqno]{amsart}
\usepackage[T1]{fontenc}
\usepackage[nomath]{lmodern}
\usepackage[letterpaper,margin=1in]{geometry}
\usepackage{amsmath,amssymb,booktabs,graphicx}
\usepackage{microtype}
\usepackage{placeins,needspace}
\usepackage{xcolor}

\usepackage{tikz}
\usetikzlibrary{arrows.meta}
\definecolor{PhaseTeal}{HTML}{006C69}
\definecolor{InkSlate}{HTML}{40586C}
\definecolor{MethodBlue}{HTML}{154E91}
\definecolor{GainOrange}{HTML}{B43F12}
\newcommand{\OurMethod}[1]{{\color{MethodBlue}\bfseries\boldmath #1}}
\newcommand{\Gain}[1]{{\color{GainOrange}\bfseries\boldmath #1}}
\newcommand{\MetricDown}{\ensuremath{{\downarrow}}}
\newcommand{\MetricUp}{\ensuremath{{\uparrow}}}
\makeatletter
\def\@captionfont{\normalfont\small}
\makeatother
\usepackage[hidelinks]{hyperref}
\hypersetup{pdftitle={Measurement Limits and a Segal-Bargmann Framework for Bosonic State Tomography},pdfauthor={Jie Xu}}
\newtheorem*{envelopelemma}{Lemma}
\newtheorem{theorem}{Theorem}

\newtheorem{prop}[theorem]{Proposition}

\allowdisplaybreaks[1]
\newcommand{\ket}[1]{\lvert #1\rangle}
\newcommand{\bra}[1]{\langle #1\rvert}
\newcommand{\Tr}{\operatorname{tr}}
\newcommand{\E}{\mathbb E}
\newcommand{\R}{\mathbb R}
\newcommand{\C}{\mathbb C}
\newcommand{\cB}{\mathcal B}

\newcommand{\dd}{\,\mathrm d}
\newcommand{\norm}[1]{\lVert #1\rVert}

\newcommand{\arx}[1]{\href{https://arxiv.org/abs/#1}{arXiv:#1}}
\newcommand{\paperdoi}[1]{\href{https://doi.org/#1}{doi:\nolinkurl{#1}}}

\title[Bosonic State Tomography]{Measurement Limits and a Segal-Bargmann Framework\\
for Bosonic State Tomography}
\author{Jie Xu}
\newcommand{\AuthorDepartment}{Department of Technology, Operations, and Statistics, Stern School of Business}
\newcommand{\AuthorInstitution}{New York University, New York, NY 10012, USA}
\newcommand{\AuthorEmail}{jx479@nyu.edu}
\makeatletter
\renewcommand{\@setauthors}{%
  \par\vskip 10pt
  \begingroup
    \centering
    {\normalsize\scshape\authors\par}
    \vskip 3pt
    \footnotesize
    \AuthorDepartment\par
    \AuthorInstitution\par
    \href{mailto:\AuthorEmail}{\texttt{\AuthorEmail}}\par
  \endgroup
  \vskip 1pt
}
\makeatother
\date{}
\begin{document}
\raggedbottom
\begin{abstract}
A bosonic quantum memory can preserve the populations of a logical qubit
while losing the relative phase of a superposition. This loss of coherence
reduces the visibility of interference fringes in the Wigner function.
We determine how many copies of the dephased state are needed to
estimate its fidelity to the initial superposition. We also study
when parity measurements uniquely determine fidelity and derive a
sharp stability bound relating infidelity to deviations from the
target expectation values. To reconstruct bosonic states and their
Wigner functions from sparse parity scans subject to shot noise,
we develop a tiered Segal-Bargmann (SB) framework. A central question
is how to encode quantum coherence in a finite-dimensional analytic
representation suitable for machine learning.

For the initial state $(\ket0+\ket n)/\sqrt2$ with known $n$ and real
coherence after dephasing, we derive matching upper and lower bounds
on the number of copies required by three measurement protocols.
At fixed worst-case root mean square error (RMSE) $0<\delta<1/4$,
displaced parity requires $\Theta(n^{1/2})$ copies. A detector that
resolves photon numbers through $\lfloor n/4\rfloor$ requires
$\Theta(n^{1/4})$ copies if it records only whether the count belongs
to a chosen set and $\Theta((n/\log n)^{1/4})$ if it records every
resolved count.
For two modes at finite cutoff, joint parity on one real displacement
plane uniquely identifies each number state. Yet with at least three
levels per mode, only the highest joint number state has a fidelity
determined by that scan for every pure input.

The SB state estimator learns a regularization weight for each Fock
amplitude from angular moments of an estimated wave function and its
first covariant derivative. At cutoff $d\ge3$,
$2d-3$ angular moments are necessary and sufficient for local recovery
of almost every pure state up to global phase and rotation.
With the regressor and classifier
fixed after training on shallow circuits, fidelity exceeds $0.98$
in 895 of 900 simulations of deeper circuits, cat states and
Haar-random states. On 600 additional simulated cat states, a restart based
on the observed residual reduces the number of failures at this
threshold from nine to three. For grid states we quantify the
interference lost by omitting intermediate peaks or imposing
reflection symmetry. On ten digitized experimental scans, the SB
Wigner estimator uses 729 of 6,561 sites per scan and reduces RMSE
at the remaining sites by $44\%$ relative to published neural
network predictions.
\end{abstract}
\maketitle
% Omit one extra line between the abstract and the first section.
\vspace{-\baselineskip}
\section{Introduction}\label{sec:intro}
A quantum memory must preserve the relative phase of a superposition.
Complete dephasing leaves the populations unchanged but makes the
states $(\ket{0_L}\pm\ket{1_L})/\sqrt2$ indistinguishable~\cite{preskill}.
Bosonic codes protect a qubit against photon loss or small displacements
by encoding it in a single oscillator~\cite{gkp,ofek}. In microwave
cavities, active error correction has extended storage beyond the
lifetime of the best passive encoding for qubits~\cite{sivak} and for
three- and four-level systems~\cite{brock}. To measure this lifetime,
one tracks the decay of fidelity to the initial state. For a dephased
superposition of the vacuum and a number state, we determine how many
copies are needed to estimate fidelity at a given precision under
three measurement protocols. With unknown populations, we ask
whether a scan of photon-number parity determines the fidelity and
how to bound it from noisy data. To reconstruct the state or its Wigner
function from sparse scans, we combine a tiered Segal-Bargmann (SB)
representation with machine learning and test how well the estimators
generalize to new states.

The relative phase appears in the interference pattern of the Wigner
function $W$. For instance, photon loss reduces the fringe visibility
of a Schr\"odinger cat state~\cite{vlastakis}. Optical homodyne tomography
recovers $W$ from line integrals~\cite{vogel,smithey,lvovsky}.

After displacement by $-\beta$, the mean photon-number parity is
$\pi W(\beta)/2$~\mbox{\cite{wigner,royer,banas,ld}}. Parity measurements
in optics~\cite{banexp}, cavities~\cite{vlastakis,bertet} and trapped
ions~\cite{jeon} sample $W$ directly and can distinguish gate errors in
different logical subspaces~\cite{roygate}. Since parity records only
whether the count is even or odd, an increase in the two-photon
probability and an equal decrease in the vacuum probability cancel.
Photon counting resolves both changes. Inversion formulas~\cite{kiukas} and optimized
displacements~\cite{shen} allow reconstruction from selected excitation
numbers~\cite{orens}. Nehra et al.~\cite{nehra} estimated overlaps with
coherent probes from photon counts at a beam splitter output.
Curtis et al.~\cite{curtis} resolved counts from 0 to 15. To study
how detector resolution affects the cost of distinguishing opposite
phases, we let the detector report counts up to $K$ individually
and only the event $k>K$ for higher counts.

The cost of full tomography depends on rank, energy and
Gaussianity~\cite{compressed,mele,chen}. Other protocols predict
several observables from one data set~\cite{shadows,becker,gandhari,wu}
or estimate fidelity directly~\cite{flammia,aolita,chabaud}. Fawzi, Oufkir and
Salzmann~\cite{fawzi} obtained minimax bounds for fidelity estimation
with binary measurements. We compare one bit per shot with the full
count record at fixed detector resolution.

\begin{figure}[!t]
\centering
\begin{tikzpicture}[x=1pt,y=1pt,
 every node/.style={align=center,inner sep=0pt,outer sep=0pt,font=\footnotesize},
 title/.style={font=\footnotesize\bfseries,text=MethodBlue},
 arr/.style={draw=InkSlate,line width=.6pt,-{Stealth[length=3.6pt,width=4pt]}},
 box/.style={draw=InkSlate!42,fill=InkSlate!3,line width=.43pt,rounded corners=2pt}]
\draw[InkSlate,line width=.6pt](0,115)--(459,115);
\foreach \x/\n in {52/Encoder,219/Latent representation,396/Decoder}
  \node[title] at (\x,104){\n};
\draw[box](0,24)rectangle(104,93);
\node at(52,80){Parity means $y_i$};
\draw[arr] (52,72)--(52,62);
\node at(52,43){Initial amplitudes\\[3pt]$\tilde c_0,\ldots,\tilde c_{d-1}$};
\draw[arr](104,58)--(120,58);
\draw[box,draw=MethodBlue!36,fill=MethodBlue!4](120,24)rectangle(318,93);
\node at (219,80){$f(z)=\sum_j \tilde c_j z^j/\sqrt{j!}$};
\begin{scope}[shift={(147,49)}]
 \foreach \r in {6,12,18}{
  \draw[MethodBlue!38,line width=.45pt] (0,0) circle(\r pt);
  \foreach \ang in {0,30,...,330}{\fill[MethodBlue] (\ang:\r pt) circle(.78pt);}}
 \draw[MethodBlue!85,line width=.48pt] (0,0)--(30:18pt);
 \fill[GainOrange] (30:18pt) circle(1.7pt);
\end{scope}
\node at (242,61){Values and first derivatives};
\draw[arr] (242,55)--(242,47);
\node at (242,36){Angular moments $E_\ell,Q_\ell$};
\draw[arr](318,58)--(334,58);
\draw[box](334,24)rectangle(459,93);
\node at (396.5,79) {Learned penalties $\omega_j$};
\draw[arr](396.5,71)--(396.5,63);
\node at (396.5,51) {Parity likelihood\\update};
\draw[arr](396.5,42)--(396.5,36);
\node at (396.5,30) {$\hat c\ \longmapsto\ \hat\rho,\,\widehat W$};
\draw[arr,rounded corners=3pt,draw=MethodBlue](10,80)--(6,80)--(6,9)--(452,9)--(452,52)--(441,52);
\node[fill=white,inner xsep=6pt,text=MethodBlue] at (219,9) {Measured parities};
\end{tikzpicture}
\caption{The tiered Segal-Bargmann (SB) state estimator. In the machine
learning step, a gradient-boosted regressor uses angular moments of
the estimated wave function and its first covariant derivative to set a penalty
for each Fock amplitude. The encoder and decoder use the same parity scan.}
\label{fig:overview}
\end{figure}
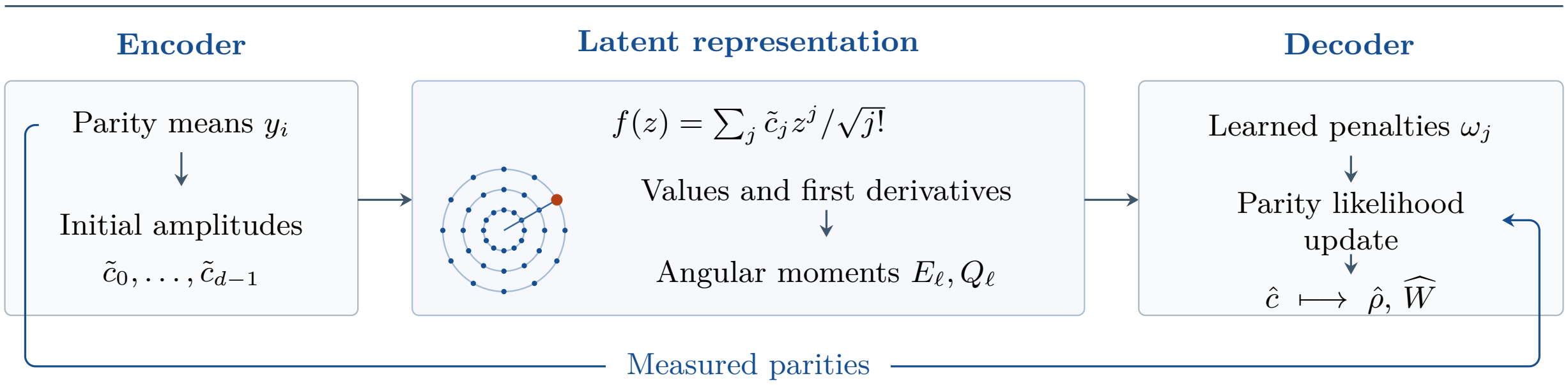

Motivated by experiments on number-state superpositions~\cite{mccormick},
we consider $(\ket0+\ket n)/\sqrt2$ with known $n$ and real coherence
after dephasing. At fixed precision, displaced parity requires
$\Theta(n^{1/2})$ copies. At $K=\lfloor n/4\rfloor$, we select counts
whose probabilities change in the same direction as the coherence
varies. Recording whether the count belongs to this set takes one bit
and reduces the cost to $\Theta(n^{1/4})$ copies. The full record
reduces it to $\Theta((n/\log n)^{1/4})$. All three rates are optimal
(Theorem~\ref{compare}). If $K$ falls below $n/4$ by a fixed fraction
of $n$, distinguishing opposite phases requires exponentially many
copies even with adaptive displacements (Theorem~\ref{transition}).

For $n=64$ and 1,000 copies, recording whether the count is 12, 14
or 16 gives a worst-case fidelity RMSE of $0.05094$, below the
$0.06274$ lower bound for adaptive parity (Table~\ref{tab:masks}
and Appendix~\ref{app:64}). Here the minimax mean squared error for $W$ on the full plane
is twice that for fidelity (Sec.~\ref{sec:bridge}).

Identifying a target and estimating fidelity to it are distinct
tasks~\cite{chenUnique,baldwin,karuvade}. At finite cutoff, joint parity
on one real plane uniquely identifies $\ket{1,1}$. Yet two other pure
states with identical scans have fidelities $0.05$ and $0.80$ to
$\ket{1,1}$ (Theorem~\ref{thm:plane} and Fig.~\ref{fig:plane}).
We study how the cutoff affects fidelity bounds on two trapped-ion scans
from Jeon et al.'s Zenodo dataset~\cite{jeon,iondata} (Sec.~\ref{sec:ion}).
For general observables we derive a sharp infidelity bound
(Theorem~\ref{thm:witness}). At 3,000 shots per setting, an independent
test of the optimal observable certifies positive fidelity on 59 of 60
simulated circuits, compared with six for the full residual
(Sec.~\ref{sec:posterior}).

The \emph{tiered SB state estimator} reconstructs nearly pure states
(Fig.~\ref{fig:overview}). The \emph{SB Wigner estimator} reconstructs
$W$ directly, even for mixed states, with lower errors in all four
comparisons in Fig.~\ref{fig:highlights}. On the grid states of Sivak
et al.~\cite{sivak}, it reduces RMSE at unmeasured sites relative to the
deep neural network (DNN) of Tang et al.~\cite{tang} by $62\%$ on one
scan and $44\%$ on average over ten others. On the full resonator scan
of Ahmed et al.~\cite{ahmed,data}, mean absolute error is $19\%$ lower
than for QST-CGAN and integrated absolute error is about $17\%$ lower
than for QST-WFlow~\cite{dugan}.

For state reconstruction, maximum likelihood and convex optimization
impose positivity on the density matrix~\cite{ml,max,liopt}.
Neural estimators represent wave functions~\cite{review,torlai,tiunov},
reconstruct density matrices from partial scans with conditional
generative adversarial networks (QST-CGAN)~\cite{ahmed,optical},
or predict populations~\cite{hsieh}, fidelity and Wigner
negativity~\cite{gao}. Nonparametric methods estimate phase-space
distributions directly~\cite{markovich,orlov}. Tang et al.~\cite{tang}
used Laguerre and Gabor regression for
sparse state representations and a DNN for grid states. Dugan et al.~\cite{dugan} used a
normalizing flow for the Husimi $Q$ function~\cite{husimi} and a
weighted difference of densities for $W$ (QST-WFlow).
Usova et al.~\cite{usova} used variation among estimates to
select further measurements.

To learn from sparse, noisy parity data, we seek a finite-dimensional
analytic representation that preserves information about coherence.
We study which relative phases can be recovered from features that
are invariant under rotations of the state.

% Percentages use the unrounded entries in the companion CSV files.
\begin{figure}[!t]
\centering
\begin{tikzpicture}[
 x=1pt,y=1pt,
 every node/.style={inner sep=0pt,outer sep=0pt,font=\footnotesize},
 leftcol/.style={anchor=west},
 hdr/.style={font=\footnotesize\bfseries},
 group/.style={font=\footnotesize\itshape,text=InkSlate,anchor=west},
 thinrule/.style={draw=InkSlate!40,line width=.35pt}]
\draw[InkSlate,line width=.65pt] (0,132)--(459,132);
\node[hdr,leftcol] at (4,121) {Reference method};
\node[hdr] at (154,121) {Error};
\node[hdr] at (213,121) {Reference};
\node[hdr,text=MethodBlue] at (281,121) {SB};
\node[hdr] at (390,121) {Error reduction};
\draw[thinrule] (0,111)--(459,111);
\node[group] at (4,101) {Logical grid states, prediction at withheld sites};
\node[group] at (4,47) {Resonator, two comparisons of the same full-scan estimate};
\draw[thinrule] (0,58)--(459,58);
% The common x scale is 1.28 pt per percentage point.
\foreach \y/\a/\b/\gain/\txt in {
  85/0.0467/0.0179/61.67/{62\%},
  69/0.0465/0.0259/44.19/{44\%},
  30/0.0195/0.0158/18.96/{19\%},
  13/{\simeq 0.242}/0.202/16.70/{\ensuremath{\simeq}17\%}}{
  \node[anchor=east] at (233,\y) {$\a$};
  \node[text=MethodBlue,font=\footnotesize\boldmath,anchor=east] at (300,\y) {$\b$};
  \fill[GainOrange!9] (322,\y-3.4) rectangle (405.2,\y+3.4);
  \fill[GainOrange!86] (322,\y-3.4) rectangle ({322+1.28*\gain},\y+3.4);
  \node[anchor=east,text=GainOrange,font=\footnotesize\bfseries] at (455,\y) {\txt};
}
\node[leftcol] at (4,85) {DNN, one scan~\cite{tang}};
\node[leftcol] at (4,69) {DNN, ten scans~\cite{tang}};
\node[leftcol] at (4,30) {QST-CGAN~\cite{ahmed,data}};
\node[leftcol] at (4,13) {QST-WFlow~\cite{dugan}};
\node at (154,85) {RMSE};
\node at (154,69) {RMSE};
\node at (154,30) {MAE};
\node at (154,13) {$L^1_{\rm disk}$};
\draw[InkSlate,line width=.65pt] (0,2)--(459,2);
\end{tikzpicture}
\caption{SB Wigner reconstruction. We digitized the grid-state measurements
of Sivak et al.~\cite{sivak} and the DNN predictions from Figs.~8 and 14 of
Tang et al.~\cite{tang} (v1). Both resonator comparisons use all 4,281
sites in Fig.~4 of Ahmed et al.~\cite{ahmed}. Their GitHub repository
provides the scan and QST-CGAN training log~\cite{data}. We digitized
the final QST-WFlow error from Fig.~3 of Dugan et al.~\cite{dugan} (v1).}
\label{fig:highlights}
\end{figure}
% Source values and interval endpoints are in intro_transfer.csv.
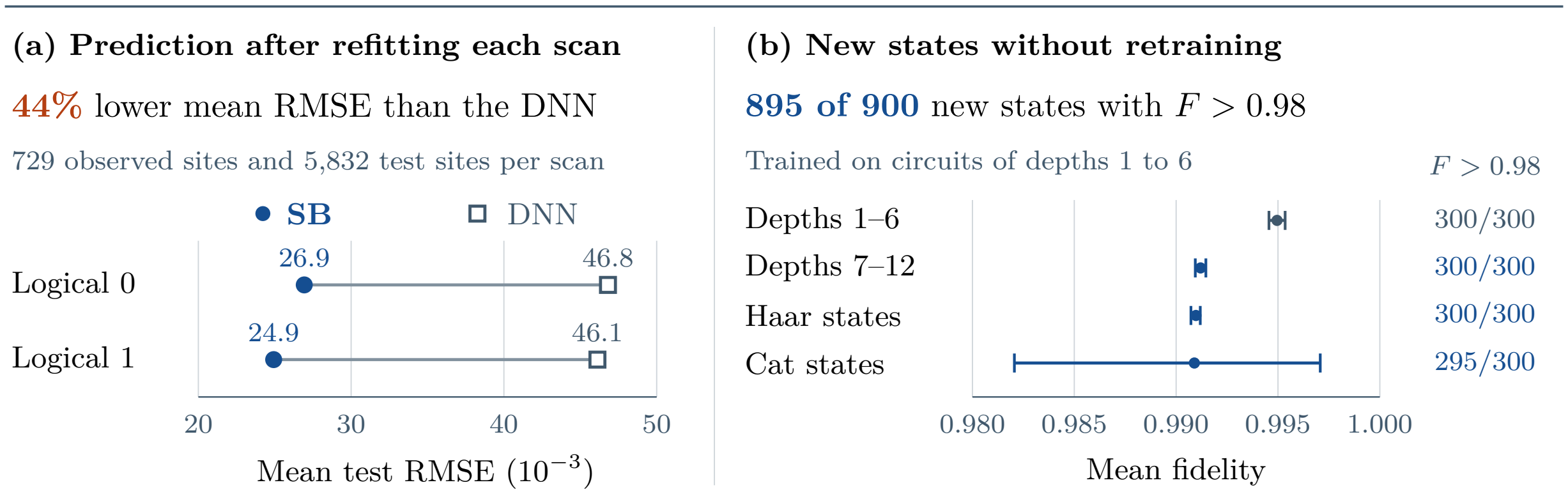
\begin{figure}[!b]
\centering
\begin{tikzpicture}[x=1pt,y=1pt,every node/.style={inner sep=0pt,outer sep=0pt,font=\footnotesize},
  axis/.style={draw=InkSlate,line width=.43pt},
  guide/.style={draw=InkSlate!25,line width=.35pt},
  hd/.style={anchor=west,font=\bfseries\footnotesize},
  ticks/.style={font=\scriptsize,text=InkSlate}]
\path[use as bounding box] (0,0) rectangle (459,145);
\draw[InkSlate,line width=.65pt] (0,144)--(459,144);
\node[hd] at (2,132) {(a) Prediction after refitting each scan};
\node[hd] at (218,132) {(b) New states without retraining};
\node[anchor=west,font=\small] at (2,115)
  {{\color{GainOrange}\bfseries 44\%} lower mean RMSE than the DNN};
\node[anchor=west,font=\small] at (218,115)
  {{\color{MethodBlue}\bfseries 895 of 900} new states with $F>0.98$};
\node[ticks,anchor=west] at (2,98) {729 observed sites and 5,832 test sites per scan};
\node[ticks,anchor=west] at (218,98) {Trained on circuits of depths 1 to 6};
\draw[guide] (209,3)--(209,138);
\foreach \x/\tick in {57/20,102/30,147/40,192/50}{
 \draw[guide] (\x,29)--(\x,75);
 \node[ticks] at (\x,21) {\tick};
}
\draw[axis] (57,29)--(192,29);
\fill[MethodBlue] (76,83) circle(2.2);
\node[anchor=west,text=MethodBlue,font=\footnotesize\bfseries] at (83,83) {SB};
\draw[InkSlate,line width=.9pt] (137,80.8) rectangle (141.4,85.2);
\node[anchor=west,text=InkSlate] at (148,83) {DNN};
\foreach \y/\bit/\a/\b in {62/0/26.9317/46.8109,40/1/24.9295/46.1209}{
  \pgfmathsetmacro{\xa}{57+4.5*(\a-20)}
  \pgfmathsetmacro{\xb}{57+4.5*(\b-20)}
  \node[anchor=west] at (2,\y) {Logical \bit};
  \draw[InkSlate!66,line width=.9pt] (\xa,\y)--(\xb,\y);
  \fill[MethodBlue] (\xa,\y) circle (2.5);
  \draw[InkSlate,fill=white,line width=.9pt] (\xb-2.2,\y-2.2) rectangle (\xb+2.2,\y+2.2);
  \node[ticks,text=MethodBlue] at (\xa,\y+8) {\pgfmathprintnumber[fixed,precision=1,fixed zerofill]{\a}};
  \node[ticks] at (\xb,\y+8) {\pgfmathprintnumber[fixed,precision=1,fixed zerofill]{\b}};
}
\node at (124,7) {Mean test RMSE ($10^{-3}$)};
\foreach \x/\tick in {285/0.980,315/0.985,345/0.990,375/0.995,405/1.000}{
  \draw[guide] (\x,29)--(\x,87);
  \node[ticks] at (\x,21) {\tick};
}
\draw[axis] (285,29)--(405,29);
\node[ticks] at (436,97) {$F>0.98$};
\foreach \y/\lbl/\lo/\avg/\hi/\col/\num in {
  81/{Depths 1--6}/0.9945596/0.9949531/0.9953422/InkSlate/300,
  67/{Depths 7--12}/0.9909354/0.9911969/0.9914568/MethodBlue/300,
  53/{Haar states}/0.9907301/0.9909600/0.9911841/MethodBlue/300,
  39/{Cat states}/0.9820594/0.9908849/0.9970759/MethodBlue/295}{
  \node[anchor=west] at (218,\y) {\lbl};
  \draw[\col,line width=.9pt] ({285+6000*(\lo-.98)},\y)--({285+6000*(\hi-.98)},\y);
  \foreach \t in {\lo,\hi}
     \draw[\col,line width=.8pt] ({285+6000*(\t-.98)},\y-2.8)--({285+6000*(\t-.98)},\y+2.8);
  \fill[\col] ({285+6000*(\avg-.98)},\y) circle (1.65);
  \node[text=\col,font=\scriptsize] at (436,\y) {\num/300};
}
\node at (345,7) {Mean fidelity};
\end{tikzpicture}
\caption{Generalization of the two SB estimators. (a) Mean test RMSE
over five scans per logical state~\cite{sivak}, digitized from Fig.~14
of Tang et al.~\cite{tang} (v1). We estimate the lattice separately
for each scan. (b) Mean fidelity and $95\%$ bootstrap intervals for
300 states per group in our simulations (Sec.~\ref{sec:transfer}).
The learned parameters are fixed. The gray group follows the training
distribution. The three blue groups contain 900 new states.
The lowest cat-state fidelity is $0.158$.}
\label{fig:transfer}
\end{figure}

For the state estimator we adapt the encoder and decoder of
Ref.~\cite{xu} to parity data. The encoder represents an initial
estimate of the wave function by an entire function in Bargmann-Fock
space. Its zeros have been used for neural classification~\cite{zeros}.
Its Gaussian-normalized values and first covariant derivatives give
the displaced vacuum and one-photon amplitudes~\cite{segal,bargmann,stellar,holomorphic}.
We evaluate both on circles chosen independently of the scan.

A rotation of the state shifts the interference pattern around each
circle. Averaging the vacuum probability over the circle removes all
phase dependence, but averaging its square preserves interference
between products of Fock amplitudes. We use these angular moments
to learn a penalty for each Fock coefficient. The decoder uses the
measured parities to estimate the phases in the laboratory frame.

The precision of the initial estimate depends on the number of copies.
We next determine which relative phases of this estimate can be
recovered after angular averaging. At cutoff $d\ge3$, $2d-3$ real moments
suffice for local recovery of almost every pure state up to global
phase and rotation. This equals the number of independent real
parameters. Two further moments on a suitable circle give global
recovery up to these symmetries and conjugation
(Theorem~\ref{thm:moments}).

A single fourth moment of the derivative can distinguish two
orthogonal states whose vacuum amplitudes have identical second
and fourth moments on every circle [Eq.~\eqref{eq:distinguish}].
In simulations, replacing 30 of 60 vacuum fourth moments with
derivative fourth moments improves local sensitivity to relative
phase for all 300 Haar-random states tested (Sec.~\ref{sec:phasecontrol}).

For direct Wigner reconstruction we expand $W$ in Hermite functions,
which correspond to monomials in the two-variable SB representation.
We quantify the interference lost by imposing reflection symmetry
or omitting peaks halfway between lattice sites (Theorem~\ref{thm:comb}).
Omitting these peaks increases mean RMSE more than sixfold on 128
simulated equal-weight superpositions (Table~\ref{tab:gabl}).

Figure~\ref{fig:transfer}(a) compares predictions for the two logical
basis states over 0 to 800 cycles of error correction in the experiment
of Sivak et al.~\cite{sivak}. We digitized the ten scans and DNN
predictions in Fig.~14 of Tang et al.~\cite{tang}. We estimate the
lattice separately for each scan using one ninth of the sites.
At the remaining sites, the SB estimate has lower RMSE than the
DNN on every scan, with a $44\%$ reduction in mean RMSE.

On 1,800 simulated shallow circuits, learned penalties reduce mean
Wigner RMSE by $26\%$ relative to fixed penalties (Sec.~\ref{sec:penalty}).
Figure~\ref{fig:transfer}(b) shows how well the trained state
estimator generalizes to new preparations. We train the regressor and classifier
only on shallow circuits and keep both fixed as we estimate each new
state from its own scan. Fidelity exceeds $0.98$ in 895 of 900
simulations of deeper circuits, cat states and Haar-random states
(Sec.~\ref{sec:transfer}).

Sections~\ref{sec:form} and~\ref{sec:counts} introduce the measurement
model and establish the bounds on precision. Sections~\ref{sec:learn}
and~\ref{sec:gkp} develop the SB estimators. We present the experiments
in Sec.~\ref{sec:num} and discuss their implications in Sec.~\ref{sec:discussion}.
Proofs and numerical details appear in the appendices.

\setlength{\abovedisplayskip}{6pt plus 2pt minus 2pt}
\setlength{\belowdisplayskip}{6pt plus 2pt minus 2pt}
\section{Mathematical formulation}\label{sec:form}
In this section we introduce the Segal-Bargmann representation of
a bosonic wave function, in which the amplitude for detecting $k$
photons after a displacement is a normalized covariant derivative
of order $k$. This identity relates the photon counts used to
measure coherence to the complex probes used in reconstruction.
For direct estimation of the Wigner function we apply the same
transform to both phase-space coordinates (Sec.~\ref{sec:gkp}).

\subsection{States and measurements}
Write $\ket\psi=\sum_j c_j\ket j$ and $f_\psi(z)=\sum_j c_j z^j/\sqrt{j!}$.
The monomials $z^j/\sqrt{j!}$ form an orthonormal basis in Bargmann-Fock space~\cite{bargmann,xu} with Gaussian measure
$e^{-|z|^2}\dd A(z)/\pi$, where $\dd A$ denotes area.
The annihilation and creation operators $\hat a$ and $\hat a^\dagger$
act by differentiation and multiplication by $z$, respectively.
Set $D(\beta)=\exp(\beta\hat a^\dagger-\bar\beta\hat a)$.
For $u=\bar\beta$, the displacement $D(-\beta)$ takes $f(w)$ to
$e^{-|u|^2/2-\bar u w}f(w+u)$. The coefficient of $w^k/\sqrt{k!}$
is the normalized covariant derivative
\begin{equation}\label{jet}
 j_k(u)f=\bra{k}D(-\beta)\ket f
 =\frac{e^{-|u|^2/2}}{\sqrt{k!}}(\partial_u-\bar u)^kf(u).
\end{equation}
In the position representation, $j_k(u)f$ is the overlap with a
displaced Hermite function. At $k=0$ this is the Gaussian-windowed
Gabor transform up to the choice of coordinates and phase
convention~\cite{abreu}. For a state $\rho$, the count probabilities
are $p_k(u)=j_k(u)\rho j_k(u)^*$.
A detector with photon-number resolution $K$ has $K+2$ possible
outcomes, namely $0,\ldots,K$ and the event $k>K$ (overflow).
For binary readout we select a set of counts
$\mathcal S\subseteq\{0,\ldots,K\}$ (the mask) and record
$\mathbf 1_{\{k\in\mathcal S\}}$. Displaced parity
$A(\beta)=D(2\beta)\Pi$, with $\Pi=(-1)^{\hat a^\dagger\hat a}$,
reports $(-1)^k$ for all $k$. We form the observables before truncating
the number basis. 
At cutoff $d$ we compress them to
the span of $\ket0,\ldots,\ket{d-1}$.

For the readouts in Sec.~\ref{sec:counts}, the argument of
$j_k$ in \eqref{jet} specifies the displacement applied in the
laboratory. In Sec.~\ref{sec:learn} we evaluate
$j_0$ and $j_1$ on a wave function estimated from a fixed parity
scan. These evaluations are virtual probes. Their locations can
be varied without additional shots, and all their values depend
on the same measured data.

\subsection{Two representations and their errors}
The Wigner function of a state $\rho$ is
$W_\rho(\beta)=(2/\pi)\Tr[\rho A(\beta)]$.
For $[\hat x,\hat p]=i$ set $\beta=(x+ip)/\sqrt2$ and $W(x,p)=W(\beta)$,
so $\dd^2\beta=\dd x\,\dd p/2$. We use the cross Wigner function
$W_{f,g}(x,p)=\pi^{-1}\int_{\R}e^{-ipy}f(x+y/2)\overline{g(x-y/2)}\,\dd y$
for $f,g\in L^2(\R)$ and write $W_\psi=W_{\psi,\psi}$.

The field norm
$\norm H_W^2=(\pi/2)\int_{\R^2}|H(x,p)|^2\dd x\,\dd p$
makes the Wigner map an isometry for the Hilbert-Schmidt norm.
Expanding $W_\rho$ in Hermite functions of $x,p$ gives the coefficients
of its two-variable Segal-Bargmann transform $\cB_2W_\rho$.
The one-variable function $f_\psi$ instead represents $\ket\psi$.
An arbitrary field estimate need not correspond to a positive operator.

For a pure target $P=\ket\psi\bra\psi$ we use the fidelity
$F_P(\rho)=\Tr(P\rho)$. For two density matrices we use the squared
Uhlmann fidelity $F(\rho,\sigma)=\|\sqrt{\rho}\sqrt{\sigma}\|_1^2$,
where $\|\cdot\|_1$ is the trace norm.
On a set $T$ of test sites, let $U_i$ denote the prediction and
$Y_i$ the measured mean or, in simulations, the exact value.
With $\langle U,Y\rangle_T=|T|^{-1}\sum_{i\in T}U_iY_i$ and
$\|U\|_T^2=\langle U,U\rangle_T$, we report
$\mathrm{RMSE}_T=\|U-Y\|_T$ and
$\mathrm{MAE}_T=|T|^{-1}\sum_{i\in T}|U_i-Y_i|$, averaged over states.
The cosine similarity $C_T=\langle U,Y\rangle_T/(\|U\|_T\|Y\|_T)$
measures agreement in shape. For comparison with Tang et al.~\cite{tang}
we also compute their overlap $G$ on a uniform grid $T$.
Dividing by the overlap of the reference with itself gives the
least-squares slope $R_T$ of $U$ on $Y$ through the origin,
\begin{equation}\label{eq:grid}
 G(U,Y)=\tfrac{\pi}{2}\,\Delta x\,\Delta p\sum_{i\in T}U_iY_i ,
 \qquad
 R_T=\frac{\langle U,Y\rangle_T}{\|Y\|_T^2}=\frac{G(U,Y)}{G(Y,Y)} .
\end{equation}
A larger overlap can therefore result from an overestimate of the
amplitude. For example, $U=2Y$ gives $C_T=1$ and twice the overlap of
the exact prediction, but $R_T=2$ instead of $1$.

\section{Measurement complexity, identifiability and stability}\label{sec:counts}
In this section we compare three readouts for a state with one
unknown coherence. We first determine the photon-count resolution
needed to distinguish opposite phases and then the cost of estimating
fidelity and Wigner interference at fixed precision. Finally we allow
arbitrary populations and ask when a parity scan can certify fidelity.

\subsection{Photon counting at finite resolution}
At cutoff $d$, probabilities of counts $0,\ldots,K$ on $R$ generic
circles with $2d-1$ equally spaced angles each determine the full
state exactly when $R(K+1)\ge d-1$ (Proposition~\ref{rings}).
Even when the probabilities determine a coherence uniquely,
resolving its effect above shot noise can require exponentially many
copies.

For known $n\ge1$ and real $c\in[-1,1]$, consider
\begin{equation}\label{family}
 \rho_c=\tfrac12\big(\ket0\bra0+\ket n\bra n+c\ket0\bra n+c\ket n\bra0\big),
 \qquad F_c=(1+c)/2 .
\end{equation}
Here $F_c$ is the fidelity to $(\ket0+\ket n)/\sqrt2$.
Write $u=\sqrt t\,e^{i\theta}$, $v_k=j_k(\sqrt t)\ket0$
and $b_k=j_k(\sqrt t)\ket n$. Then
$p_k(u)=(v_k^2+b_k^2)/2+cv_kb_k\cos(n\theta)$.

\begin{theorem}[Count resolution]\label{transition}
Fix $0<\epsilon<1/4$. For $K\le(1/4-\epsilon)n$, distinguishing
$\rho_1$ from $\rho_{-1}$ with equal priors and error at most $1/4$
requires $\exp(\Omega_\epsilon(n))$ copies, even with adaptive
displacements. At $K=\lfloor n/4\rfloor$ there is a two-phase binary
measurement with worst-case mean squared error at most
$Cn^{1/4}/N$ in $F_c$ for even $N$ and sufficiently large $n$.
\end{theorem}

The displaced vacuum has mean count $t$. The lower turning point for
the displaced number state is approximately $(\sqrt n-\sqrt t)^2$.
They meet at $t=n/4$. For $K\le(1/4-\epsilon)n$,
at every displacement either the displaced vacuum or the displaced
$n$-photon state has exponentially small probability in the
resolved bins. At $n=1{,}024$ and $t=n/4$,
raising $K$ from $\lfloor n/5\rfloor$ to $n/4$ increases the squared
Hellinger distance \eqref{hell} between the two count laws from
$1.52\times10^{-23}$ to $8.68\times10^{-3}$.

\subsection{The cost of recording one bit}
A detector with the same resolution can report one bit or the full
count. For a mask $\mathcal S$ let $a=\sum_{k\in\mathcal S}v_kb_k$
and $b=\sum_{k\in\mathcal S}(v_k^2+b_k^2)/2$. At phases $0$ and
$\pi/n$ its probabilities are $b\pm ac$. With $N/2$ copies per
phase and $a\ne0$, the frequencies $\bar X_\pm$ give
\[
 \widehat c=\frac{\bar X_+-\bar X_-}{2a},\qquad
 \E_c\widehat c=c,\qquad
 \operatorname{Var}_c(\widehat c)=\frac{I^{-1}-c^2}{N},
 \qquad I=\frac{a^2}{b(1-b)} .
\]
Here $I$ is the Fisher information at $c=0$. The worst-case mean
squared error of $(1+\widehat c)/2$ is $1/(4NI)$.

\begin{theorem}[Copy complexity at fixed precision]\label{compare}
Fix a worst-case root mean square error $0<\delta<1/4$ in $F_c$.
Displaced parity requires $\Theta(n^{1/2})$ copies. At resolution
$K=\lfloor n/4\rfloor$ the optimal copy count is $\Theta(n^{1/4})$
for binary readout and $\Theta((n/\log n)^{1/4})$ for all $K+2$
outcomes, including overflow. Displacements and masks may depend
on earlier outcomes and independent randomness.
\end{theorem}

Ideal parity distinguishes even and odd counts at any photon
number. The other readouts require number resolution through $K$.
Direct projection onto the initial superposition, if available,
estimates $F_c$ with variance at most $1/(4N)$ for any $n$.

At phase zero the response $\partial_c p_k=v_kb_k$ is the product
of the displaced vacuum and number-state amplitudes in \eqref{jet}.
The overlap of the two count distributions near $n/4$ makes this
product appreciable for many $k$. Its sign, however, can vary even
among counts of the same parity. Cancellation limits the largest
squared response of parity to $M_n=e^{-n}n^n/n!\sim(2\pi n)^{-1/2}$.
Shifting the squared displacement to $t=n/4+\sqrt n/2$ brings
order $\sqrt n$ counts into the oscillatory region of the displaced
number state. The mask $\mathcal S_n^+=\{0\le k\le K:v_kb_k>0\}$
adds their positive responses without cancellation. With the full
record, weighting each outcome by its score at $c=0$ achieves the
optimal rate at $t=n/4+\sqrt{n\log n}/8$ (Appendix~\ref{app:proof}).

At $n=64$ the sign mask gives a worst-case RMSE below the lower
bound for adaptive parity. At $t=18.64$, recording whether the
count is $12$, $14$ or $16$ reduces the RMSE further (Table~\ref{tab:masks}
and Appendix~\ref{app:64}).

\begin{table}[!htb]
\caption{Worst-case fidelity RMSE for unbiased estimators at $n=64$.
The binary estimators use 500 shots at each of two phases.
The full record uses 1,000 at phase zero. $I$ denotes information
per shot at $c=0$. For the full record each outcome is weighted by its score (Appendix~\ref{app:shifted}).}\label{tab:masks}
\centering\small
\begin{tabular}{@{}lrrlrr@{}}\toprule
Readout &$K$&$t$&Counts in event&$I$&RMSE\\\midrule
Parity&---&16&All even&0.04987&0.07081\\
Positive response&16&20&$0,2,\ldots,16$&0.07233&0.05879\\
Three counts&16&18.64&12,14,16&0.09633&0.05094\\
Full record&16&18.0393&All bins plus overflow&0.14167&0.04289\\
\midrule Higher resolution&32&19.648&10,12,14,16,19,22,25,28,31,32&0.23939&0.03232\\\bottomrule
\end{tabular}
\end{table}

\subsection{From coherence to Wigner reconstruction}\label{sec:bridge}
For the family \eqref{family}, changing $c$ changes only the
contrast of one fixed interference pattern. Write $W_c=W_{\rho_c}=U+cV$, with $U=(W_1+W_{-1})/2$ and
$V=(W_1-W_{-1})/2$. For a fixed class of measurement protocols,
let $R_F$ and $R_W$ be the minimax mean squared errors in $F_c$ and
$W_c$ over $|c|\le1$. For $W$ use either $\norm{\cdot}_W$ or $\norm{\cdot}_T$ from Sec.~\ref{sec:form}.

\emph{Corollary to Theorem~\ref{compare}.}
At fixed copy number, $R_W=4\norm V^2R_F$.
Indeed, $\widehat W=U+(2\widehat F-1)V$ converts a fidelity estimate
to a field. For $\norm V>0$, projection onto $U+[-1,1]V$ reverses the
construction (Appendix~\ref{app:bridge}). On the full plane
$\norm V_W^2=1/2$, so $R_W=2R_F$ and both tasks have the same copy
complexity. For $n=28$ and 1,000 copies at each of $18^2$ displacements,
the worst-case Wigner RMSE at the $17^2$ cell centers is at most
$7.18\times10^{-4}$ for the selected mask and at least
$1.144\times10^{-3}$ for parity (Table~\ref{tab:fixed}).

\subsection{Fidelity from a parity scan}\label{sec:geo}
Photon loss can change the populations fixed in \eqref{family}.
We therefore take $\mathcal D$ to be the set of density matrices in
finite dimension $d\ge2$ and ask how a discrepancy in the measured
means limits fidelity to a pure target $P=\xi\xi^*$, $\|\xi\|=1$.
For Hermitian $A_i$ write $\mathcal A(X)=(\Tr(A_iX))_i$ and
$\mathcal A^*h=\sum_i h_iA_i$ for real $h$. The sharp bound is
\begin{equation}\label{eq:ratio}
 g_*(1-F_P(\rho))\le\norm{\mathcal A(\rho-P)}_2,\qquad
 g_*=\inf_{\rho\in\mathcal D\setminus\{P\}}
 \frac{\norm{\mathcal A(\rho-P)}_2}{1-F_P(\rho)} .
\end{equation}
To optimize the spectral gap bound~\cite{cramer}, put $Q=I-P$,
$\mathcal D_Q=\{S\in\mathcal D:QSQ=S\}$ and
$T=\{\mathcal A(\xi v^*+v\xi^*):v\perp\xi\}$.
Projection $\Pi_T^\perp$ onto $T^\perp$ removes infinitesimal rotations of $\xi$.

\begin{theorem}[Sharp stability constant]\label{thm:witness}
For $H=\mathcal A^*h$,
\begin{equation}\label{eq:sharp}
 g_*=\min_{S\in\mathcal D_Q}\norm{\Pi_T^\perp\mathcal A(P-S)}_2
 =\max_{\substack{\norm h_2\le1\\ QH\xi=0}}
 \big\{\xi^*H\xi-\lambda_{\max}(H|_{\xi^\perp})\big\}.
\end{equation}
Thus $g_*>0$ exactly when some $H$ has $\xi$ as an eigenvector
for a simple largest eigenvalue.
\end{theorem}
For local marginals, Yu et al.~\cite{yu} use a tangent cone to test
linear stability in trace distance. Tsujimura~\cite[Appendix C.1]{tsujimura}
projects out the tangent space to characterize the existence of a
gapped parent Hamiltonian. For any finite set of observables,
\eqref{eq:sharp} gives the optimal infidelity constant as a spectral
gap with $\|h\|_2\le1$. We use the Euclidean norm without dividing by
the square root of the number of settings. Changing single-mode
parity means to Wigner values multiplies $g_*$ by $2/\pi$.

\emph{A bound for a reconstructed state.}
Let $\widehat P$ be a pure estimate obtained from data $y$. If
$\|\mathcal A(\rho)-y\|_2\le\eta$ and $g_*(\widehat P)>0$, then
\begin{equation}\label{eq:posterior}
 1-F_{\widehat P}(\rho)\le
 \frac{\|\mathcal A(\widehat P)-y\|_2+\eta}{g_*(\widehat P)} .
\end{equation}
The triangle inequality gives \eqref{eq:posterior} simultaneously for
all targets, so the same data can be used to choose $\widehat P$.
The price is a noise contribution from every measured direction.
With independent validation shots we can instead test the single
observable in \eqref{eq:sharp}. Section~\ref{sec:posterior} compares
the two bounds at a fixed shot budget.

\subsection{Joint parity on one real plane}
For two modes, the distinction between identifying a target and
determining its population is particularly sharp. With real displacements $x,y$, each shot measures
$A(x,y)=D_1(2x)\Pi_1\otimes D_2(2y)\Pi_2$ with mean
$a_\rho(x,y)=\Tr[\rho A(x,y)]$. Fix $\xi=\ket{n,m}$.
The cutoff $d$ restricts each mode of the state to the first $d$
levels. The operators act on the full oscillator space.
\begin{theorem}[Fidelity from real displacements]\label{thm:plane}
At finite cutoff, $a_\rho=a_P$ on the plane implies $\rho=P$,
including for mixed $\rho$. For $d\ge3$, the plane determines
$F_P(\rho)$ for all pure states if and only if $n=m=d-1$.
For $d\ge3$ and $(n,m)\ne(d-1,d-1)$, the minimax RMSE over pure
states is at least $1/(4\sqrt2)$ for any number of copies, even with
adaptive real displacements.

If $k_*=d-1-\max(n,m)\ge2$, the lower bound improves to
$1/(1+\sqrt{\mu_4})$, where $\mu_4=q(n)q(m)$ and $q(j)=3(2j^2+2j+1)/(2j+1)^2$.
In the full oscillator space pure states of arbitrarily small fidelity
have exactly the scan of $P$. The minimax RMSE there is $1/2$.
\end{theorem}

Uniqueness alone does not guarantee a spectral gap~\cite{karuvade}.
For the two momenta $p_1,p_2$ set $G=p_1p_2/\sqrt{(n+1/2)(m+1/2)}$.
Let $\rho_s$ project onto the normalized Taylor
polynomial $\sum_{j=0}^{k_*}(isG)^j\xi/j!$.
For $k_*\ge1$ and $L=\lfloor k_*/2\rfloor+1$,
\begin{equation}\label{orbit}
 1-F_P(\rho_s)\sim s^2,\qquad
 \sup_{x,y\in\R}|a_{\rho_s}(x,y)-a_P(x,y)|=O(s^{2L})
 \quad(s\to0).
\end{equation}
For $k_*\ge2$ the discrepancy vanishes faster than the infidelity,
so $g_*=0$ on any finite real scan. This loss of stability reflects
an exact symmetry of the full oscillator. Real displacements commute
with $G$, and joint parity reverses both momenta, leaving $G$ unchanged.
Thus $e^{isG}$ preserves every parity mean on the plane.

At $d=4$, two states with identical scans have fidelities $0.05$ and
$0.80$ to $\ket{1,1}$, so at least one RMSE is $3/8$ or larger.
Rotating just one displacement separates their parity signals
(Fig.~\ref{fig:plane} and Appendix~\ref{app:plane}).

\subsection{Measurement design and finite-sample bounds}\label{sec:hardwarebound}
Averaging over both signs and $B$ equally spaced phases in $[0,\pi)$
per mode, with $2B\ge d$, cancels the off-diagonal terms. Laguerre
interpolation then recovers the populations. We test this design
at a fixed shot budget in Sec.~\ref{sec:ion}.

For the trapped-ion scans~\cite{jeon,iondata}, we bound fidelity from
below by a weighted sum of joint parities (Table~\ref{tab:bounds}).
Zero-sum weights cancel a common offset. Appendix~\ref{app:plane}
derives the phase average and a simultaneous confidence bound
allowing for unknown readout contrast and bounded systematic error.

\section{The tiered Segal-Bargmann state estimator}\label{sec:learn}
In this section we construct a pure-state estimate from sparse
parity data. The main difficulty is to suppress noise in weakly
populated Fock levels without losing the phase information carried
by their amplitudes. For example, a small coefficient $c_j$ contributes
only $|c_j|^2$ to the population of level $j$, but its contribution
$c_j\bar c_k$ to the coherence with a strongly populated level $k$
is first order in $|c_j|$. Suppressing that coefficient can therefore
change the interference pattern appreciably even when it has little
effect on the populations.

We use angular moments of an initial estimate to learn a penalty
for each level (Fig.~\ref{fig:overview}). The penalty acts on the
magnitude of the coefficient, so a rotation of the state should
leave the penalty unchanged at fixed noise variance. This motivates
the use of rotation-invariant features. The witness in Sec.~\ref{sec:geo} can then test the estimated
state on independent shots.

\subsection{Encoding a parity scan}\label{sec:algorithm}
We represent pure states in the Fock basis $\ket0,\ldots,\ket{29}$.
Let $y_i$ be the mean of $M$ raw parity outcomes at $\beta_i$,
$A_i$ the compression of $A(\beta_i)$, and $\mu_i=c^*A_ic$ for a
unit vector $c$. Starting from a leading eigenvector of $\sum_i y_iA_i$,
we linearize the parity means and minimize over $h$ with $c^*h=0$
\begin{equation}\label{eq:learn}
 \sum_i\frac{(2\Re(h^*A_ic)+\mu_i-y_i)^2}{\max(1-\mu_i^2,0.015)}
 +\sum_j \omega_j|c_j+h_j|^2 .
\end{equation}
We normalize $c+h$ after each of at most seven steps with
$\omega_j=1.4(j/29)^2\sqrt{1000/M}$ to obtain $\tilde c$.
The constraint fixes norm and global phase to first order.
We estimate the variance $V_j$ by summing the diagonal entries
for $\Re c_j,\Im c_j$ in the final constrained inverse normal matrix
and dividing by $M$.

\subsection{Phase information in the angular moments}\label{sec:enc}
The initial estimate defines a polynomial
$f(z)=\sum_{j=0}^{d-1}\tilde c_j z^j/\sqrt{j!}$. We now study
which relative phases of $\tilde c$ can be recovered after averaging
over the angle of a virtual displacement. At
$z=\sqrt t\,e^{i\theta}$, we use the uniform angular average
$\langle\,\cdot\,\rangle_\theta$ to compute the moments
\begin{equation}\label{eq:angular}
 E_\ell(t)=\langle |j_\ell(z)f|^2\rangle_\theta,\qquad
 Q_\ell(t)=\langle |j_\ell(z)f|^4\rangle_\theta,\qquad \ell=0,1.
\end{equation}
The mean vacuum probability
$E_0(t)=\sum_j b_j(t)|\tilde c_j|^2$, with $b_j(t)=e^{-t}t^j/j!$,
depends only on the populations. Its angular variance
$Q_0(t)-E_0(t)^2$ also depends on relative phases. To see why, put
$u_j=\tilde c_j/\sqrt{j!}$ and $\phi_j=\arg u_j$ for $u_j\ne0$.
Averaging $|f^2|^2$ over the angle gives
\[
 e^{2t}Q_0(t)=\sum_{m=0}^{2d-2}t^m
       \left|\sum_{a+b=m}u_a u_b\right|^2 .
\]
Products with the same total index acquire the same phase under
rotation and thus interfere even after averaging. For example, the
coefficient of $t^2$ is $|2u_0u_2+u_1^2|^2$. Its cross term depends
on $\cos(\phi_0+\phi_2-2\phi_1)$, which is independent of both the
global phase and the orientation of the state.

Integrating $Q_0$ over $t$ gives, up to normalization, the second
moment of the Husimi distribution used to quantify localization~\cite{sugita}.
We keep a separate moment for each radius. In phase retrieval from
pointwise moduli on circles~\cite{chalendar} or from the moduli of a
polynomial and its derivative~\cite{philipp}, the angular positions
are known. Averaging over these positions makes \eqref{eq:angular}
invariant under $\tilde c_j\mapsto e^{i(\alpha+j\beta)}\tilde c_j$
and complex conjugation. We determine how many real moments suffice
to recover a generic pure state up to these symmetries.

\Needspace{11\baselineskip}
\begin{theorem}[Phase recovery from angular moments]\label{thm:moments}
Let $d\ge3$ and $t_i=i-1/2$, $1\le i\le d-1$. The $2d-3$ real moments
\[
 E_0(t_i),\quad 1\le i\le d-1,\qquad
 Q_0(t_i),\quad 1\le i\le d-2,
\]
determine almost every unit vector in $\C^d$ locally up to global
phase and phase-space rotation. No smaller fixed collection of smooth real moments invariant
under these symmetries has this property.

For all but finitely many $t_d>0$, adding $Q_0(t_d)$ and $Q_1(t_d)$
determines almost every unit vector globally up to global phase,
rotation and conjugation.
\end{theorem}

Here we use surface measure on the unit sphere.
After normalization there are $d-1$ independent populations.
Removing global phase and rotation leaves $d-2$ independent phases.
The prescribed moments thus attain the dimension bound for local
recovery. In the proof (Appendix~\ref{app:moments}), the second
moments fix the populations, and the fourth moments leave only
finitely many phase choices for almost every state. The additional
circle separates inequivalent candidates.

At $d=30$, the minimum for local recovery is 57 real moments.
With a suitable additional circle, 59 suffice for global recovery
up to the stated symmetries. Both counts refer to features computed
from the initial estimate $\tilde c$ after the scan is complete.
For the regressor we compute all four moments at each of the 30
squared radii $t_i=i-1/2$. The local result applies to this fixed
grid. The 64 equally spaced angles integrate \eqref{eq:angular}
exactly since the highest angular frequency is $2(d-1)=58$.

The derivative changes the relative weights of the interfering
terms. Indeed, for $z=\sqrt t\,e^{i\theta}$ and $t>0$,
$e^{t/2+i\theta}j_1(z)f=\sum_j(j-t)u_j z^j/\sqrt t$.
Two products with $a+b=m$ therefore have the same angular dependence
but can have different weights $(a-t)(b-t)/t$. Five levels are
necessary for $Q_1$ to distinguish states with identical $E_0,Q_0$
on every circle (Appendix~\ref{app:moments}). The orthogonal states
$c^\pm=(1,1,i\sqrt2,\pm\sqrt{10},\sqrt6)/\sqrt{20}$ have identical
$E_0,E_1,Q_0$. The difference
\begin{equation}\label{eq:distinguish}
 Q_1^+(t)-Q_1^-(t)=-\frac{2}{25}\sqrt{\frac53}\,e^{-2t}t^2(t-1)(t-3)
\end{equation}
is nonzero on all 30 circles even after padding with zeros.
For this pair, sampling $E_0$ and $Q_0$ at arbitrarily many radii
cannot resolve the ambiguity. A single $Q_1$ on any of the 30
circles distinguishes the two states. Section~\ref{sec:phasecontrol}
examines how the derivative affects sensitivity to small phase
changes in generic states.

\subsection{Learned penalties and decoding}\label{sec:update}
The two pure states at $c=\pm1$ in \eqref{family} illustrate why the
decoder also needs the measured parities. For $1\le n<d$, a rotation
by $\pi/n$ takes $(\ket0+\ket n)/\sqrt2$ to $(\ket0-\ket n)/\sqrt2$.
All the moments in \eqref{eq:angular} agree for these orthogonal
states. Their Wigner functions $U+V$ and $U-V$ differ wherever
$V\ne0$ (Sec.~\ref{sec:bridge}). The angular moments help set the
penalties, while parities measured at these displacements supply
the phase reference lost in averaging.

For a training amplitude $c_j^\star$ the target is
$H_j^\star=|c_j^\star|^2/(|c_j^\star|^2+V_j)$. This is the scalar
multiplier that minimizes $\E|H(c_j^\star+\epsilon_j)-c_j^\star|^2$
for centered noise with $\E|\epsilon_j|^2=V_j$. At fixed $V_j$
the target has the same rotation symmetry as the angular moments.
A gradient-boosted regressor predicts $H_j$ from local populations,
variance estimates and moments near $t=j$, where the Poisson weight
$b_j(t)$ is largest (Appendix~\ref{app:design}).
We set $\omega_j=1.2(1-H_j)/(MV_jH_j)$ in \eqref{eq:learn} and take
up to three steps with a line search on the penalized negative
log likelihood. At a given variance, a larger predicted population
leads to a smaller penalty. Denote the resulting unit vector by $u$.

Displacing the vacuum gives Poisson populations. A selective
number-dependent arbitrary phase (SNAP) gate~\cite{snap} changes
the phases while preserving these populations. A classifier estimates the probability $g$
of such a preparation from the population recurrence. For $g>0.01$
we maximize the likelihood locally starting from $u$, with free
phases and truncated Poisson populations $|v_j|^2\propto\lambda^j/j!$.
We align $v$ so that $u^*v$ is real and nonnegative and normalize
$(1-g)u+gv$ to obtain $\widehat c$. Otherwise $\widehat c=u$.
The decoder returns $\widehat\rho=\widehat c\widehat c^*$ and
$\widehat W(\beta)=\tfrac2\pi\Tr[A(\beta)\widehat\rho]$.
The regressor and classifier can be used for a new preparation
without retraining. The decoder estimates the amplitudes from
the new parity scan. Section~\ref{sec:transfer} tests this procedure
on state families absent from training.

\subsection{A comparison using nested subspaces}\label{sec:tier}
The displaced amplitudes also define an estimator that needs no
training data. Here we regularize by restricting the state to a
subspace selected from the scan.
For values $Y_i$ at $\beta_i$ and a finite grid $Z$ of virtual displacements,
form the positive semidefinite matrix
\begin{equation}\label{eq:gram}
 B=\sum_{z\in Z}\frac{\sum_i k_s(z,\beta_i)Y_i^2}
 {\epsilon+\sum_i k_s(z,\beta_i)}
 \sum_{k=0}^{1}j_k(\bar z)^*j_k(\bar z),\qquad
 k_s(z,\beta)=e^{-|z-\beta|^2/(2s^2)} .
\end{equation}
Here $s>0$ sets the averaging radius and $\epsilon\ge0$ reduces the weight
of remote probes. For a unit vector $c$, $c^*Bc$ sums the displaced vacuum
and one-photon probabilities weighted by the local mean square signal.
The leading $d'$ eigenvectors maximize the sum over $d'$ orthonormal
vectors. We use these nested subspaces for least squares estimation of
a pure or mixed state (Appendix~\ref{app:decoder}). Each pure-state
estimate initializes the next dimension.

\section{The Segal-Bargmann Wigner estimator}\label{sec:gkp}
Photon loss can leave the oscillator in a mixed state. In this
section we reconstruct $W$ directly in the two-variable SB
representation. On a resonator scan we use a single expansion in
Hermite functions. For a grid state, we center low-order Hermite
functions at the peaks of the Wigner function. The interference
between the two logical states determines which centers are needed.
The relative phase also determines the symmetry of the interference
term. Even with all the necessary centers, a basis restricted to
functions even in momentum misses the odd part of this term.

\subsection{Regularization in the Hermite basis}\label{sec:field}
The two-variable transform $\cB_2$ maps a Hermite function of index
$\nu=(\nu_1,\nu_2)$ to $z_1^{\nu_1}z_2^{\nu_2}/\sqrt{\nu_1!\nu_2!}$.
Integrating the squared modulus of this monomial and its first
covariant derivatives against a Gaussian gives a weight depending
only on the total degree $r=\nu_1+\nu_2$,
\begin{equation}\label{eq:weights}
 w_r=q^r\left(1+\frac{\tau(1-q)^2r}{q(1+2\tau q)}\right).
\end{equation}
Before ridge regression we scale each Hermite column by $\sqrt{w_r}$,
so the penalty on the original coefficients $a_\nu$ is
$\alpha_{\rm H}\sum_\nu |a_\nu|^2/w_{|\nu|}$, with
$\alpha_{\rm H}>0$. The factor $q^r$, $0<q<1$, penalizes high
orders more strongly. We take $\tau=0$ for values alone and
$\tau=1$ to include derivatives (Appendix~\ref{app:field}).

\subsection{Interference in finite grid states}
In the Gottesman-Kitaev-Preskill (GKP) code~\cite{gkp} the two
logical states occupy alternating sites in position. The midpoint
peaks and their dependence on the logical phase are known for ideal
grid states~\cite{bloch,mensen}. For finite packets we compute the
minimum error of a basis that omits these peaks or enforces
reflection symmetry.

With $L=\sqrt\pi$ and $h=L/2$, model a finite grid state by
$\psi=\sum_{j=-J}^J c_jg_j$, where $c_j\in\C$, $\norm\psi_{L^2}=1$
and $g_j(x)=(\pi\sigma^2)^{-1/4}e^{-(x-jL)^2/(2\sigma^2)}$ for $\sigma>0$.
The Wigner function is
\begin{equation}\label{eq:comb}
 W_\psi(x,p)=\frac2\pi e^{-\sigma^2p^2}\sum_{j,k}c_j\bar c_k
       e^{-(x-(j+k)h)^2/\sigma^2}e^{-i(j-k)Lp}.
\end{equation}
The pair $j,k$ contributes at $(j+k)h$ with phase $e^{-i(j-k)Lp}$.
Only coherence between the sublattices adds centers at
half-integer multiples of $L$.

Write
$d_W(H,\mathcal S)=\inf_{U\in\mathcal S}\norm{H-U}_W$.
Reflection in $p$ takes $W_\psi$ to $W_{\bar\psi}$, where $\bar\psi$
is the complex conjugate in position space. For the real
square-integrable fields $\mathcal E$ even in $p$,
\begin{equation}\label{eq:reflection}
 d_W^2(W_\psi,\mathcal E)=\tfrac14\norm{W_\psi-W_{\bar\psi}}_W^2
             =\tfrac12(1-|\langle\psi,\bar\psi\rangle|^2).
\end{equation}

\subsection{Error from omitted centers and reflection symmetry}
Let $u,v$ be real, even, normalized superpositions of the even and odd
packets, respectively, with overlap $s=\langle u,v\rangle$.
For $a,b\in\C$ write $\psi=(au+bv)/\sqrt N$ with
$N=|a|^2+|b|^2+2s\Re(a\bar b)>0$ and set $r+it=a\bar b/N$.
The interference term is $rR+tI$, where $R=2\Re W_{u,v}$ is even in $p$
and $I=-2\Im W_{u,v}$ is odd.

To isolate the effect of the centers in $x$, allow arbitrary
square-integrable coefficients in $p$. For $|m|\le 2J$ use the
Gaussian $G_m(x)=e^{-(x-mh)^2/\sigma^2}$ and its first derivative.
Let $\mathcal C$ be the space spanned by these functions with even $m$
and $\mathcal F$ the space with all $m$. Define
$\kappa_R=d_W^2(R,\mathcal C)$ and $\kappa_I=d_W^2(I,\mathcal C)$.

\begin{theorem}[Interference between the two sublattices]\label{thm:comb}
Both $\kappa_R$ and $\kappa_I$ are positive. The minimum squared errors
with and without reflection symmetry are
\[
\begin{array}{c|cc}
 \mathcal S & d_W^2(W_\psi,\mathcal S\cap\mathcal E)
            & d_W^2(W_\psi,\mathcal S)\\ \hline
 \mathcal C & \kappa_Rr^2+2(1-s^2)t^2 & \kappa_Rr^2+\kappa_It^2\\
 \mathcal F & 2(1-s^2)t^2 & 0 .
\end{array}
\]
\end{theorem}

At relative phase zero the intermediate centers recover the interference
term. At $\pi/2$, projection onto even functions of $p$ removes it on
both lattices (Fig.~\ref{fig:phase} and Appendix~\ref{app:comb}).
These errors persist even with noiseless data on the whole plane.
For a single logical basis state, $r=t=0$ and the coarse lattice
already contains the field. For an unknown superposition the
expansion must also allow intermediate centers and odd components
in momentum.

\subsection{Estimating and refining the lattice}\label{sec:registered}
Theorem~\ref{thm:comb} assumes known geometry and arbitrary
coefficients in momentum. On a measured scan we estimate the lattice
angle, translation and peak width from the $27^2$ observed values
$Y_i$, $i\in\mathcal I$. For logical basis states we use a Hermite
expansion $U_1$ with spacing $2h$ in position and reflection symmetry
in both coordinates. For unknown superpositions we start with $U_1$
and test whether its residual indicates unresolved interference.
We halve the spacing in position, remove both reflection constraints
and reestimate the geometry when
\begin{equation}\label{eq:switch}
  \left(\frac{1}{729}\sum_{i\in\mathcal I}|Y_i-U_{1,i}|^2\right)^{1/2}
           >1.2\,\frac{2}{\pi\sqrt{1000}}.
\end{equation}
We chose the factor $1.2$ empirically. The noise scale in
\eqref{eq:switch} uses 1,000 ideal shots as a reference.
The experimental scans used 2,400 shots per site with
position-dependent contrast~\cite{sivak}. Both bases include first spatial derivatives of the packets.
Only the coarse tensor product includes mixed derivatives
(Appendix~\ref{app:design}). Tables~\ref{tab:factor}
and~\ref{tab:gabl} test the roles of symmetry and spacing.

\section{Numerical experiments}\label{sec:num}
On experimental scans we can compare predictions with measurements
at withheld sites even when the underlying state is unknown
(Secs.~\ref{sec:holdout} and~\ref{sec:recon}). In simulations we
also know the Fock amplitudes. We can then test the trained estimator
on new families of states, measure errors in the coherences and
separate the effect of the learned penalties from the phase
sensitivity of the moments in Theorem~\ref{thm:moments}
(Secs.~\ref{sec:transfer} and~\ref{sec:ablate}).
For grid states we vary the relative phase to test the predictions
of Theorem~\ref{thm:comb} (Sec.~\ref{sec:interference}).
Finally, Sec.~\ref{sec:verify} compares the readouts of
Theorems~\ref{transition} and~\ref{compare} at fixed measurement
budgets and examines the fidelity bounds of Theorems~\ref{thm:witness}
and~\ref{thm:plane} for simulated circuits and two-mode scans.

\subsection{Data and comparison protocols}\label{sec:setup}
We digitized the grid-state scans and DNN predictions from published
color maps. For the resonator we used the original Wigner arrays,
and for the trapped ions we used individual fluorescence counts
(Appendix~\ref{app:ion}). We had access to the grid-state and
resonator scans during method development.

\emph{Simulated states.}
Each circuit starts in the vacuum. In each layer we draw a
displacement uniformly in area on $|\beta|\le1.5$ and independent
SNAP phases uniformly on $[0,2\pi)$ for each Fock level. We
exponentiate the displacement generator in a 30-dimensional Fock
basis. Following Tang et al.~\cite[Fig.~7]{tang}, we measure
parity on an $18^2$ grid in $[-5,5]^2$ in coordinates
$(x,p)=\sqrt2(\Re\beta,\Im\beta)$. Unless otherwise specified, we
use 1,000 independent shots per setting and predict $W$ at the
$17^2$ cell centers. For grid states we use the $27^2$ inputs of
Sec.~\ref{sec:registered} and test on the other 5,832 sites of the
$81^2$ grid.

In the tables, \OurMethod{blue} identifies our estimators and
\Gain{orange} the best point estimate for each highlighted metric.
We pair comparisons by state and shot record and test the trained
models on independent simulations.

\subsection{Logical grid states after error correction}\label{sec:holdout}
\begin{figure}[tbp]
\centering\includegraphics[width=0.96\linewidth]{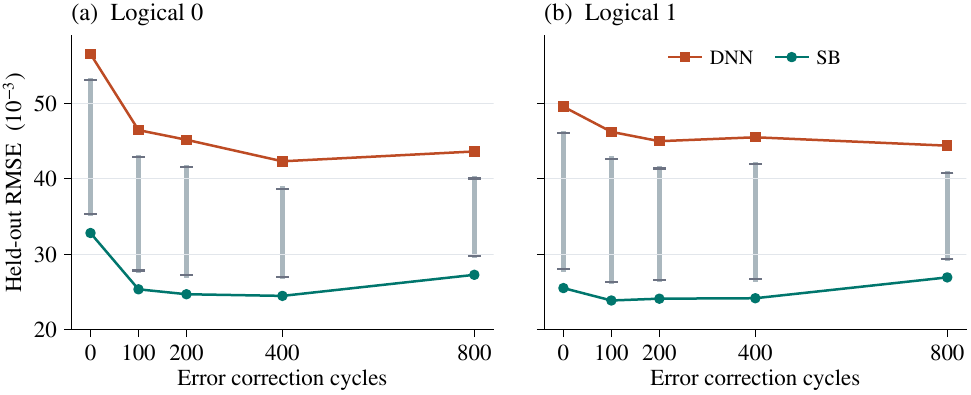}
\caption{Test RMSE on the ten digitized scans in Fig.~14 of
Tang et al.~\cite{tang} (v1). Each vertical line runs from the SB
upper bound to the DNN lower bound after allowing for rounding of
unsaturated colors at fixed inputs.}\label{fig:cycles}
\end{figure}

Tang et al.~\cite[Fig.~14]{tang} report scans of two logical basis
states after 0, 100, 200, 400 and 800 cycles of error correction.
For each scan the SB Wigner estimator uses the 729 inputs to
determine the axes, center and peak width of the coarse lattice
(Sec.~\ref{sec:registered}). At the 5,832 withheld sites, mean RMSE
falls from $0.04647$ for the DNN to $0.02593$ for SB. The reduction
is $42.47\%$ for logical zero and $45.95\%$ for logical one
(Fig.~\ref{fig:cycles}). Table~\ref{tab:response} also gives results
for the separate grid-state and resonator scans of Ref.~\cite{tang}.

With the same basis and penalty, fixing the angle at zero and
reestimating the center and width gives mean RMSE $0.02645$.
Estimating the angle lowers error on nine scans and by $1.98\%$
on average (Appendix~\ref{app:design}). The ten preparations
are logical basis states, so this comparison uses the coarse
lattice throughout. To isolate the effect of interference between
sublattices we vary the relative phase of simulated superpositions
in Sec.~\ref{sec:interference}.

\begin{table}[tbp]
\centering\small
\caption{Comparison with digitized DNN predictions from Tang et al.~\cite{tang} (v1). We evaluate RMSE and MAE at withheld sites and cosine similarity and the slope $R_T$ over the full field. The Fig.~14 rows average ten scans. For the resonator scan in Fig.~16 we use the 437 visible inputs and evaluate cosine similarity on the full disk.}\label{tab:response}
\begin{tabular}{@{}llrrrr@{}}\toprule
Figure in \cite{tang} & Method & RMSE\,\MetricDown & MAE\,\MetricDown & Cosine\,\MetricUp & $R_T$\\\midrule
Fig.~8 & DNN &0.04670&0.03297&0.90013&0.99938\\
& \OurMethod{SB} &\Gain{0.01790}&\Gain{0.01422}&\Gain{0.98259}&0.95332\\\addlinespace[2pt]
Fig.~14 & DNN &0.04647&0.03445&0.84565&0.85985\\
& \OurMethod{SB} &\Gain{0.02593}&\Gain{0.02062}&\Gain{0.94960}&0.89788\\\addlinespace[2pt]
Fig.~16 & DNN &0.03830&0.02984&0.94061&0.98138\\
& \OurMethod{SB} &\Gain{0.02663}&\Gain{0.02117}&\Gain{0.96894}&0.92276\\\bottomrule
\end{tabular}
\end{table}

\emph{Reading the published maps.}
We assign each cell in Figs.~8 and 14 of Ref.~\cite{tang} (v1)
the midpoint of its color bin. After reversing the vertical axis,
all 729 inputs in Fig.~8 match every third site along both axes
of the reference. We use the same offset in Fig.~14, where moving
the sampling point by one pixel along either axis leaves the color
indices unchanged. The ten DNN slopes $R_T$ agree with the printed
labels to within $0.00061$. At $\Delta x=\Delta p=0.08\sqrt2$,
the corresponding grid overlaps $G$ average $0.85556$ for SB and
$0.82032$ for the DNN. On the scans in Figs.~8 and 16, the DNN
slope is closer to one even though SB has lower prediction error
(Table~\ref{tab:response}).

We bound the effect of digitization at fixed inputs. Let
$h_0=2/(256\pi)$ be the half-width of a color bin. At each of the
$m$ unsaturated test sites, the absolute DNN error is at least
$(|D_i-Y_i|-2h_0)_+$ for bin midpoints $D_i,Y_i$. If $e$ denotes
the SB RMSE on all 5,832 test sites, its RMSE on this subset is
at most $e\sqrt{5832/m}+h_0$. Only four sites on one scan saturate.
On every scan in Figs.~8 and 14 the DNN lower bound exceeds the
SB upper bound by at least $0.01026$. The ten scans in Fig.~14
come from a single experiment.

\subsection{The experimental SNAP state}\label{sec:recon}
In the resonator experiment of Ahmed et al.~\cite{ahmed,data},
a SNAP gate shifts the phases of the $\ket0$ and $\ket1$ components
of a coherent state by $\pi$. The published comparisons use two
disks with different centers and radii. We use the 4,257 sites of
Tang et al.~\cite{tang} for sparse prediction and the 4,281 sites of
Ahmed et al.\ for comparisons with QST-CGAN and QST-WFlow.

\subsubsection{Prediction from 437 sites}
All methods in Table~\ref{tab:snap} use the 437 sites visible in
Fig.~16 of Ref.~\cite{tang} to predict the other 3,820 sites.
Appendices~\ref{app:methods} and~\ref{app:cost} give implementation details and timings.

\begin{table}[!htb]
\caption{SNAP state of Ahmed et al.~\cite{data}. We evaluate MAE and RMSE ($10^{-3}$) and cosine similarity $C$ at test sites and the slope $R$ on the full disk. Network results are means over three initializations, with sample standard deviations for RMSE. The first five rows use our implementations.}\label{tab:snap}
\centering\small
\begin{tabular}{@{}lrrrr@{}}\toprule
Predictor&MAE\,\MetricDown&RMSE\,\MetricDown&$C$\,\MetricUp&$R$\\\midrule
Laguerre regression \cite{tang}&22.066&27.818&0.96517&0.91020\\
Gabor regression \cite{tang}&21.271&26.883&0.96749&0.91638\\
DNN, registered coordinates \cite{tang}&57.687&$74.521\pm 3.653$&0.81057&0.98709\\
DNN with averaging and a bilinear skip connection&25.736&$32.540\pm 0.086$&0.95185&0.93469\\
QST-WFlow \cite{dugan}&24.562&$31.310\pm 0.737$&0.95525&0.91534\\
\midrule
\OurMethod{SB}&\Gain{21.168}&\Gain{26.628}&\Gain{0.96800}&0.92276\\
\OurMethod{Calibrated density matrix}&23.579&29.978&0.96128&0.98951\\\bottomrule
\end{tabular}
\end{table}

\begin{figure}[tbp]
\centering\includegraphics[width=0.94\linewidth]{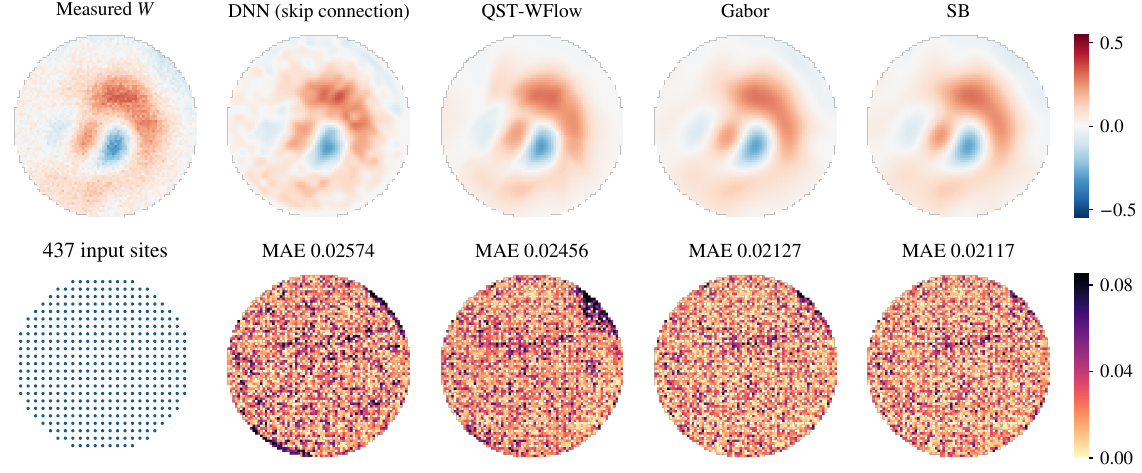}
\caption{SNAP field reconstructed from 437 observations. The bottom row shows input sites and absolute errors elsewhere. We average network predictions and absolute errors separately over three initializations. The last column shows the SB estimate.}\label{fig:snapmap}
\end{figure}

The SB Wigner estimator reduces RMSE by $0.95\%$ relative to
Gabor regression and $14.95\%$ relative to our implementation of
QST-WFlow. The calibrated density matrix gives a slope closer
to one at higher RMSE. At fixed scale, degree and ridge multiplier,
including the derivatives in \eqref{eq:weights} ($\tau=1$) reduces
RMSE from $0.026640$ to $0.026628$ ($0.047\%$).

The difference in MAE (Gabor minus SB) varies across the disk
(Fig.~\ref{fig:snapmap}). In the units of Table~\ref{tab:snap},
its mean is $0.103$. Resampling $9\times9$ tiles gives central
$95\%$ ranges of $[-0.233,0.442]$ for Gabor minus SB and
$[2.272,4.716]$ for QST-WFlow minus SB. Only the first includes
zero at all three tile sizes (6, 9 and 12).

The colors in Fig.~16 of Ref.~\cite{tang} match
the public arrays at all 437 visible inputs and 4,257 reference
sites. Rounding places the DNN RMSE in
$[0.03639,0.04026]$, compared with $0.02663$ for SB.
The input mask outside the disk is unspecified. Using all 729
nominal inputs gives SB RMSE $0.02624$ at the remaining 3,785 sites.

\subsubsection{Comparison with QST-CGAN}\label{sec:prl}
\begin{figure}[tbp]
\centering\includegraphics[width=\linewidth]{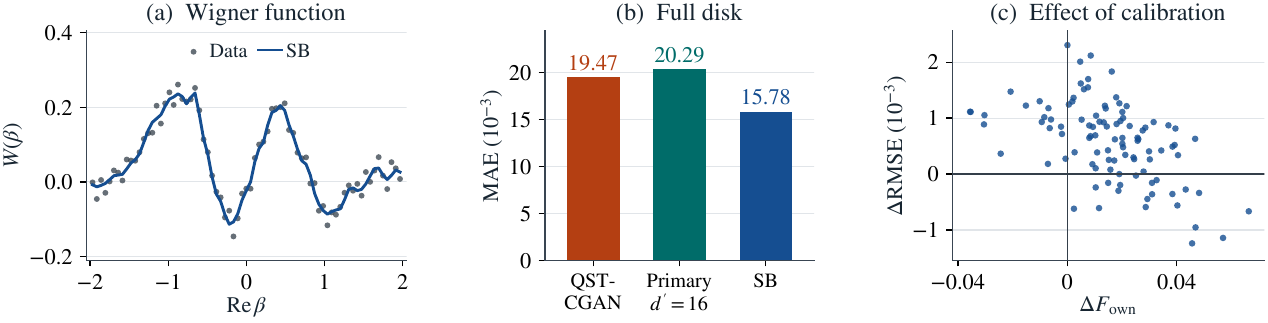}
\caption{Experimental SNAP state \cite{ahmed,data}. (a) Section at
$\Im\beta=-0.00149$. (b) Full-disk errors of QST-CGAN, the primary
density matrix estimate and the degree-60 SB estimate. (c) Each point
gives the change after calibration on one 600-site subset. In the
upper right quadrant (62 subsets), agreement with the method's own
full estimate improved while prediction error increased.}\label{fig:prlsnap}
\end{figure}

On the 4,281 sites in Fig.~4 of Ahmed et al.~\cite{ahmed}, the QST-CGAN
log gives MAE $0.01947$ just before update 100 \cite{data}. The degree-60
SB Wigner estimate gives $0.01578$, a reduction of $18.96\%$.
This field has unit integral but need not represent a physical state.
With the positivity constraint used by QST-CGAN, our 16-dimensional
density matrix estimate gives $0.02029$ (Fig.~\ref{fig:prlsnap}).

\begin{table}[tbp]
\centering\small
\caption{Comparison with QST-CGAN \cite{ahmed,data}. Our SNAP
subset results average 100 draws of 600 sites. $F_{\rm own}$ compares
each state with its method's full estimate, $F_{\rm fixed}$ with the
primary full estimate. RMSE uses the other 3,681 sites.
For the even cat we compare with the known target on 100 draws
of 100 exact Husimi values each.}\label{tab:ahmed}
\begin{tabular*}{\linewidth}{@{\extracolsep{\fill}}lrrrr@{}}
\toprule
SNAP & Full MAE\,\MetricDown & $F_{\rm own}$ & $F_{\rm fixed}$ & Test RMSE\,\MetricDown\\
\midrule
QST-CGAN & 0.01947 & $\simeq 0.90$ & & \\
\OurMethod{SB, degree 60} & \Gain{0.01578} & & & \\
\OurMethod{Primary, $d'=16$} & 0.02029 & 0.91886 & 0.91886 & 0.02919\\
Values only, $d'=16$ & 0.02028 & 0.91876 & 0.91841 & 0.02917\\
First 16 Fock states & 0.02023 & 0.91946 & 0.91601 & 0.02910\\
\OurMethod{Calibrated} & 0.02139 & 0.93413 & 0.92335 & 0.02977\\
\midrule
Even cat & Mean $F$\,\MetricUp & Std.\ dev. & Min.\ $F$ & $F>0.999$\\
\midrule
QST-CGAN (one draw) & 0.99849 & & & \\
\OurMethod{Nested subspaces} & 0.93944 & 0.17888 & 0.10794 & 83/100\\
\OurMethod{PSD initialization} & 0.99976 & 0.00138 & 0.98787 & 97/100\\
\OurMethod{Choice by residual} & 0.99983 & 0.00127 & 0.98787 & 98/100\\
\bottomrule
\end{tabular*}
\end{table}

For the experimental state the true density matrix is unknown.
Ahmed et al.\ report fidelity near $0.90$ between reconstructions
from about 600 sites and the full scan. We draw 100 subsets of
600 sites. Using the leading 16 eigenvectors of \eqref{eq:gram}
gives mean fidelity $0.91886$ to the estimate from the full scan
(Table~\ref{tab:ahmed}). After inspecting these subsets, we allowed
the dimension and spectral power to vary (Appendix~\ref{app:decoder}).
Mean fidelity rose to $0.93413$ against the recalibrated full
estimate and $0.92335$ against the original one. Prediction RMSE
also rose, from $0.02919$ to $0.02977$, increasing on 79 subsets.

For the even cat with amplitudes $\pm2$, the notebook for
Fig.~3(b) of Ref.~\cite{ahmed} gives $F=0.99849$ in one run.
In each fidelity test we repeated the sampling protocol with fresh
draws because the original coordinates were unavailable. Our cat estimator
assumes purity. Initializing it with the leading eigenvector of a
positive semidefinite (PSD) estimate raised mean fidelity from
$0.93944$ to $0.99976$. Choosing the solution with the smaller
measurement residual gave $0.99983$ (Appendix~\ref{app:ahmed}).

\subsubsection{Comparison with QST-WFlow}
Dugan et al.~\cite[Fig.~3]{dugan} used the same disk as
Ahmed et al., $(i-41)^2+(j-41)^2<37^2$ with zero-based indices.
We verified all 6,561 reference colors on the enclosing square.
The grid spacing $\Delta\beta=0.05465015$ gives
$L^1_{\rm disk}=4{,}281(\Delta\beta)^2\,\mathrm{MAE}_{\rm disk}$.
The $17\%$ reduction relative to the published QST-WFlow curve
and the $19\%$ reduction relative to QST-CGAN thus describe the
same SB reconstruction.

\begin{table}[tbp]
\centering\small
\caption{SNAP field on the 4,281-site disk. The published
$L^1$ value is the digitized endpoint of Fig.~3 in
Ref.~\cite{dugan} (v1). Our implementation of QST-WFlow uses seed 11.
We withhold 857 scattered sites or 998 sites in $7\times7$ tiles.
Only the last two columns measure prediction error.}\label{tab:disk}
\begin{tabular*}{\linewidth}{@{\extracolsep{\fill}}lrrrr@{}}
\toprule
&\multicolumn{2}{c}{Full disk}&\multicolumn{2}{c}{Held-out MAE\,\MetricDown}\\
\cmidrule(lr){2-3}\cmidrule(l){4-5}
Method & MAE\,\MetricDown & $L^1_{\rm disk}$\,\MetricDown & Scattered & Tiles\\
\midrule
QST-WFlow \cite{dugan} & & $\simeq 0.2422$ & & \\
QST-WFlow, our implementation & 0.020352 & 0.26022 & 0.022720 & 0.025251\\
\OurMethod{SB, degree 60} & \Gain{0.015783} & \Gain{0.20179} & 0.024318 & 0.050693\\
\OurMethod{SB, degree 20} & 0.018621 & 0.23808 & \Gain{0.019903} & \Gain{0.019684}\\
\bottomrule
\end{tabular*}
\end{table}

We fixed $(m,a,q)=(60,3.5,0.975)$, the largest of five designs
examined on this scan, before drawing the masks in
Table~\ref{tab:disk}. For the lower-degree model we chose
$m\in\{8,12,16,20\}$ and $a\in\{0.45,0.7,1\}$ at $q=0.75$
by leave-one-out validation on the input sites (Appendix~\ref{app:field}).
All splits selected $m=20$ and $a=0.7$. On the full disk the
effective degrees of freedom are approximately 1,301 and 136
for degrees 60 and 20, respectively.

Degree 60 gave the smallest full-disk residual but predicted both
held-out sets less accurately than our implementation of QST-WFlow.
Degree 20 reduced MAE relative to that implementation by $12.40\%$
on scattered sites and $22.05\%$ on tiles. We repeated the two
SB fits on the other four folds of each partition. Pooling
predictions over all five folds, the MAEs at degrees 20 and 60
were $0.01939$ and $0.02415$ for scattered sites, and $0.02010$
and $0.05185$ for tiles.

\subsection{Generalization to new states without retraining}\label{sec:transfer}
We train the SB state estimator on 11,520 SNAP circuits balanced
across depths one through six at 30, 100, 300, 1,000 or 3,000 shots
per setting. With the regressor and classifier fixed, we estimate
30 Fock amplitudes per test state from an $18^2$ parity scan at
1,000 shots per site. The shallow circuits follow the training
distribution. We also test on circuits of depths seven through
twelve, cat states and Haar-random states. For cats we truncate
$\ket\alpha+e^{i\phi}\ket{-\alpha}$ to 30 levels and normalize,
drawing $|\alpha|$ uniformly on $[0.7,2.6]$ and the two phases
$\arg\alpha$ and $\phi$ independently and uniformly. Haar states
are uniform on the unit sphere in $\C^{30}$.

\begin{table}[!htb]
\centering\small
\caption{SB state estimates for 300 simulations per group. We report
mean Wigner RMSE at cell centers ($10^{-3}$), mean fidelity with a
$95\%$ bootstrap interval, minimum fidelity and count above $0.98$.}\label{tab:transfer}
\begin{tabular*}{\linewidth}{@{\extracolsep{\fill}}lrcrr@{}}
\toprule
Test states & RMSE & \OurMethod{Mean $F$ [interval]} & Min.\ $F$ & $F>0.98$\\\midrule
Depths 1--6 & 7.836 & $0.99495\ [0.99456,0.99534]$ & 0.98385 & 300\\
Depths 7--12 & 10.666 & $0.99120\ [0.99094,0.99146]$ & 0.98204 & 300\\
Cat states & 6.856 & $0.99088\ [0.98206,0.99708]$ & 0.15793 & 295\\
Haar states & 10.155 & $0.99096\ [0.99073,0.99118]$ & 0.98238 & 300\\
Vacuum admixture & 35.182 & $0.80782\ [0.80151,0.81440]$ & 0.69137 & 2\\
\bottomrule
\end{tabular*}
\end{table}

Fidelity exceeds $0.98$ on all 600 deeper circuits and Haar states
(Table~\ref{tab:transfer}). For a shallow-circuit state $\psi$
mixed with $20\%$ vacuum, a pure estimate can achieve at most
$\lambda_{\max}(\rho)=(1+\sqrt{1-0.64(1-|\langle0,\psi\rangle|^2)})/2$.
Mean fidelity on these mixtures is $0.80782$, compared with a mean
upper bound of $0.84776$.

\emph{Cat states.}
The median fidelity is $0.99780$, but five cats have $F\le0.98$
($1.67\%$, exact $95\%$ interval $[0.54,3.85]\%$). These five
account for $72.6\%$ of the total infidelity and $65.9\%$ of the
squared error in the off-diagonal entries. Two of the five start
with fidelity below $0.19$. In two others the likelihood update
reduces fidelity
from $0.99242$ to $0.89611$ and from $0.99324$ to $0.97563$.

On 600 additional cat states, the parity residual
(Appendix~\ref{app:phase}) triggered six restarts. All six restored
$F>0.98$, reducing failures from nine to three (two-sided exact
McNemar test, $p=0.03125$). Mean fidelity rose from $0.98900$ to
$0.99538$ and mean Wigner RMSE fell from $0.00720$ to $0.00615$.
The worst estimate, with fidelity $0.000722$, had a residual
statistic of $1.024$, below the restart threshold of $1.25$.

\emph{Interference between grid points.}
To see why the residual can be small, consider a separate pair
of even and odd cats with real $\alpha=\pi/(4\Delta)$, where
$\Delta=10/(17\sqrt2)$ is the grid spacing in $\beta$.
Before truncation the interference factor $\cos(4\alpha\Im\beta)$ vanishes at every sampled ordinate,
a half-integer multiple of $\Delta$. At 30 levels the projectors
$P_\pm$ are orthogonal, yet
$g_*(P_+)\le\|\mathcal A(P_+-P_-)\|_2<0.002412$ in parity units.
With equal priors and 1,000 shots per site, every state estimator
has mean infidelity above $0.479$ (Appendix~\ref{app:phase}).
One parity measurement at the origin distinguishes this pair exactly.

\Needspace{7\baselineskip}
\subsection{Contributions to pure-state reconstruction}\label{sec:ablate}\leavevmode\par\nopagebreak[4]
\subsubsection{Fixed and learned penalties}\label{sec:penalty}
We isolate the penalty in \eqref{eq:learn} by setting $g=0$ on
1,800 new noisy SNAP circuits, 300 per depth. With the training
sample of Sec.~\ref{sec:transfer} fixed, all methods use the same
initial estimate, line search and limit of three further steps.

Learning the weights from angular moments lowers mean Wigner RMSE
from $0.010922$ to $0.008096$ ($25.9\%$) and mean infidelity
from $0.008260$ to $0.005232$ ($36.7\%$) relative to fixed weights.
The paired reductions and $95\%$ intervals, in units of $10^{-3}$,
are $2.825\ [2.738,2.913]$ and $3.028\ [2.930,3.126]$, respectively.
Learning from Fock populations gives similar errors, $0.008101$ and
$0.005234$. The paired RMSE difference (Fock minus angular) is
$4.75\times10^{-6}$ with a $95\%$ interval of
$[-3.70,13.33]\times10^{-6}$.

\subsubsection{Recovery of coherence}\label{sec:coherence}
By the Wigner isometry (Sec.~\ref{sec:form}), the coherences
contribute $D_{\rm coh}=\sum_{j\ne k}|\widehat\rho_{jk}-\rho_{jk}|^2$
to the squared error, with the remainder due to the populations.
For \eqref{family}, the decoder of Sec.~\ref{sec:bridge} gives
$D_{\rm coh}=2(\widehat F-F_c)^2$. Relative to the initial estimate,
the SB state estimator reduces mean $D_{\rm coh}$ by $24$--$43\%$
for the pure states in Table~\ref{tab:transfer} and by $4\%$
for mixtures with the vacuum (Table~\ref{tab:coherence}).

\begin{table}[!htb]
\caption{Mean $D_{\rm coh}$ in units of $10^{-3}$. The last column
gives the relative decrease and a paired $95\%$ bootstrap interval
over the 300 states in each group.}\label{tab:coherence}
\centering\small
\begin{tabular}{@{}lrrc@{}}\toprule
Test states&Initial&\OurMethod{SB}&Decrease (\%)\\\midrule
Depths 1--6 &16.374&9.689&$40.8\ [36.7,44.9]$\\
Depths 7--12 &22.562&17.062&$24.4\ [21.8,26.9]$\\
Cat states &23.373&13.367&$42.8\ [27.0,67.6]$\\
Haar states &30.235&17.497&$42.1\ [40.3,43.9]$\\
Vacuum admixture &117.708&112.671&$4.3\ [3.1,5.6]$\\
\bottomrule
\end{tabular}
\end{table}

\subsubsection{Sensitivity to relative phases}\label{sec:phasecontrol}
Theorem~\ref{thm:moments} gives local uniqueness for almost every
pure state on the circles used by the regressor. To quantify phase
sensitivity before regression, we hold the populations fixed and
differentiate $Q_\ell/E_\ell^2$ with respect to the 30 phases.
We restrict the Jacobian to the orthogonal complement of the two
symmetry directions $(1)_j$ and $(j)_j$. Its smallest singular
value measures the first-order change in the normalized moments
along the unit phase direction to which the moments are least sensitive.

For the 300 exact Haar states in Table~\ref{tab:transfer}, we compare
60 vacuum moments at $t=(i+1/2)/2$, $0\le i<60$, with 30 vacuum
and 30 one-photon moments at $t=i+1/2$, $0\le i<30$.
Including the derivative increases the smallest singular value
for every state. Its median rises from $5.89\times10^{-10}$ to
$1.17\times10^{-3}$ (Appendix~\ref{app:phase}). The ratio of the medians,
about $2\times10^6$, measures the gain in local phase sensitivity
at a fixed total of 60 fourth moments. The reconstruction errors in
Sec.~\ref{sec:penalty} also depend on how the regressor uses these
moments in the presence of shot noise.

A $\pi$ rotation preserves the populations and reverses the sign
of the first angular harmonic. To test whether orientation helps predict the
penalty, we use 1,500 circuits and their rotations. We replace four
moment inputs by the real and imaginary parts of the normalized
first harmonic for the displaced vacuum and
one-photon probabilities (Appendix~\ref{app:phase}). Mean infidelity
rises from $0.005306$ to $0.005313$ and mean $D_{\rm coh}$ from
$0.009971$ to $0.009984$. The paired increases
with $95\%$ intervals are $0.78\ [0.38,1.21]$ and $1.35\ [0.66,2.03]$
in units of $10^{-5}$.

\subsubsection{Subspace selection without training}
For the subspace estimator of Sec.~\ref{sec:tier} we test the effect
of including $j_1$ in \eqref{eq:gram}. We choose the Laguerre and Gabor
bases and penalties on the 60 circuits of Fig.~\ref{fig:circuits}
and compare all methods on 120 new circuits, 20 per depth.
The last four estimators in Table~\ref{tab:test} impose purity.

\begin{table}[!htb]
\caption{Prediction on 120 circuits. Mean RMSE and paired differences
(row minus last row) are in units of $10^{-3}$, with $95\%$
bootstrap intervals for mean differences. Wins count lower errors for the last estimator
among untied pairs. Sign-test $p$-values use Holm's correction.}\label{tab:test}
\centering\small
\begin{tabular}{@{}lrrcr@{}}
\toprule
Method & RMSE\,\MetricDown & Difference [interval] & Wins & $p_{\rm adj}$\\
\midrule
Bilinear &47.626&$38.580\ [36.428,40.735]$&120/120&$<10^{-15}$\\
Laguerre regression &49.235&$40.189\ [37.344,43.026]$&120/120&$<10^{-15}$\\
Gabor regression &45.258&$36.211\ [33.124,39.355]$&120/120&$<10^{-15}$\\
Mixed-state likelihood &23.810&$14.764\ [13.709,15.832]$&120/120&$<10^{-15}$\\
\midrule
Full pure-state fit &15.744&$6.698\ [5.468,8.013]$&71/76&$<10^{-14}$\\
Number basis &8.713&$-0.334\ [-0.528,-0.147]$&43/120&0.00489\\
\OurMethod{SB subspace, values only} &9.244&$0.198\ [0.097,0.303]$&77/120&0.00489\\
\OurMethod{SB subspace, with derivatives} &9.046&---&---&---\\
\bottomrule
\end{tabular}
\end{table}

Adding first covariant derivatives lowers mean RMSE by $2.1\%$
relative to values alone. The derivative subspace beats the value-only subspace on 77 of
120 circuits and the number basis on 43. Both sign tests give
$p=0.00489$ after Holm correction, with opposite effects.
Mean infidelities for the Fock,
value-only and derivative subspaces are $0.00594$, $0.00657$ and
$0.00633$, respectively. The full and derivative fits converge to
the same iterate on 44 circuits.

\Needspace{7\baselineskip}
\subsection{Interference and lattice selection}\label{sec:interference}\leavevmode\par\nopagebreak[4]
\subsubsection{The locations of interference peaks}
\begin{figure}[tbp]
\centering\includegraphics[width=0.92\linewidth]{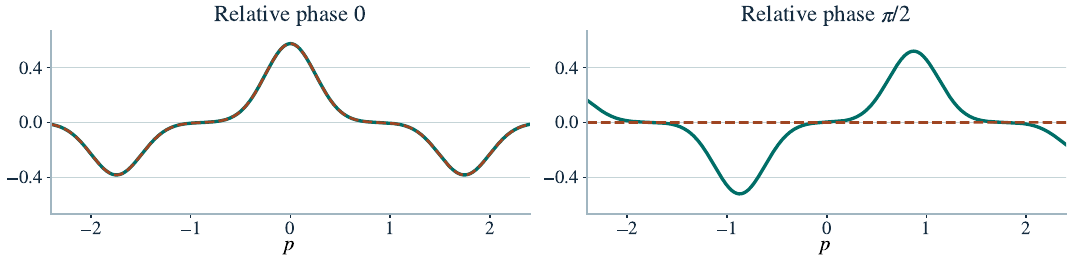}
\caption{A cut through the Wigner function at $x=0.88$, near the first intermediate center. The two combs have equal coefficient magnitudes before normalization and $\sigma=0.36$. The field (solid) and its even part (dashed) coincide at phase zero. At phase $\pi/2$ the even projection loses the odd component.}\label{fig:phase}
\end{figure}

We check the four distances in Theorem~\ref{thm:comb} by projection in $x$ on a mesh of spacing $0.032$ in $[-16,16]^2$. Over 192 simulated fields the largest difference between the two quadrature calculations is below $2\times10^{-15}$. Figure~\ref{fig:phase} shows the component lost under reflection in $p$.

For a finite set $T$ of test sites in the known coordinate system, intersect each orbit of the coordinate reflections with $T$. Let $QW$ equal the average over each nonempty intersection. Every field $H$ even in both coordinates satisfies
\[
 \operatorname{MSE}_T(W,H)=|T|^{-1}\norm{W-QW}_{\ell^2(T)}^2+
                         \operatorname{MSE}_T(QW,H).
\]
The cross term vanishes within each intersection. This form is needed because the sampling indices $0,3,\ldots,78$ reflect to $80,77,\ldots,2$.

\begin{table}[tbp]
\caption{Controlled fits at known angle, center and width. Each row averages 64 RMSEs at unobserved sites. The lower bound in the second column applies to every field even in both coordinates.}\label{tab:factor}
\centering\small
\begin{tabular}{@{}lrrrrr@{}}\toprule
Phase & Lower bound & Coarse, even & Coarse, free & Fine, even & Fine, free\\\midrule
$0$ & 0.00000 & 0.06010 & 0.06029 & 0.00845 & 0.01060\\
$\pi/2$ & 0.06010 & 0.06158 & 0.06031 & 0.06164 & 0.01061\\\bottomrule
\end{tabular}
\end{table}

We use 64 widths drawn uniformly from $[0.28,0.46]$ and both phases for each width. In \eqref{eq:comb} we set $J=6$ and take coefficient magnitudes proportional to $\exp(-\pi\sigma^2j^2/2)$. All four regressions use the same $27^2$ observations, 1,000 shots per site, scale $\sigma/\sqrt2$, derivative weight $0.12$ and ridge penalty $0.05$. The centers span $[-4h,4h]$ at spacing $2h$ or $h$ in $x$ and $[-5h,5h]$ at spacing $h$ in $p$. For the even fits we average the basis functions over the reflections.

At phase zero, adding intermediate centers reduces the error of the even fit for all 64 widths (Table~\ref{tab:factor}). At phase $\pi/2$, the lower bound for an even fit is $0.06010$. On the fine lattice the mean RMSE falls from $0.06164$ to $0.01061$ when we remove the symmetry constraint. The decrease holds for all 64 widths.

\subsubsection{Simulated grid states}
Each of ten matched triples comprises an even comb, a translated and rotated copy, and an equal-weight superposition with the same translation and rotation and a uniform relative phase. We sample widths uniformly on $[0.28,0.46]$, angles uniformly on $[-15^\circ,15^\circ]$ and displacements uniformly in a disk of radius $0.30$. We train our implementation of the DNN separately on each set of $27^2$ input values with seed 11.

\begin{table}[!htb]
\caption{Prediction at withheld sites for ten profiles per group. The last column gives the mean paired RMSE difference (DNN minus SB) and its 95\% percentile interval. All entries are multiplied by $10^3$.}\label{tab:local}
\centering\small
\begin{tabular}{@{}lrrrc@{}}\toprule
Preparation & Bicubic & Local DNN & \OurMethod{SB} & Difference [interval]\\\midrule
Aligned &18.60&52.84&\Gain{4.68}&$48.16\ [45.03,52.38]$\\
Displaced and rotated &18.63&57.84&\Gain{4.85}&$52.99\ [49.27,56.91]$\\
Superposition &18.33&61.15&\Gain{9.76}&$51.39\ [48.23,54.90]$\\\bottomrule
\end{tabular}
\end{table}

The SB Wigner estimator has lower RMSE and higher cosine similarity
than the local DNN on all 30 profiles (Table~\ref{tab:local}).
For each group the paired RMSE sign test gives $p=0.00586$ after
Holm correction. Bicubic interpolation also improves on the DNN
in mean RMSE. On superpositions the coarse lattice alone gives
$0.06381$. Adding intermediate centers and relaxing reflection
symmetry lowers this to $0.00976$.

The grid overlap ranks the predictions differently. The DNN gives
$G>1$ on 24 profiles and SB gives a larger $G$ than the DNN on
only two. By \eqref{eq:grid}, increasing the amplitude of a
prediction can raise its overlap even when the pointwise errors grow.

\subsubsection{Lattice orientation and refinement}
For basis states, a rotation of $10^\circ$ raises RMSE from
$0.00543$ to $0.02467$ if we assume fixed axes. On 64 subsequent
triples, estimating the axes and refining the lattice reduces mean
RMSE from $0.02715$ to $0.00465$ on basis states, from $0.05248$
to $0.00967$ on equal-weight superpositions and from $0.04490$
to $0.00970$ on random-weight superpositions.

We next draw 128 triples with the same distributions of widths,
angles and displacements. Each triple contains a logical basis
state on a randomly chosen sublattice and two superpositions
with a common uniform relative phase. Their weights are equal
in one case and $\sqrt{1-u},\sqrt u$ in the other, with $u$
uniform on $[0,1]$. We apply the Gaussian envelope and normalize
in $L^2(\R)$. Each input is $2/\pi$ times the mean of 1,000 parity shots.

\begin{figure}[!htb]
\centering\includegraphics[width=0.97\linewidth]{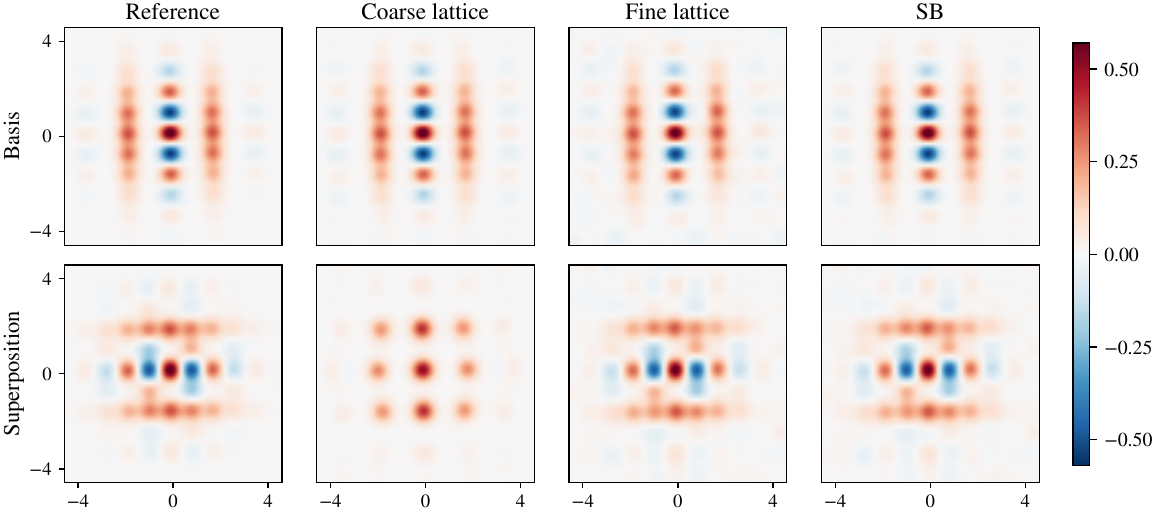}
\caption{SB Wigner estimates for a basis state and a superposition at the same width, displacement and rotation. The middle columns use the coarse and fine lattices. The last column uses the refinement rule \eqref{eq:switch}. Both rows share a color scale and coordinates $(x,p)$.}\label{fig:fields}
\end{figure}

\begin{table}[!htb]
\centering\small
\caption{Mean RMSE ($10^{-3}$) on 128 matched triples. The full estimator switches from the coarse to the fine lattice when \eqref{eq:switch} holds. The last row counts these refinements.}\label{tab:gabl}
\begin{tabular}{@{}lrrr@{}}\toprule
Estimator & Basis & Equal weights & Random weights\\\midrule
Bicubic interpolation &19.641&19.571&19.640\\
Set angle and displacement to zero &45.520&45.534&45.508\\
Coarse lattice only &4.671&70.376&49.354\\
Fine lattice only &9.663&9.605&9.656\\
Omit intermediate centers in second fit &4.671&60.842&48.006\\
Values alone &6.668&10.073&10.151\\
\OurMethod{SB with lattice refinement} &4.671&9.605&9.671\\\midrule
Number of refinements &0&128&125\\\bottomrule
\end{tabular}
\end{table}

Fixing the angle and displacement at zero leaves the widths free.
We reevaluate \eqref{eq:switch} in this comparison. To isolate the
intermediate peaks in Fig.~\ref{fig:fields}, we fix the geometry
and lattice choice and remove the odd $x$ centers. For equal
weights this raises mean RMSE by a factor of $6.33$, an increase
of $0.05124$ ($95\%$ interval $[0.05098,0.05147]$).
Always using the fine lattice more than doubles the error on
basis states. For random weights it slightly reduces mean error,
with only three profiles changing.

Without spatial derivatives, recomputing the residual in
\eqref{eq:switch} selects the original lattice on all 384 profiles.
Table~\ref{tab:gabl} therefore gives a single row for values alone. Including spatial derivatives reduces mean RMSE by $1.997$ on basis states, $0.467$ on equal-weight superpositions and $0.480$ on random-weight superpositions in the units of Table~\ref{tab:gabl}. On the coarse lattice this comparison also includes the mixed
derivative. The respective $95\%$ intervals are $[1.804,2.194]$, $[0.395,0.543]$ and $[0.403,0.561]$. Errors decrease on 128, 127 and 125 of the 128 profiles, respectively. All three adjusted $p$-values are below $10^{-30}$.

\Needspace{7\baselineskip}
\subsection{Precision at fixed measurement budgets}\label{sec:verify}\leavevmode\par\nopagebreak[4]
\subsubsection{Binary and fully resolved counts}
Theorem~\ref{compare} gives the asymptotic number of copies
required at fixed precision for each readout. We first evaluate the information per copy for the proposed
readouts and then compare their finite-sample errors on a fixed grid.
For $n=4^j$, $j=3,\ldots,12$, we use $K=n/4$ and the displacements
specified after Theorem~\ref{compare}. At $c=0$, the scaled Fisher
information $n^{1/4}I$ ranges from $0.1855$ to $0.2105$ for the
sign mask. For the full record, $(n/\log n)^{1/4}I$ ranges from
$0.2448$ to $0.2849$ [Fig.~\ref{fig:scaling}(a,b)].

\begin{figure}[tbp]
\centering\includegraphics[width=0.94\linewidth]{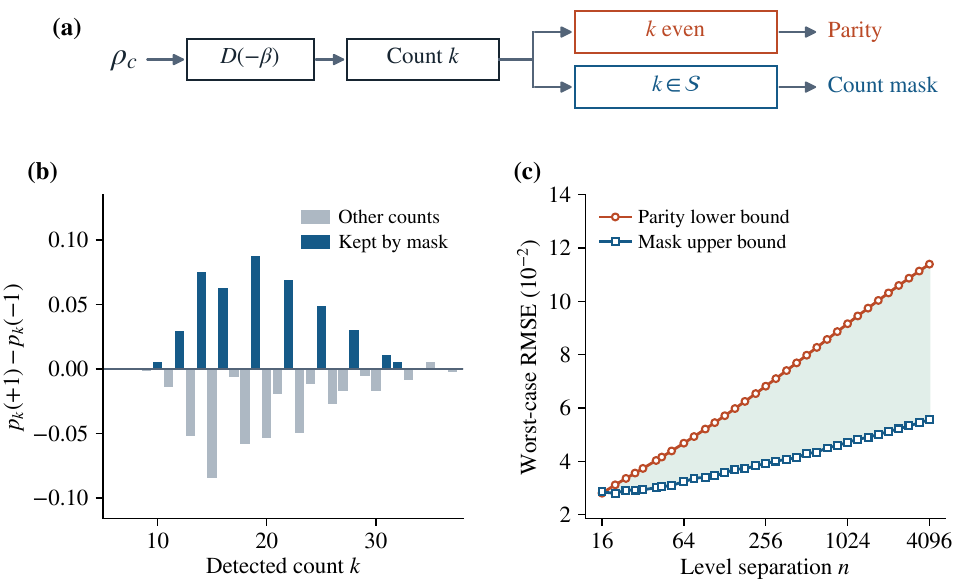}
\caption{Binary readout after displacement. (a) One bit records whether the count is even
or, in the second scheme, whether it belongs to a chosen set. (b) Difference between the count probabilities
at $c=1$ and $c=-1$ for $n=64$ and $|\beta|^2=19.648$. The ten dark
bars form one event. (c) Risk bounds at $N=1{,}000$ copies.
Markers denote the evaluated designs.}\label{fig:counts}
\end{figure}

\begin{figure}[tbp]
\centering\includegraphics[width=0.99\linewidth]{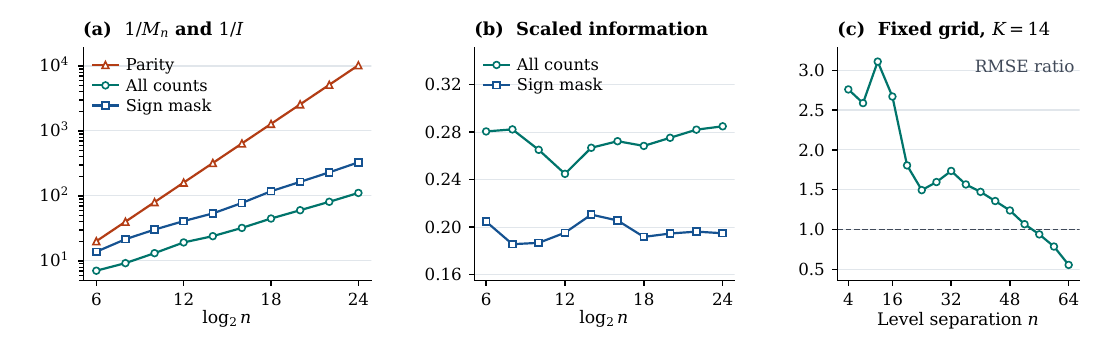}
\caption{(a) Inverse squared parity response $1/M_n$ and inverse
Fisher information at $c=0$ for the sign mask and full count record.
(b) Information scaled by the copy counts in Theorem~\ref{compare}.
(c) Ratio of the parity lower bound to the mask upper bound for
RMSE on a fixed $18^2$ grid. A ratio above one favors the mask.}\label{fig:scaling}
\end{figure}

The finite search for a binary mask in Fig.~\ref{fig:counts}(c) allows counts
above $n/4$. The shrinkage bound \eqref{risk} falls below the
parity lower bound at 32 of 33 separations, with $n=16$ the sole exception.
At $n=64$, independent bit flips with known probability $5\%$
change $(b,a)$ to $(0.05+0.9b,0.9a)$ and raise the
upper bound for the $K=32$ mask to $0.0370$.

\subsubsection{A fixed displacement grid}
On the fixed $18^2$ grid with $K=14$ and 1,000 copies per site,
the mask upper bound falls below the minimax parity lower bound
for $n=4,8,\ldots,52$. Weighted parity gives
lower worst-case RMSE for $n=56,60,64$ [Fig.~\ref{fig:scaling}(c)].
For $n=24,28$, multiplying fidelity RMSE by $2\|V\|_T=0.12578,0.12871$,
respectively, gives Wigner RMSE at the $17^2$ cell centers
(Sec.~\ref{sec:bridge}). Table~\ref{tab:fixed} gives both errors
on the same records without clipping $\widehat F$.

\begin{table}[!htb]
\caption{Fidelity and Wigner RMSE ($10^{-3}$) for \eqref{family}
with 324,000 copies. We round worst-case bounds outwards. Monte Carlo
(MC) columns give the largest RMSE over 41 values of $c$, with 10,000
trials per value. This empirical maximum can exceed the analytic
bound because of sampling variation. For $W$ we average squared errors
over trials and test sites before taking the square root.}\label{tab:fixed}
\centering\small
\begin{tabular}{@{}clcrrrr@{}}\toprule
$n$&Counts in mask&Target&\OurMethod{Mask upper}&Parity lower&\OurMethod{Mask MC}&Parity MC\\\midrule
24&$5,7,9,10,13,14$&$F$&6.150&9.187&\Gain{6.215}&9.659\\
&&$W$&0.774&1.155&\Gain{0.782}&1.215\\\addlinespace
28&$6,8,11,14$&$F$&5.575&8.893&\Gain{5.641}&9.287\\
&&$W$&0.718&1.144&\Gain{0.726}&1.195\\\bottomrule
\end{tabular}
\end{table}

\subsubsection{Stability of a fitted state}\label{sec:posterior}
We solve both programs in Theorem~\ref{thm:witness} for 60 SNAP
circuits, ten per depth. With 324 settings and 899 free density
matrix parameters, the smallest dual value is $0.04450$ in Wigner
units. Primal values and ratios for competing states
(Appendix~\ref{app:decoder}) agree with the dual values to within
$2.23\times10^{-6}$ and $2.49\times10^{-6}$, respectively.
For exact data, reconstructed grid overlaps agree with $G(W,W)$ to
within $1.5\times10^{-15}$ and average $0.996342$.

\begin{figure}[tbp]
\centering\includegraphics[width=0.90\linewidth]{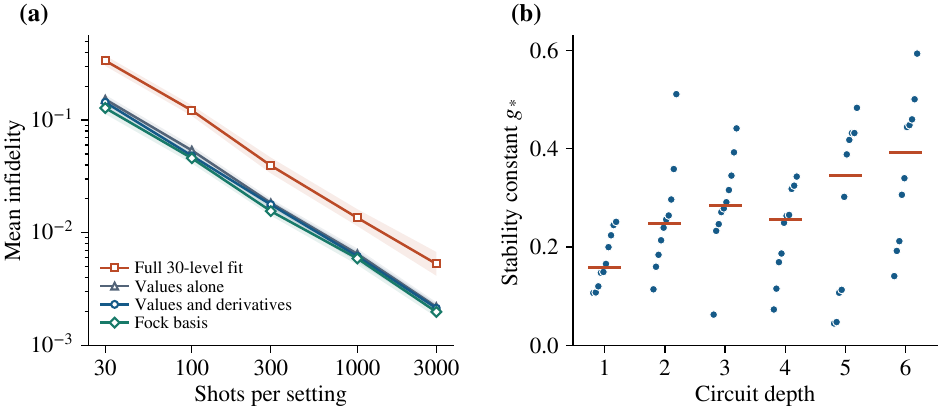}
\caption{Simulated displacement and SNAP circuits. (a) Mean infidelity
and pointwise $95\%$ intervals from $10{,}000$ bootstrap resamples
of circuits within depth. The three lower curves select among the
same five dimensions. (b) Sharp stability constants for noiseless
estimates in Wigner units. Each point represents a circuit.
Horizontal lines mark medians.}\label{fig:circuits}
\end{figure}

At 1,000 shots per setting, selecting a subspace with values and
first derivatives reduces mean infidelity from $0.01355$ for the
full 30-level estimate to $0.00617$ (paired reduction $0.00738$,
$95\%$ interval $[0.00524,0.01010]$). Values alone give $0.00648$
and the number basis $0.00590$. The interval for the difference
(number basis minus derivative subspace) is $[-0.00070,0.00018]$
(Fig.~\ref{fig:circuits}).

We evaluate the infidelity bound \eqref{eq:posterior} for each
derivative subspace estimate (Appendix~\ref{app:cert}).
At 1,000 shots per site the bound exceeds one on all 60 circuits
even with the actual noise norm. At 3,000 shots it falls below one
on nine circuits. Substituting a simultaneous $95\%$ confidence
radius for the noise norm gives six bounds below one and a median
of $1.71$ over all 60.

To test the witness directly, we randomly split the same 3,000
shots at each site, using 1,000 to estimate the state and its
witness and 2,000 to evaluate the witness. The simultaneous $95\%$
upper bounds in \eqref{eq:postsplit} fall below one on 59 circuits
and have median $0.213$. All 60 cover the actual infidelity.
Reserving shots for the witness increases mean infidelity from
$0.00214$ to $0.00620$.

\subsubsection{Displacement phases and the two ion scans}\label{sec:ion}
\begin{figure}[tbp]
\centering\includegraphics[width=0.86\linewidth]{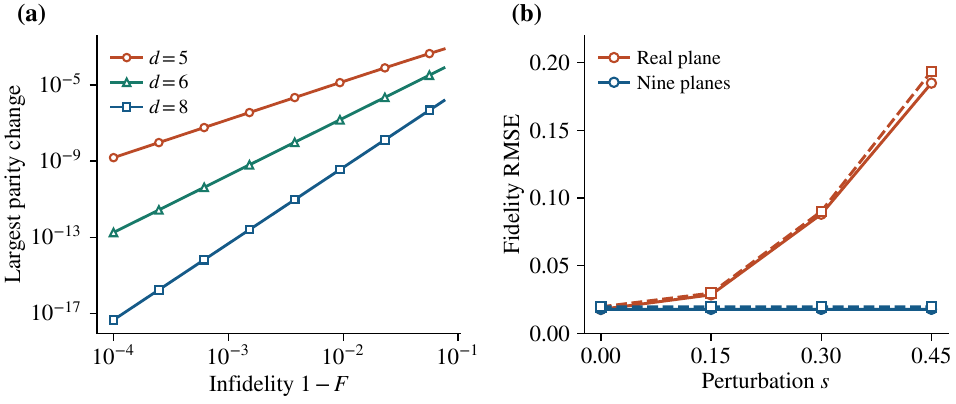}\par
\includegraphics[width=0.86\linewidth]{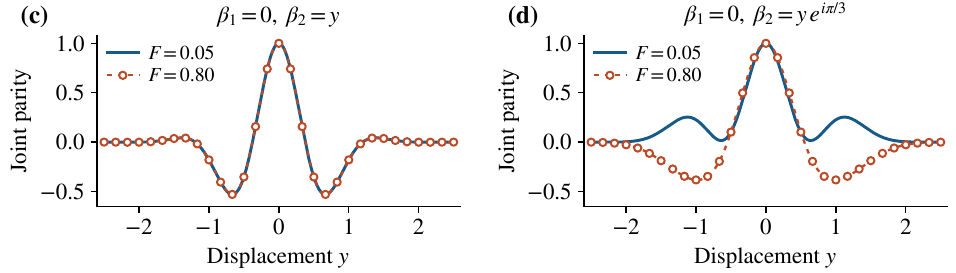}
\caption{Joint parity and displacement phase for ideal measurements.
(a) Maximum change on the real grid along \eqref{orbit} for $\ket{1,1}$.
(b) RMSE at fixed shot budget on one or nine planes at $d=6$ for
$\ket{1,1}$ (circles) and $\ket{2,1}$ (squares). (c,d) Two states
with different fidelities to $\ket{1,1}$ have identical parity means
for real displacements. A phase shift of $\pi/3$ in the second mode
distinguishes them.}\label{fig:plane}
\end{figure}

For $\ket{1,1}$, parity deviations in \eqref{orbit} scale as
$(1-F_P)^L$ with $L=2,3,4$ at $d=5,6,8$, respectively
[Fig.~\ref{fig:plane}(a)]. At $d=6$ and $s=0.30$, spreading 297
shots per site over nine planes (33 each) with unchanged radial
weights reduces fidelity RMSE from $0.0880$ to $0.0178$ for
$\ket{1,1}$ and from $0.0901$ to $0.0197$ for $\ket{2,1}$.

For $\psi_s,\phi_s$ in Appendix~\ref{app:plane} at $d=6$,
$s^2=3/5$ and $\xi=\ket{1,1}$, the ideal scans agree to within
$3\times10^{-16}$ at all $61^2$ real settings. Rotating the second
displacement by $\pi/3$ separates the parity means by as much as
$0.622$ on the same grid. For the adjacent-level construction in
Appendix~\ref{app:plane}, the largest real-plane discrepancy across
all 145 eligible targets at $d=3,4,5,6,8$ was below $3\times10^{-16}$.

The two trapped-ion scans of Jeon et al.~\cite{jeon,iondata},
available on Zenodo, use one real plane with 300 shots at each
of $61^2$ sites. With unknown common readout offset and contrast
and no other systematic error, the simultaneous $95\%$ lower bound
on fidelity to $\ket{1,1}$ falls from $0.718$ at $d=3$ to $0.301$
at $d=4$. At the tested cutoffs $d\ge5$, the witnesses
give no positive lower bound for either target (Appendix~\ref{app:ion}).

\section{Discussion}\label{sec:discussion}
For the coherence between $\ket0$ and $\ket n$, a detector that
resolves counts near $n/4$ can improve on parity even if it reports
only one bit. This advantage depends on how much coherence reaches
the detector. With transmissivity $\eta$, photon loss before
displacement multiplies the $\ket0\bra n$ element of \eqref{family}
by $\eta^{n/2}$. Joint estimation of loss and coherence would
quantify the benefit of count resolution when the populations
are unknown.

The choice of displacement matters even with ideal parity readout.
One measurement at the origin distinguishes the orthogonal cats of
Sec.~\ref{sec:transfer}. For two modes a phase shift of one displacement
separates states that agree on the entire real plane
(Fig.~\ref{fig:plane}). Both examples suggest choosing new settings
where states consistent with the current scan differ most.

Once the scan is fixed, the choice of angular moments affects how
well a small change in relative phase can be detected in the
estimated wave function. Theorem~\ref{thm:moments} gives a local
uniqueness result for the collection of moments across radii.
The regressor uses only a few nearby radii for each penalty, and its
target depends on the population and the noise variance at that
level. On shallow circuits, learning the penalties substantially
reduces the error relative to fixed weights, but using populations
alone gives nearly the same accuracy. A natural next step is to use
the derivative moments across all radii to estimate relative phases
jointly and to study the resulting error at finite shot counts.

For grid states, intermediate peaks matter most for logical
superpositions. Testing the accuracy of the inferred logical
populations requires an independent reference. Tang et al.~\cite[Appendix IX F.3]{tang} report mean
fidelity $0.87329$ to their full-scan estimates at $d=32$. A paired
comparison requires their predictions and position-dependent readout
calibration. The resonator data illustrate why independent checks
are valuable. After calibration, agreement with the full scan
improved on 62 subsets for which prediction error also increased
(Fig.~\ref{fig:prlsnap}).

\subsection*{Data and Code Availability}
M. Kudra supplied the resonator measurements for Fig.~4 of
Ahmed et al.~\cite{ahmed}. We obtained the Wigner arrays and
QST-CGAN notebooks from their GitHub repository
\texttt{quantshah/qst-cgan}, commit \texttt{70974f7}~\cite{data}.
The two trapped-ion fluorescence records are in Jeon et al.'s
Zenodo dataset~\cite{jeon,iondata}, \paperdoi{10.5281/zenodo.17626177}.
For the grid-state experiment of Sivak et al.~\cite{sivak}, we
digitized the scans and DNN predictions in Figs.~8 and 14 of
Tang et al.~\cite{tang} (v1). We also digitized the resonator DNN
predictions in their Fig.~16 and the QST-WFlow error curve in
Fig.~3 of Dugan et al.~\cite{dugan} (v1). The numerical archive includes simulated
records and individual errors. The scripts and \texttt{Data\_index.txt}
identify the inputs for each experiment.

\subsection*{Disclosure on AI Use}
The author used ChatGPT and Codex (OpenAI) to proofread and polish the English,
help revise and review the code, check for potential data leakage, and
assist in preparing the figures.

\FloatBarrier
\begingroup
\linespread{0.955}\selectfont
\setlength{\abovedisplayskip}{4pt plus 1pt minus 2pt}
\setlength{\belowdisplayskip}{4pt plus 1pt minus 2pt}
\appendix
\section{Identification from photon counts on circles}\label{app:rings}
In Sec.~\ref{sec:counts}, each angular harmonic of a count probability
probes one diagonal of the density matrix. At cutoff $d\ge2$, $2d-1$ equally spaced
angles per radius separate the modes $-(d-1),\ldots,d-1$. We call
the radii generic if their squares lie outside a proper algebraic set.

\begin{prop}\label{rings}
At $R$ generic radii, the probabilities $p_0,\ldots,p_K$ determine
every trace-one state if and only if $R(K+1)\ge d-1$. Below this
threshold some full-rank states have identical count probabilities
at every angle.
\end{prop}
\begin{proof}
Write $t=|u|^2$ and $(m)_j=m(m-1)\cdots(m-j+1)$ with $(m)_0=1$. Define
\[
 P_k(m,t)=\sum_{j=0}^k \binom{k}{j}(m)_j(-t)^{k-j}.
\]
For $u\ne0$, \eqref{jet} gives $j_{km}(u):=j_k(u)\ket m=e^{-t/2}u^{m-k}P_k(m,t)/\sqrt{k!m!}$.
After removing the common factor $e^{-t}t^{q/2-k}/k!$, the angular coefficient of order $q\ge0$ is
\[
 \sum_{m=0}^{d-q-1} t^m P_k(m,t)P_k(m+q,t)
 \frac{\rho_{m+q,m}}{\sqrt{m!(m+q)!}} .
\]
Assume $R(K+1)\ge d-1$. For $q>0$ take $d-q$ rows from successive radii in blocks of size at most $K+1$, starting with $k=0$ in every block. For $q=0$ take $d-1$ rows and append the trace row, with entries $m!$ after the displayed scaling.

For the lexicographically lowest monomial in the squared radii,
assign each block in turn the smallest remaining column indices $m$.
The trace row, if present, takes the last column. For a block of size $b$, the constant terms of the polynomial
factors are
\[
 (m)_k(m+q)_k=\prod_{\ell=0}^{k-1}\big[m(m+q)-\ell(\ell+q)\big],
 \qquad 0\le k<b .
\]
These are monic polynomials of degrees $0,\ldots,b-1$ evaluated at
distinct nodes $m(m+q)$. The coefficient of the lowest monomial is
therefore a product of nonzero Vandermonde determinants and, for
$q=0$, the last trace entry. The minors for all $q$ are simultaneously
nonzero at generic radii. Hermiticity supplies the negative harmonics.

Conversely, each radius gives at most $K+1$ constraints on traceless
diagonal matrices. If $R(K+1)<d-1$, some nonzero traceless
diagonal matrix $H$ lies in the kernel. For small $\delta>0$ the states $I/d\pm\delta H$ have full rank
and identical data.
\end{proof}

\section{Proofs of Theorems~\ref{transition} and~\ref{compare}}\label{app:proof}
\subsection{Subcritical resolution}
Let $P_\pm$ be the count distributions of $\rho_{\pm1}$ in
\eqref{family}, including the overflow bin. Their squared Hellinger
distance is $h^2=1-\sum_j\sqrt{P_{+,j}P_{-,j}}$. At fixed $t$,
each summand is nonincreasing in $|\cos(n\theta)|$, so $\theta=0$
maximizes $h^2$.
Put $A=\sum_{k\le K}v_k^2$, $B=\sum_{k\le K}b_k^2$,
$q=1-(A+B)/2$ and $s=\sum_{k\le K}v_k b_k$.
The resolved probabilities $(v_k\pm b_k)^2/2$ and overflow
probabilities $q\mp s$ give
\begin{equation}\label{hell}
 h^2=\sum_{k\le K}\min(v_k^2,b_k^2)+q-\sqrt{q^2-s^2}.
\end{equation}
If $\min(A,B)\le1/2$, then $q\ge1/4$ and
$q-\sqrt{q^2-s^2}\le s^2/q\le4AB$. Thus $h^2\le5\min(A,B)$.

For $K\le(1/4-\epsilon)n$ we bound the smaller resolved mass.
For $t\ge n/4$, a Poisson lower-tail bound gives
$A\le e^{-2\epsilon^2 n}$. For $t\le n/4$ we use the generating
function at $x=e^{-s_0}\in(0,1)$,
\[
 \sum_{k\ge0} b_k^2 x^k=e^{-t(1-x)}x^n L_n\big(-t(1-x)^2/x\big).
\]
The left side is the squared norm in Bargmann-Fock space of
$e^{-t/2-\sqrt{tx}\,w}(\sqrt x\,w+\sqrt t)^n/\sqrt{n!}$.
Completing the square in the Gaussian weight and expanding the
polynomial gives the identity. For $y\ge0$,
$L_n(-y)\le\sum_{j\ge0}(ny)^j/(j!)^2\le e^{2\sqrt{ny}}$.
Using $Bx^K\le\sum_k b_k^2 x^k$ and $r=t/n$ gives
\[
 n^{-1}\log B\le s_0(K/n-1)-r(1-x)+2\sqrt r(1-x)/\sqrt{x}
 \le -\epsilon s_0+O(s_0^2)
\]
uniformly for $r\le1/4$, since $(1-\sqrt r)^2\ge1/4$.
For sufficiently small fixed $s_0>0$, each conditional $h^2$ is at
most $\delta=e^{-\Omega_\epsilon(n)}$. Conditioning successively
on the past gives Hellinger affinity at least $(1-\delta)^N$ for
the full record, even under randomized adaptive displacements. Thus total variation is
at most $\sqrt{1-(1-\delta)^{2N}}\le\sqrt{2N\delta}$.
Equal-prior error at most $1/4$ requires total variation at least
$1/2$, proving the lower bound in Theorem~\ref{transition}.

\subsection{The shifted displacement}\label{app:shifted}
For the binary and full-count upper bounds in Theorem~\ref{compare}
we use $t=n/4+s\sqrt n$ with $s=1/2$ and $s=\sqrt{\log n}/8$,
respectively. For $r=(n/4-k)/\sqrt n\in[0,s/2]$ put
$\lambda=n^{1/4}$, $\phi_r(y)=y^3/24+(r-s)y$ and $y_r=\sqrt{8(s-r)}$.
Uniformly on this interval,
\begin{equation}\label{eq:saddle}
 b_k=\frac{2n^{-3/8}}{\sqrt{\pi y_r}}
 \left[\cos\!\left(\lambda\phi_r(y_r)+\pi/4\right)+o(1)\right],
 \qquad |v_k|=(2/\pi n)^{1/4}e^{-(r+s)^2}(1+o(1)).
\end{equation}
For $k\le n$, \eqref{jet} gives
$b_k=e^{-t/2}\sqrt{k!/n!}\,t^{(n-k)/2}L_k^{(n-k)}(t)$,
where $L_k^{(\alpha)}$ is the associated Laguerre polynomial
(see Ref.~\cite{dunster} for uniform expansions).
Stirling's formula applied to $|v_k|=e^{-t/2}t^{k/2}/\sqrt{k!}$
gives the second estimate in \eqref{eq:saddle}. For the first,
extract the coefficient of $w^k$ in
$e^{-\sqrt t\,w}(\sqrt t+w)^n$ on $w=\sqrt t\,e^{i\theta}$.
With $A=2^ne^{-3t/2}t^{(n-k)/2}\sqrt{k!/n!}$ and
$g(\theta)=\log\cos(\theta/2)+(1-\cos\theta)/4$,
conjugate symmetry gives
\[
 b_k=\frac{A}{\pi}\int_0^\pi e^{ng(\theta)+s\sqrt n(1-\cos\theta)}
 \cos\!\left[n(\theta-\sin\theta)/4+\sqrt n(r\theta-s\sin\theta)\right]\dd\theta .
\]
For the prefactor, Stirling's formula gives
$\log(\sqrt2 A)=r^2+2rs-3s^2+O(s^3/\sqrt n)$.
Write $\theta=y/\lambda$, $h(y)=-y^4/64+sy^2/2$.
For $\theta\le1$ the errors in replacing the real exponent by $h(y)$
and the phase by $\lambda\phi_r(y)$ are
$O((y^6+sy^4)/\lambda^2)$ and $O((y^5+sy^3)/\lambda)$.
Since $g'(\theta)=-\tfrac12\tan(\theta/2)\sin^2(\theta/2)$,
$g(\theta)\le-c\theta^4$ on $[0,\pi)$ for some $c>0$, and
the contribution from $\theta>1$ is exponentially small.

For $s=1/2$ the integrated errors with weight $e^{-c' y^4+sy^2/2}$
are $O(\lambda^{-1})$ for $0<c'<\min(c,1/64)$.
The unique stationary point $y_r\in[\sqrt2,2]$ satisfies
$\phi_r''(y_r)=y_r/4$ and $h(y_r)=3s^2-2rs-r^2$.
The factor $e^{h(y_r)}$ cancels the leading exponential in $A$.
Stationary phase gives
\eqref{eq:saddle}, with a uniform remainder by integration by
parts away from a fixed neighborhood of these points.

For growing $s$, put $z=y/\sqrt s$, $u=r/s$ and $\Lambda=\lambda s^{3/2}$.
The phase becomes $\Lambda[z^3/24+(u-1)z]$. Including the prefactor
$A$, the leading amplitude is
\[
 2^{-1/2}\exp\{s^2[u^2+2u-3-z^4/64+z^2/2]\}.
\]
The exponent vanishes at $z=\sqrt{8(1-u)}$ and is at most
$s^2(1+u)^2\le(9/256)\log n$. For sufficiently large fixed $M$,
the exact and approximating integrals over $z>M$ are $O(n^{-2})$ by the quartic bound. On $[0,M]$
the $C^2$ norm of the amplitude is at most $n^{9/256}$ times a
polynomial in $\log n$. The errors in the real exponent and phase
are $O_M(s^3/\sqrt n)$ and $O_M(s^{5/2}/\lambda)$.
Uniformly for $0\le u\le1/2$, stationary phase has remainder
$O(\Lambda^{-1})$ times the $C^2$ norm. Indeed, near the stationary
point change variables to a quadratic phase and subtract the value
of the amplitude at that point times a smooth cutoff. The remainder has a
factor of the new coordinate, permitting one integration by parts.
Both the Taylor and stationary phase errors in the $z$ integral are
$O(n^{-55/256}(1+\log n)^C)=o(\Lambda^{-1/2})$ for some $C$.
This proves \eqref{eq:saddle} in the second case.

The derivative of $\lambda\phi_r(y_r)$ with respect to $r$ is
$\lambda y_r\asymp\lambda\sqrt s$. Over $[0,s/2]$ there are
$\Omega(\lambda s^{3/2})$ intervals of length $\gtrsim1/(\lambda\sqrt s)$
on which the cosine exceeds $1/2$. The even counts have spacing
$2/\sqrt n$ in $r$, so $\Omega(s\sqrt n)$ even counts lie in these
intervals. For $s=1/2$ each contributes $\gtrsim n^{-5/8}$ to
$a$ for $\mathcal S_n^+$, and all other selected terms are positive.
Thus $I\ge4a^2\gtrsim n^{-1/4}$.

For growing $s$ the same counts have $b_k^2\gtrsim n^{-3/4}s^{-1/2}$
and $v_k^2\gtrsim n^{-1/2-9/128}$. Let $p_c$ denote the full
count law at phase zero, including overflow. On the support of $p_0$
write $X=(\partial_c p_c)/p_0$ for the score at zero. The information satisfies
\[
 I=\E_0 X^2\ge\sum_{k\le K}\frac{2v_k^2b_k^2}{v_k^2+b_k^2}
 \ge\sum_{k\le K}\min(v_k^2,b_k^2)\gtrsim n^{-1/4}\sqrt{s}.
\]
Since $p_c=p_0(1+cX)$ and $|X|\le1$, $\E_c X=cI$ and
$\E_c X^2\le2I$. Hence $(1+\overline X/I)/2$ has worst-case mean
squared error $O((n/\log n)^{1/4}/N)$.

\subsection{Lower bound for the full count record}\label{app:critical}
At $K=\lfloor n/4\rfloor$, testing $\rho_1$ against $\rho_{-1}$ with
equal priors and error at most $1/4$ requires $\Omega((n/\log n)^{1/4})$
copies even with all $K+2$ outcomes. In the generating function for
$\sum_k b_k^2x^k$ use the sharper estimate
\[
 L_n(-y)\le\sum_{j\ge0}\frac{(ny)^j}{(j!)^2}
 =\frac1\pi\int_0^\pi e^{2\sqrt{ny}\cos\theta}\dd\theta
 \lesssim \frac{e^{2\sqrt{ny}}}{\sqrt{1+2\sqrt{ny}}},
\]
where $1-\cos\theta\ge 2\theta^2/\pi^2$. For $x=e^{-u}$ and
$z=2\sqrt{nt}(1-x)/\sqrt x$ this gives
\[
 B\lesssim(1+z)^{-1/2}\exp\{u(K-n)-t(1-x)+z\}.
\]
Let $L=\sqrt{\log n}$. For $n/8\le t\le n/4+\sqrt n L$, take
$u=1/(\sqrt n L)$. Then $z\asymp\sqrt n/L$, and the exponent
$u[K-(\sqrt n-\sqrt t)^2]+O(nu^2)$ is bounded above.
Thus $B\lesssim n^{-1/4}\sqrt L$. For $t<n/8$ a small fixed
$u>0$ gives exponential decay. For $t>n/4+\sqrt n L$ the Poisson
bound gives $A\le\exp[-(t-K)^2/(2t)]\le n^{-1}$ for large $n$.
Thus \eqref{hell} gives $h^2=O(n^{-1/4}\sqrt L)$ uniformly in $t$.
Successive conditioning gives the claim.

\subsection{Lower bound for binary readout}\label{app:binarylower}
At $K=\lfloor n/4\rfloor$, every adaptive protocol that records one
binary function of the resolved count and overflow requires
$\Omega(n^{1/4})$ copies for the same test. Relabel the outcomes so the
selected event $S$ excludes overflow. Write $A_S=\sum_S v_k^2$,
$B_S=\sum_S b_k^2$, $b=(A_S+B_S)/2$ and $a=\sum_S v_kb_k$.
Since $\min(A,B)=o(1)$ uniformly by Appendix~\ref{app:critical},
$b\le 3/4$ for large $n$. For $b>0$ the two Bernoulli laws with
parameters $b\pm a\cos(n\theta)$ satisfy
$h^2\le a^2/[b(1-b)]\le4a^2/b$.
If $|t-n/4|>\delta n$ for small fixed $\delta>0$, the Poisson bound for large $t$ and the generating
function bound for small $t$ give $a^2/b\le2\min(A,B)=e^{-\Omega_\delta(n)}$.
In the remaining range the terms with $k<n/4-2\delta n$ contribute
$O(\sqrt b\,e^{-c_1 n})$ to $a$ by Cauchy-Schwarz and the Poisson tail.

\Needspace{6\baselineskip}
\begin{envelopelemma}[Uniform estimate at the turning point]
Fix a sufficiently small $\delta>0$. For $|t-n/4|\le\delta n$,
$n/4-2\delta n\le k\le\lfloor n/4\rfloor$ and
$k_*=(\sqrt n-\sqrt t)^2$, we have uniformly in $n,t,k$

\begin{equation}\label{eq:envelope}
 |b_k|\lesssim n^{-1/4}(n^{1/3}+|k-k_*|)^{-1/4}.
\end{equation}
\end{envelopelemma}
\begin{proof}
Extract the coefficient in \eqref{jet} on $w=\sqrt k e^{i\theta}$.
With $R=t+k+2\sqrt{tk}\cos\theta$, the integrand for $b_k$ is
\[
 e^{-t/2}\sqrt{k!/n!}\, k^{-k/2}
 (\sqrt t+w)^n e^{-\sqrt t\,w-ik\theta}.
\]
Stirling's formula gives modulus
$(1+O(n^{-1}))(k/n)^{1/4}\exp\{[n\log(R/n)+n-R]/2\}$,
bounded with at most two monotone pieces on $[0,\pi]$.
By conjugate symmetry it suffices to integrate on this half-circle.
Outside a fixed small neighborhood $[0,\theta_0]$ of zero the modulus
is exponentially small if $\delta$ is sufficiently small. Inside it
the phase $\psi$ satisfies
\[
 \psi'=(k+\sqrt{tk}\cos\theta)(n-R)/R,\qquad
 \psi''=\sqrt{tk}\sin\theta\,[1+n(k-t)/R^2]\asymp n\theta .
\]
Set $D=|\psi'(0)|\asymp|k-k_*|$. For $D\le n^{1/3}$ the set
$|\psi'|\le H=n^{1/3}$ has length $O(\sqrt{H/n})$.
For $D>n^{1/3}$ take $H=(nD)^{1/4}/2\le D/2$. On
$|\psi'|\le H$ we then have $\theta\gtrsim\sqrt{D/n}$, so its length
is $O(H/\sqrt{nD})$. In each case integration by parts on the complement
costs $O(H^{-1})$ by monotonicity of $\psi'$ and bounded variation
of the modulus.
\end{proof}

Summing the square of \eqref{eq:envelope} over any $m$ counts in
this range gives mass $O(\sqrt{m/n})$. Group the selected counts by
$q/2<|v_k|\le q$ for dyadic $q$. Each group contains at most
$O(\sqrt n)$ counts. Indeed, the increments of $\log|v_k|$ are
$\tfrac12\log[t/(k+1)]$ and decrease by at least a constant times
$1/n$. On either side of the mode, $m\ge2$ consecutive log-amplitudes
span at least $c(m-1)(m-2)/n$, while each group spans at most
$\log 2$. A second bound on the group size is $4A_S/q^2$.
By Cauchy-Schwarz the sum of $|v_k b_k|$ on these groups is at most
\[
 C n^{-1/4}\sum_q q\min\{\sqrt n,A_S/q^2\}^{3/4}
 \lesssim n^{-1/8}\sqrt{A_S},
\]
splitting the geometric sums at $q=n^{-1/4}\sqrt{A_S}$.
Thus $h^2\lesssim n^{-1/4}$. Conditioning on the past and the random
choice of mask as in Theorem~\ref{transition} proves the bound.

Thresholding a fidelity estimate at $1/2$ bounds the testing error
by four times its worst-case mean squared error at $c=\pm1$.
Both testing bounds therefore apply at any fixed RMSE below $1/4$.

\subsection{The parity bound}
Let $\mathcal R_{\rm par}$ denote the minimax mean squared error in
$F_c$ over adaptive parity protocols and estimators using $N$ copies.
For the parity rate in Theorem~\ref{compare}, take $n\ge16$ and put $b_*=(1+e^{-n/4})/2$ and
\[
 J_n=\max\left\{\frac{4M_n(e^{1/2}/2)^n}{1-e^{-n/4}},
 \frac{M_n}{1-(b_*+\sqrt{M_n})^2}\right\}.
\]
For $a\ne 0$ and the mask estimator $\widehat F=(1+\gamma\widehat c)/2$
with $\gamma=NI/(1+NI)$, we have
\begin{equation}\label{risk}
 \mathcal R_{\rm par}\ge\frac{1}{4(\pi^2+NJ_n)},\qquad
 \sup_c\E_c(\widehat F-F_c)^2\le\frac{1}{4(1+NI)} .
\end{equation}

\begin{proof}[Parity part of Theorem~\ref{compare}]
For $u=\bar\beta=\sqrt t\,e^{i\theta}$ the mean of $A(\beta)$ is
$m+c\Delta$. The matrix elements of $D(2\beta)\Pi$ give
\[
 m=\tfrac12 e^{-2t}\big[1+(-1)^n L_n(4t)\big],\qquad
 \Delta=\sqrt{D_n(t)}\cos(n\theta),\qquad
 D_n(t)=e^{-4t}(4t)^n/n!\le M_n .
\]
For $t>0$ the Fisher information per copy is
$\Delta^2/[1-(m+c\Delta)^2]$. Unitarity gives
$|m|\le(1+e^{-2t})/2$, hence $|m|\le b_*$ for $t\ge n/8$.
For $0<t\le n/8$, both $\sqrt{D_n(t)}/(1-e^{-2t})$ and
$D_n(t)/(1-e^{-2t})$ increase, by logarithmic differentiation
and $2/(e^{2t}-1)\le1/t$. At $n/8$ we have
$D_n(n/8)=M_n(e^{1/2}/2)^n$, so the first ratio is at most $1/4$
for $n\ge16$ by $M_n\le(2\pi n)^{-1/2}$. Thus
$1-|m+c\Delta|\ge(1-e^{-2t})/4$. The two ranges give the
uniform bound $J_n$. At $t=0$ the law is independent of $c$. For $t>0$ the endpoint
Bernoulli laws satisfy $h^2\le\Delta^2/(1-m^2)\le J_n$.
The same testing argument therefore gives the parity lower
bound for every fixed $\delta<1/4$.

Each conditional score has conditional mean zero. Their variances
therefore add, and the information in the adaptive record is at most
$NJ_n$. Apply the van Trees inequality~\cite{vanTrees} with prior
density $\cos^2(\pi c/2)$ on $[-1,1]$. The prior vanishes at the
endpoints and has information $\pi^2$. Since $F_c'=1/2$, the Bayes
risk of any estimator is at least $1/[4(\pi^2+NJ_n)]$.

For the mask, the squared bias plus variance of $\widehat F$ is at
most $[(1-\gamma)^2+\gamma^2/(NI)]/4$, which gives \eqref{risk}.
For parity, $u=\sqrt n/2$ gives $\Delta^2=M_n$ and variance at most
$1/(4NM_n)$ for the unbiased fidelity estimate. The copy bounds follow
from $M_n\asymp J_n\asymp n^{-1/2}$ and the estimates in Appendices~\ref{app:shifted}--\ref{app:binarylower}.
\end{proof}

\subsection{A finite bound for 64 photons}\label{app:64}
For $n=64$ we sharpen the information bound for intermediate displacements.
Put $x=4t$, $y=e^{-x/2}L_{64}(x)$ and $p=129/(2x)-1/4$.
The Laguerre equation gives $y''+y'/x+py=0$. Thus for $32\le x\le128$
\[
 E=y^2+(y')^2/p,\qquad
 E'=-\frac{129-x}{2x^2p^2}(y')^2\le0.
\]
Substitution of $L_{64}(x)=\sum_{j=0}^{64}\binom{64}{j}(-x)^j/j!$
gives $E(32)<0.087^2$. Hence $|m|\le(0.087+e^{-16})/2$ on this
interval, and the information per copy is at most
\[
 \frac{M_{64}}{1-[(0.087+e^{-16})/2+\sqrt{M_{64}}]^2}<0.05362 .
\]
For $x<32$ the small-displacement bound above is below $10^{-5}$.
For $x>128$, $D_{64}(t)\le M_{64}(2/e)^{64}$ and $|m|\le b_*$,
again giving information below $10^{-5}$. Taking $0.05362$ in place
of $J_{64}$ in \eqref{risk}, the minimax parity RMSE at $N=1000$
exceeds $0.06274$.

\subsection{Proof of the Wigner risk identity}\label{app:bridge}
For $\norm V>0$, project $\widehat W$ onto the segment by clipping
$\langle\widehat W-U,V\rangle/\norm V^2$ to $[-1,1]$. The resulting
coefficient $\widehat c$ satisfies
$4\norm V^2[(1+\widehat c)/2-F_c]^2\le\norm{\widehat W-W_c}^2$.
Conversely the decoder in Sec.~\ref{sec:bridge} gives equality for any
$\widehat F$, and clipping it to $[0,1]$ cannot increase loss.
Both constructions preserve the protocol. Taking worst cases and
infima proves the identity. If $V$ vanishes at all test sites, $U$
is exact there. In the full plane the Wigner isometry
(Appendix~\ref{app:comb}) gives $\norm V_W^2=1/2$ from the two
matrix entries $1/2$ connecting $\ket0$ and $\ket n$.

\Needspace{8\baselineskip}
\section{Proofs of Theorems~\ref{thm:witness} and~\ref{thm:plane}}\label{app:plane}
\subsection{Optimal fidelity witness}
\begin{proof}[Proof of Theorem~\ref{thm:witness}]
To separate the change in population from rotations of the target,
take $\rho\ne P$ and set $t=1-F_P(\rho)$, $S=Q\rho Q/t$ and
$v=Q\rho\xi/t$. Then $\rho-P=t(S-P+\xi v^*+v\xi^*)$.
Projecting away $T$ gives the lower bound on $g_*$ in \eqref{eq:sharp}.
Conversely, for $S$ positive definite on $\xi^\perp$ choose $v$ to
cancel the $T$ component of $\mathcal A(S-P)$. The resulting block
matrix $\rho$ is positive for small $t>0$ since its Schur complement
is $tS-t^2vv^*/(1-t)$. For singular $S$, use
$S_\varepsilon=(1-\varepsilon)S+\varepsilon Q/\Tr Q$ and choose
$t_\varepsilon>0$ separately for each $S_\varepsilon$. The projected
norms converge as $\varepsilon\downarrow0$, proving equality of
the infima even if no $\rho\ne P$ attains the ratio.

For $h\in T^\perp$ of norm at most one, the minimum inner product
with $h$ over $\Pi_T^\perp\mathcal A(P-\mathcal D_Q)$ cannot exceed
the distance of this compact convex set from zero. By convexity,
equality holds when $h$ is the normalized nearest point, or $h=0$
if the distance vanishes. Testing the cross term with $v$ and $iv$
shows that $h\perp T$ exactly when $QH\xi=0$. Maximizing $\Tr(HS)$
over $\mathcal D_Q$ gives the largest eigenvalue of $H$ on
$\xi^\perp$, as in \eqref{eq:sharp}.
\end{proof}

\subsection{Proof of Theorem~\ref{thm:plane}}
\emph{Uniqueness of the target.}
Suppose $a_\rho=a_P$. Since $a_P(0,0)=(-1)^{n+m}$, the support
of $\rho$ lies in the corresponding joint-parity eigenspace.
Thus $a_\rho$ equals this sign times the characteristic function
of the joint momentum distribution evaluated at $-2\sqrt2(x,y)$. At finite cutoff each eigenvector with
positive weight $\lambda_j$ has momentum wave function
$e^{-(u^2+v^2)/2}q_j(u,v)$ for a polynomial $q_j$. Equality of the
distributions gives
\[
 \sum_j\lambda_j |q_j(u,v)|^2
   =C H_n(u)^2 H_m(v)^2
\]
with $C>0$ and the physicists' Hermite polynomials $H_j$.
Their zeros are real and simple. Each $q_j$ vanishes on every
vertical and horizontal zero line and is divisible by $H_nH_m$.
After division every quotient is a bounded polynomial on $\R^2$,
hence constant. Thus $\rho=P$.

\emph{Fidelity to a given number state.}
Two states can agree on the plane and differ in target population.
Let $u_j$ be the real normalized Hermite function in momentum space, with $u_{-1}=0$. Then
$p u_j=\sqrt{j/2}\,u_{j-1}+\sqrt{(j+1)/2}\,u_{j+1}$.
For $d\ge3$ suppose $n\le d-2$, exchanging modes if necessary. Choose $\ell\in\{0,\ldots,d-2\}$ with
$|\ell-n|=1$ and any $b\ne m$ in the cutoff.
With $r=\max(n,\ell)$ set
\[
 h_\pm=(u_m\pm u_b)/\sqrt2,\quad
 g=(u_n\otimes h_++u_\ell\otimes h_-)/\sqrt2,\quad
 \zeta_\pm=(I\pm p_1/\sqrt r)g/\sqrt2 .
\]
Orthogonality gives $\langle p_1\rangle_g=0$ and
$\langle p_1^2\rangle_g=r$. Both vectors are normalized and in the
cutoff. Since $p_1 A(x,y)=-A(x,y)p_1$, the two scans coincide.
The coefficients of $u_n\otimes u_m$ are
$(1\pm1/\sqrt2)/(2\sqrt2)$, with squared moduli differing by
$1/(2\sqrt2)$. Equal parity means imply equal binary outcome laws at each setting.
Conditioning on earlier outcomes gives identical record distributions
for any adaptive protocol. For two fidelities a distance $\Delta$
apart, the larger mean squared error is at least $\Delta^2/4$.

The highest joint number state is exceptional.
Removing $e^{-2(x^2+y^2)}$ from the scan leaves a polynomial of
degree at most $2d-2$ in each variable
(Appendix~\ref{app:real}). The coefficient of $x^{2d-2}y^{2d-2}$
is $[4^{d-1}/(d-1)!]^2$ times the population of $\ket{d-1,d-1}$.
Interpolation on a product grid of $2d-1$ distinct points per axis
recovers the polynomial and also suffices for the uniqueness argument.
For $d=2$, averaging the signs on each axis separates both
populations per mode by interpolation in $1$ and $4x^2-1$.

\emph{A stronger bound away from the cutoff.}
Recall the normalized momentum product
\[
 G=\frac{p_1p_2}{\sqrt{(n+1/2)(m+1/2)}},\qquad
 p_j=\frac{\hat a_j-\hat a_j^\dagger}{i\sqrt2}.
\]
The Hermite recurrence gives $\langle G^4\rangle_\xi=q(n)q(m)=\mu_4$.
Real displacements commute with both momenta and joint parity
reverses both signs, so $A(x,y)$ commutes with $G$. For $k_*\ge2$
and real $s$ consider the states
\[
 \psi_s=\frac{(I+isG)^2\xi}{\sqrt{Z_s}},\qquad
 \phi_s=\frac{(I+s^2G^2)\xi}{\sqrt{Z_s}},\qquad
 Z_s=1+2s^2+\mu_4s^4 .
\]
Both states lie within the cutoff. The two polynomials have the
same squared modulus on the real axis, so the states give identical scans. Since
$\langle G\rangle_\xi=0$ and $\langle G^2\rangle_\xi=1$, their
fidelities are $(1-s^2)^2/Z_s$ and $(1+s^2)^2/Z_s$, respectively.
At $s^2=\mu_4^{-1/2}$ half the difference is $1/(1+\sqrt{\mu_4})$.
For $\ket{1,1}$ the fidelities $0.05$ and $0.80$ give the RMSE
lower bound $3/8$.

Without a cutoff, $e^{isG}\xi$ has the scan of $P$. Its overlap with
$\xi$ is the characteristic function of a scaled product of independent
momenta with Hermite densities. Conditioning on one momentum gives
an integrable density for the product, so the overlap tends to zero
as $|s|\to\infty$. The two-state bound and the constant estimator
$1/2$ give the claimed minimax value.

For \eqref{orbit}, each application of $G$ raises either index by
at most one. The Taylor vector $w_s$ has first variation $iG\xi$
orthogonal to $\xi$ and of norm one. By commutation the coefficients
through order $k_*$ in
$\langle w_s,(A(x,y)-a_P(x,y)I)w_s\rangle$ vanish.
Odd coefficients vanish as well since $A$ and $G$ have real matrices
in the number basis. The remaining coefficients are uniformly bounded since $\norm{A(x,y)}=1$. Division by $\norm{w_s}^2=1+O(s^2)$ proves \eqref{orbit}.

\subsection{Recovering the populations by phase rotation}
On a symmetric grid rotate each displacement independently by
$\ell\pi/B$, $0\le\ell<B$, with $2B\ge d$. Averaging over signs
and phases eliminates all off-diagonal terms in the two-mode Fock basis.
The resulting mean is
\begin{equation}\label{twirl}
 \sum_{i,j<d}\rho_{ij,ij}\,v_i(x)v_j(y),\qquad
 v_i(x)=(-1)^i e^{-2x^2}L_i(4x^2),
\end{equation}
where $L_i$ is the ordinary Laguerre polynomial.
At $d$ distinct squared radii per mode, polynomial interpolation
recovers every population, including $F_P$. With a fixed design
and cutoff, averaging $N$ copies allocated equally across the settings
gives RMSE $O(N^{-1/2})$. This recovery requires measurements at the $B^2$ phase pairs.

\subsection{A fidelity bound for a finite number of shots}\label{app:hardwarebound}
Let $y_i$ be the mean of $M_0$ independent outcomes $\pm1$ at
setting $i$, with independent samples across settings. Allow a common offset $b$,
attenuation $\kappa$, and a setting-dependent error $e_i$,
\[
 \mu_i=\E y_i=b+\kappa\Tr(A_i\rho)+e_i,\qquad
 0<\kappa\le1,\quad |e_i|\le\delta .
\]
For each of $J$ fixed real weight vectors $h$ with $\sum_i h_i=0$,
put $H=\mathcal A^*h$, $\lambda_h=\lambda_{\max}(H-P)$, and, for
$0<\alpha<1$,
\begin{equation}\label{finite}
 z_h=h^\top y-\norm h_2\sqrt{2\log(J/\alpha)/M_0}-\delta\norm h_1 .
\end{equation}
The zero sum removes the offset. Hoeffding's inequality~\cite{hoe}
and a union bound give $\kappa\Tr(H\rho)\ge z_h$ simultaneously
with probability at least $1-\alpha$. Whenever $z_h>0$,
$H\preceq P+\lambda_h I$ then gives $F_P(\rho)\ge z_h-\lambda_h$.
This affine bound can be positive even at $g_*=0$.

\section{Phase recovery from angular moments}\label{app:moments}
\begin{proof}[Proof of Theorem~\ref{thm:moments}]
Write $D=d-1$ and $u_j=\tilde c_j/\sqrt{j!}$. The polynomial $U(t)=e^tE_0(t)=\sum_j|u_j|^2t^j$ has degree at
most $D$ and $\int_0^\infty e^{-t}U(t)\dd t=1$. Its $D$ samples
fix it up to a multiple of $L(t)=\prod_{i=1}^D(t-t_i)$.
Since the $t_i$ are half-integers, $2^DL(t)$ has odd constant term
and even coefficients in positive degrees. The identity
$\int_0^\infty e^{-t}t^j\dd t=j!$ shows that
$2^D\int_0^\infty e^{-t}L(t)\dd t$ is odd. Thus normalization
determines the missing multiple and hence all moduli.

For the fourth moments put $A_m=\sum_{a+b=m}u_au_b$ and
$B_m=\sum_{a+b=m}ab\,u_au_b$, summing over ordered pairs in
$\{0,\ldots,D\}^2$. Parseval's identity for the squared amplitudes gives
\begin{equation}\label{eq:convolutions}
 P(t):=e^{2t}Q_0(t)=\sum_{m=0}^{2D}|A_m|^2t^m,\qquad
 e^{2t}Q_1(t)=\sum_{m=0}^{2D}|B_m+t(t-m)A_m|^2t^{m-2}.
\end{equation}
Indeed $e^{t/2+i\theta}j_1(z)f=\sum_j(j-t)u_jz^j/\sqrt t$ and
$B_0=B_1=0$. Almost every state has all moduli positive. Fix the global phase
and rotation by requiring $u_0,u_1>0$.

\emph{Local recovery.}
For the first $D-1$ fixed squared radii $t_i$, differentiate
$(P(t_i))_i$ with respect to $\phi_j=\arg u_j$, $2\le j\le D$.
To see that the determinant is not identically zero, take
$u_j=\varepsilon^{j^2}e^{i\phi_j}$,
$\phi_j=\pi j(j-1)/(4D^2)$, before normalization.
The first nonzero term in column $j$ comes from $m=j$. The leading cross term in $|A_j|^2$
pairs $2u_0u_j$ with the product whose indices are closest, $a=\lfloor j/2\rfloor$, $b=j-a$.
After differentiation its contribution is a nonzero constant times
$\varepsilon^{j^2+a^2+b^2}t_i^j$, since $0<\phi_j-\phi_a-\phi_b<\pi$.
For $m>j$, every product involving $u_j$ has exponent at least
$j^2+(m-j)^2$, and every product in $A_m$ has exponent greater than $a^2+b^2$.
After division by the leading power of $\varepsilon$ in each column,
the limiting matrix is Vandermonde up to nonzero row and column factors. Analyticity and the inverse function theorem
give local recovery almost everywhere. The quotient has $d-1$
independent populations and $d-2$ phases. With fewer than $2d-3$
smooth real moments the constant rank theorem gives positive-dimensional
fibers on an open set of maximal rank.

By Fubini's theorem the critical set on the phase torus has
measure zero for almost all moduli. Its image has measure zero
by Sard's theorem. Local inverses
pull this null set back to a null set on the regular locus.
Thus almost every phase vector maps to a regular value, whose
preimage is finite by compactness.

\emph{Separating the candidates.}
Suppose first that both polynomials in \eqref{eq:convolutions} are known.
The coefficient $|A_2|^2=|2u_0u_2+u_1^2|^2$ fixes $u_2$ up to
conjugation. For $3\le j\le D$ assume $u_0,\ldots,u_{j-1}$ known.
Then $L_j=A_j-2u_0u_j$, $M_j=B_{j+1}-2ju_1u_j$ and $B_j$ are known.
For $R=e^{2t}Q_1-\sum_m(t-m)^2|A_m|^2t^m$ we have
\[
 [t^{j-1}]R=|B_{j+1}|^2-2j\Re(B_j\bar A_j)+2\Re(B_{j-1}\bar A_{j-1}).
\]
Since $|u_j|$ is known, $|A_j|^2$ and this coefficient give the real
inner products of $u_j$ with $L_j$ and $u_1M_j-u_0B_j$, respectively.
The determinant of these two directions is a nonzero polynomial in the
preceding real and imaginary parts. To check this, set $u_0=u_1=1$, $u_2=i$. For $j=3$ the directions are $2i$ and $-4-4i$.
For $j\ge4$ take $u_{j-1}=T$ real and all other unspecified entries
zero. The directions are $2T+O(1)$ and $(j-1)(4i-2)T+O(1)$ as
$T\to\infty$. Normalization preserves independence. This proves the
induction outside a null set.

For almost every state the finite list obtained from the moduli
and the first $d-2$ values of $P$ is independent of $t_d$. Each
inequivalent candidate differs in at least one polynomial, so both
fourth moments can coincide at only finitely many $t_d$.

The set of pairs (state, $t_d$) admitting an inequivalent candidate
is semialgebraic by the Tarski-Seidenberg theorem~\cite{bochnak}.
Indeed \eqref{eq:convolutions} removes the exponential factors, and
the two phase factors range over unit circles. By Fubini's theorem
the set of $t_d$ for which the exceptional states have positive
surface measure is null. It is also semialgebraic, since a
semialgebraic subset of the sphere has positive measure exactly
when it contains an open spherical cap. A null semialgebraic subset
of the line is finite. Since the fixed squared radii are rational
and the equations have algebraic coefficients, each exceptional
$t_d$ is algebraic. Thus any positive transcendental $t_d$ suffices.
\end{proof}

\emph{Why five levels are necessary.}
For $d\le4$ at most two unordered pairs satisfy $a+b=m$ for each $m$.
The moduli and $|A_m|^2$ therefore determine the only possible
cross term $\Re(u_a u_b\overline{u_c u_e})$ with $a+b=c+e=m$.
The derivative multiplies each product by the real factor
$(a-t)(b-t)$, so $E_0,Q_0$ on all circles already determine $Q_1$.
At $d=5$ the pairs $(0,4),(1,3),(2,2)$ first occur together.
In \eqref{eq:distinguish} the contributions of $(0,4)$ and $(2,2)$
cancel in $A_4$ but have different derivative weights. Only $m=4$
contributes to the difference in \eqref{eq:convolutions}, with
$20A_4=\pm2\sqrt{5/3}$ and
$20B_4=\pm6\sqrt{5/3}-4$.
Varying $u_1>0$ and choosing $u_3$ with either sign and
$6u_3^2=\sum_{j\ne3}j!|u_j|^2$ before normalization gives a
continuous family of orthogonal pairs with the same cancellation.

\section{Projection errors for grid states}\label{app:comb}

To compute the projection errors in Theorem~\ref{thm:comb},
we express the inner products of the interference terms as traces.
For an operator $A$ with square-integrable kernel $K_A$, we replace
$f(x+y/2)\overline{g(x-y/2)}$ in the cross Wigner function of
Sec.~\ref{sec:form} by $K_A(x+y/2,x-y/2)$. Plancherel's identity
in $y$ and the unit Jacobian of the change of variables
$(x,y)\mapsto(x+y/2,x-y/2)$ give
\[
 \frac\pi2\int_{\R^2}\overline{W_A(x,p)}W_B(x,p)\,\dd x\,\dd p
   =\Tr(A^\dagger B).
\]
The orthogonal projection onto $\mathcal E$ averages a real field
with its reflection in $p$. For $W_\psi$ the corresponding operator
is $(P_\psi+P_{\bar\psi})/2$, where $P_\psi=\ket\psi\bra\psi$.
Since $\Tr(P_\psi P_{\bar\psi})=|\langle\psi,\bar\psi\rangle|^2$,
the squared norm of $(P_\psi-P_{\bar\psi})/2$ gives
\eqref{eq:reflection}. If $\psi$ is even in position, the projected
field is even in both coordinates.

For any density operator $\rho$ real in the position basis,
$\Tr(\rho P_\psi)=\Tr[\rho(P_\psi+P_{\bar\psi})/2]$.
The average has largest eigenvalue $(1+|\langle\psi,\bar\psi\rangle|)/2$.
A real eigenvector therefore attains the maximum fidelity to $\psi$ over all such $\rho$.

\begin{proof}[Proof of Theorem~\ref{thm:comb}]
The diagonal part $(|a|^2W_u+|b|^2W_v)/N$ belongs to
$\mathcal C\cap\mathcal E$. By \eqref{eq:comb}, the two interference
fields $R$ and $I$ belong to $\mathcal F$ and involve only odd
indices $m$. They correspond to the operators
$\ket u\bra v+\ket v\bra u$ and $i(\ket u\bra v-\ket v\bra u)$,
respectively. The norm identity gives
\[
 \norm R_W^2=2(1+s^2),\qquad \norm I_W^2=2(1-s^2).
\]

The translates $G_m$ and their first derivatives are linearly
independent. Multiplying a linear relation by $e^{x^2/\sigma^2}$
gives a sum of exponentials $e^{2mhx/\sigma^2}$ with affine
coefficients. Divide by the exponential with the largest exponent
and let $x\to+\infty$. The corresponding affine coefficient must
vanish, and induction eliminates the rest. The same
argument for the packets $g_j$ gives $|s|<1$ because the two sums
have disjoint index sets. Thus $R$ and $I$ are nonzero. Linear independence in $x$ for almost every $p$ therefore
excludes both fields from $\mathcal C$.
This space is closed since the span in $x$ is finite dimensional,
so $\kappa_R,\kappa_I>0$.

Projection onto either lattice acts only in $x$ and commutes with
reflection in $p$. The residuals of $rR$ and $tI$ are therefore
orthogonal. On $\mathcal C$ they contribute $\kappa_Rr^2$ and
$\kappa_It^2$, and on $\mathcal F$ both vanish. Imposing even
symmetry leaves the first contribution unchanged and replaces the
second by $t^2\norm I_W^2$ on both lattices.
\end{proof}

\section{Finite designs and numerical checks}\label{app:finite}
\subsection{Two displacements}
To select the binary readout in Fig.~\ref{fig:counts}, we take
$n=4\operatorname{round}(2^{2+j/4})$, $j=0,\ldots,32$, and search
over $t=\ell n/1000$, $170\le\ell\le480$.
At each $t$ we rank the counts through $\lceil0.58n\rceil$ by the
likelihood ratio at the two endpoints. We consider each initial
segment of the ascending and descending lists as a candidate set
$\mathcal S$ and record $\mathbf 1_{\{k\in\mathcal S\}}$. We select
the set that maximizes the squared Hellinger distance between the two
binary laws.
To verify the probabilities we use the recurrence
\[
 b_{-1}=0,\quad b_0=e^{-t/2}t^{n/2}/\sqrt{n!},\quad
 \sqrt{k+1}\,b_{k+1}=(n-k-t)b_k/\sqrt t-\sqrt k\,b_{k-1}.
\]
obtained from the displaced number operator. Outward rounding in
interval arithmetic separates the bounds at every tested $n$ from
20 to 4096. At $n=64$, independent rational bounds on the exponential
and square root place the probabilities in $(0.462918,0.462919)$
and $(0.038726,0.038727)$.

This search permits counts above $\lfloor n/4\rfloor$.
For the resolution comparison in Sec.~\ref{sec:verify}, we use
all outcomes through $K$ and a single overflow bin. Calculations at
50 and 80 decimal digits agree to the reported precision.

\subsection{Evaluation at large separation}
For Fig.~\ref{fig:scaling}(a,b) we use the three-term recurrence with
power-of-two rescaling. We obtain the overflow probability and its
derivative by complementation. For the full record let $J=\E_0 X^3$
with $X$ as in Appendix~\ref{app:shifted}. The exact variance of
$(1+\bar X/I)/2$ is $(I+cJ-c^2I^2)/(4NI^2)$. For Table~\ref{tab:masks}
we maximize this variance by clipping $J/(2I^2)$ to $[-1,1]$. We checked the
score moments with 50-digit arithmetic through $n=65{,}536$
and with two rescaling precisions above that value.

\subsection{A prescribed grid}
We take $18$ equally spaced coordinates per axis, including both endpoints of $[-5,5]$, and $\beta=(x+ip)/\sqrt2$. Let $p_i(c)=b_i+a_i c$ be the probability of outcome $X_i=1$ at site $i$, with $0<p_i(\pm1)<1$. Let $\bar X_i$ be the mean of $M_0$ independent shots at site $i$ and put
\[
 v_i=b_i(1-b_i),\quad I=\sum_i a_i^2/v_i,\quad
 J=\sum_i\frac{a_i^2}{\min_{\sigma=\pm1}p_i(\sigma)(1-p_i(\sigma))}.
\]
Concavity of $p_i(1-p_i)$ in $c$ and the prior used in the proof of Theorem~\ref{compare} give a minimax lower bound $1/[4(\pi^2+M_0J)]$ on mean squared error. For $I>0$ we use
\[
 \widehat F=\frac12\left(1+\frac1I\sum_i\frac{a_i(\bar X_i-b_i)}{v_i}\right).
\]
This estimator is unbiased with variance
\[
 \frac{I+Cc-Dc^2}{4M_0 I^2},\qquad
 C=\sum_i\frac{a_i^3(1-2b_i)}{v_i^2},\qquad D=\sum_i\frac{a_i^4}{v_i^2}.
\]
For each mask the worst case occurs at $C/(2D)$ clipped to
$[-1,1]$. We minimize this maximum over nonempty subsets of
$\{0,\ldots,14\}$ with $\min_i v_i>10^{-23}$ and $I>0$, using
one mask for all sites. For both separations in Table~\ref{tab:fixed}
the maximizing $c$ lies in the interior.

For an independent check write $|\beta|^2=25(u^2+v^2)/578$, where
$u,v$ are odd integers from 1 to 17. All sixteen choices of $n$
are divisible by four, so reflections and permutations reduce the
grid to 45 pairs. We evaluate
$\cos(n\arg\beta)=\Re(u+iv)^n/(u^2+v^2)^{n/2}$ and the count
recurrence with 125-digit interval arithmetic.

\section{Experiments and estimators}\label{app:methods}
\subsection{Real-plane calculations}\label{app:real}
To compare the displacement planes in Fig.~\ref{fig:plane}, we
compute the parity matrix in each mode. For real $x$ and $i\ge j$,
\[
 [A(x)]_{ij}=(-1)^je^{-2x^2}\sqrt{j!/i!}\,(2x)^{i-j}L_j^{(i-j)}(4x^2).
\]
Here $L_j^{(i-j)}$ is the associated Laguerre polynomial. For complex
$x$ we replace $x^2$ by $|x|^2$ in the exponential and the polynomial
argument, leaving $(2x)^{i-j}$ unchanged. Hermitian symmetry gives
the upper triangle. We take the tensor product for two modes.

To compute the slopes near zero in Fig.~\ref{fig:plane}(a), we use
the numerator polynomial from the proof of Theorem~\ref{thm:plane}
to avoid subtracting nearly equal signals. We verify that the
lower coefficients vanish before setting them to zero. The polynomial
and direct contraction agree to within $10^{-12}$ in absolute error.

For Fig.~\ref{fig:plane}(b) let $Z_{(x,y),(i,j)}=v_i(x)v_j(y)$ with
$v_i$ from \eqref{twirl}. We apply the same weights to both acquisitions,
using the minimum-norm solution of $Z^\top h=e_{nm}$, $\sum h_i=0$,
where $e_{nm}$ selects the target population. For $B^2$ planes,
true means $\mu_{i\ell}$ and $297/B^2$ shots per site per plane,
the variance is $\sum_i h_i^2(1-B^{-2}\sum_\ell\mu_{i\ell}^2)/297$.
We add the squared bias and take the square root, computing all means
on the constructed pure states.

At $d=6$ the minimum-norm zero-sum weights satisfying
$h^\top(Z_{nm}-Z_{ij})\ge1$ for all other columns have norms
$0.1734$ and $0.1958$. Independent cycling of the three directions
$0,\pi/3,2\pi/3$ gives a unit gap in the full 36-dimensional space.
The off-diagonal residuals fall from $0.6013$ and $0.5123$ on the
real plane to below $10^{-12}$.

\subsection{Fidelity bounds from the trapped-ion measurements}
We sort the \texttt{fock\_wigner} records~\cite{iondata} by displacement
and shot index and infer joint motional parity from fluorescence counts
(Appendix~\ref{app:ion}). For each target $P$, cutoff $d=3,4,5,6,8,10,12$
and nominal multiplier $a=0.5,0.75,1$, we choose weights by maximizing
\[
 a h^\top\mathcal A(P)-\lambda_{\max}(\mathcal A^*h-P)
 -\sqrt{2\log(42/0.05)/300}\,\norm h_2
\]
subject to zero sum and evenness in each coordinate. For each $a$
the weights in \eqref{finite} depend only on the target, geometry
and shot count. By symmetry we can restrict each axis to the constant
and the $d$ even Laguerre functions. The solver reported reduced
accuracy at several large cutoffs. For every weight vector returned,
we therefore recompute $\lambda_{\max}$ on the full compressed space
and add $10^{-9}$ for numerical slack before applying \eqref{finite}.

For each target and cutoff, Table~\ref{tab:bounds} reports the largest
nonnegative bound over the three choices of $a$, rounded down.
A vector with $z_h\le0$ contributes zero. The confidence level accounts
for shot noise assuming a common prepared state supported in the stated
space, independent shots, the prescribed displacements and the stated
readout model. Varying the cutoff tests sensitivity to the support
assumption.

\subsection{The SB Wigner estimator}\label{app:field}
For $U=\cB_2 W_\rho$ on $\C^2$, define
\[
 J_0U=e^{-|z|^2/2}U,\qquad
 J_jU=e^{-|z|^2/2}(\partial_{z_j}-\bar z_j)U,\quad j=1,2.
\]
We integrate $|J_0U|^2+\tau\sum_{j=1}^2|J_jU|^2$ against
$e^{-(1/q-1)|z|^2}\dd V/[\pi^2 q^2(1+2\tau q)]$,
where $\dd V$ is volume on $\C^2$, $0<q<1$ and $\tau\ge0$.
Independent rotations of the coordinates make the monomials orthogonal.
For a monomial of degree $k$ in one coordinate, the corresponding
covariant derivative multiplies the Gaussian
integral by $k/q-2k+(k+1)q$, giving \eqref{eq:weights} for the squared
norm at degree $r=\nu_1+\nu_2$. We use $q=0.75$ unless specified otherwise. With $H_j$ the physicists' Hermite polynomial, set
\[
 \phi_j(x)=(2a/\pi)^{1/4}\frac{e^{-a x^2}H_j(\sqrt{2a}x)}{\sqrt{2^j j!}}.
\]
We form $X$ from tensor products of the $\phi_j$ up to total degree
$r\le m$, scaling each column by $\sqrt{w_r}$. In the unconstrained
fit with $p$ columns, the ridge coefficient $\lambda\Tr(X^\top X)/p$
makes predictions invariant to common rescaling of the columns.

For the ion scans we set $a=2$ in displacement coordinates, center the columns and fit an unpenalized intercept. Reflection symmetry restricts both indices to even integers. Fivefold validation assigns all reflections of a point to the same fold and minimizes squared error on the input sites over $m=4,6,8,10,12,16$ and $\lambda=10^{-4},10^{-3},10^{-2},10^{-1},1$. The selected pairs $(m,\lambda)$ are $(10,0.1)$ and $(12,0.1)$ on the two scans.

For the unit-integral expansions in Tables~\ref{tab:ahmed}
and~\ref{tab:disk}, let $b$ contain the column integrals in
$\dd^2\beta=\dd x\,\dd p/2$, $c_0=b/(b^\top b)$ and
$A=X(I-c_0 b^\top)$. We use $\tau=1$ and regress $Y-Xc_0$
on $A$ with ridge penalty $\alpha\lambda_{\max}(A^\top A)$.
The expansion with coefficients $c_0+(I-c_0 b^\top)u$ integrates to
one for every $u$. Leave-one-out RMSE on the input
sites selects $\alpha$ from 75 geometrically spaced points in
$[10^{-6},0.5]$ at $(m,a,q)=(60,3.5,0.975)$ or 18 in
$[5\times10^{-6},0.1]$ for the lower degrees.

\subsection{Single-mode reconstruction}
In Table~\ref{tab:snap} the displayed disk consists of sites $(i-40)^2+(j-40)^2\le1354$, starting at zero. Input sites are $(3i,3j)$ with $(i-13)^2+(j-13)^2\le137$. We verified the input and reference colors against the public arrays in \cite{data}. The original training mask in \cite{tang} may include sites outside the visible disk. In oscillator coordinates $\sqrt2(\Re\beta,\Im\beta)$ the SB Wigner estimator uses $(a,m,\lambda)=(0.70795,10,10^{-1.5})$ without centering or a separate intercept.

The local implicit network follows \cite[Appendix IX E]{tang}, with encoder widths $64,128,256,256$, two 32-unit coordinate layers and decoder widths 128 and 64. We use Adam for 80 epochs on spline-resampled training pairs. We average registered predictions over grids of side length 20 through 25. A second variant adds a skip connection with bilinear interpolation. Our implementation of QST-WFlow \cite{dugan} uses a weighted difference of two normalizing flows, five layers of width 30, 1,000 updates, and two Runge-Kutta steps during training and twelve at evaluation. The sparse network and flow fits use seeds 11, 12 and 13.

For Table~\ref{tab:disk} we enumerate sites or nonempty $7\times7$
tiles in row-major order starting at zero. PCG64 permutes their
indices with seeds 271301 and 271302, respectively. The permuted
index modulo five specifies the fold. The table uses fold zero and
flow seed 11.

\subsection{State encoder and decoder}\label{app:decoder}
For the SNAP measurements we form the matrix $B$ in \eqref{eq:gram} with 28 levels, $65^2$ virtual probes over $[-3,3]^2$, $s=0.26$ and $\epsilon=0.03$. We fit a positive semidefinite trace-one state $\rho_1$ on each candidate subspace by least squares. We adjust the eigenvalues by
$\rho_\eta=\rho_1^\eta/\Tr(\rho_1^\eta)$ and evaluate $W_{\rho_\eta}$.
We average out-of-fold predictions over three fivefold partitions and choose dimension $6,8,10,12$ or $16$ by MAE at $\eta=1$. Among powers $1,1.005,\ldots,1.5$ that increase neither MAE nor RMSE by more than $5\%$ relative to $\eta=1$, we choose the one giving the slope closest to unity on the input sites. For the 437 inputs this selects dimension 10 and $\eta=1.135$.

For the simulated circuits in Sec.~\ref{sec:setup}, write $W_i^{\rm obs}=(2/\pi)y_i$ for the measured Wigner values and $\mathcal W_i=(2/\pi)A_i$ for the compressed observables in the same units. We use a virtual grid of side 49 in the same oscillator window as the data, with $s=0.28$ and $\epsilon=0$. We initialize with the leading eigenvector of $\sum_i y_iA_i$. In each successive subspace we minimize locally
$\sum_i(b^*\mathcal W_i b-W_i^{\rm obs})^2+(\norm b^2-1)^2$,
starting from the projection of the preceding estimate and normalizing the minimizer. For exact data the dimensions are $10,20,30$. For $W_i=\Tr(\rho\mathcal W_i)$, the even-parity probability
is $1/2+\pi W_i/4$. With $M_0$ shots per site, we choose $d'\in\{6,10,16,22,30\}$ to minimize the squared data residual plus $2(2/\pi)^2(2d'-2)/M_0$. The controls omit the derivative term or use the lowest $d'$ Fock states directly. Generation and shot seeds are $20261218$ and $79421+M_0$.

We solve the minimization in \eqref{eq:sharp} by accelerated projected gradient on the squared norm over $\mathcal D_Q$. The normalized projected residual gives the dual vector $h$. To construct a competing state, we replace the last iterate by $S_\epsilon=(1-10^{-6})S+10^{-6}Q/29$, solve for $v$ as in Appendix~\ref{app:plane}, and use $t=1/[2(1+v^*S_\epsilon^{-1}v)]$ with inverse on $\xi^\perp$. We compute the ratio from the resulting direction to avoid subtraction of nearly equal numbers.

\subsection{Confidence bounds for reconstructed states}\label{app:cert}
Take $m=324$ settings with $M$ independent shots each. In this
calculation $y$ and $\mathcal A$ are both in Wigner units.
Set $Z=y-\mathcal A(\rho)$ and $b=2/\pi$.
Hoeffding's lemma gives $\mathbb E e^{u^T Z}\le
e^{b^2\|u\|^2/(2M)}$. Averaging over $u\sim
N(0,2\lambda M I/b^2)$ bounds the moment generating function of
$M\|Z\|^2/b^2$ by $(1-2\lambda)^{-m/2}$ for $0<\lambda<1/2$.
A Chernoff bound with $\lambda=\sqrt t/(\sqrt m+2\sqrt t)$ gives
$\eta=b\sqrt{(m+2\sqrt{mt}+2t)/M}$ in \eqref{eq:posterior} with
failure probability at most $e^{-t}$.

To split the sample at each site, we drew the number of even outcomes
in the first 1,000 shots from its hypergeometric law conditional on
the total observed in 3,000 shots. This reproduces the joint law of two independent
binomial samples. Let $z$ denote the second scan with $R=2{,}000$
shots per site. Conditional on the first scan, $\widehat P$ and a dual vector $h$ with $\norm h_2\le1$ are fixed. Let $g>0$ be the
gap in \eqref{eq:sharp} for this vector at $\widehat P$. The spectral gap inequality and
Hoeffding's bound on $h^T[z-\mathcal A(\rho)]$ give, with
probability at least $1-e^{-t}$,
\begin{equation}\label{eq:postsplit}
 1-F_{\widehat P}(\rho)
 \le \frac{h^T[\mathcal A(\widehat P)-z]+b\sqrt{2t/R}}{g}.
\end{equation}
We used $t=\log(60/0.05)$ for each protocol separately.
In \eqref{eq:posterior} we used a lower bound on $g_*$ equal to the dual
gap minus $2b\sqrt m$ times an upper bound on the distance of $h$
to $T^\perp$. For a full-rank matrix $D$ of tangent columns this
distance is at most $\|D^\top h\|_2/\sigma_{\min}(D)$. The numerical primal and dual values differed by less than $10^{-4}$
for every reconstructed state. We evaluated the dual gap in the full 30-dimensional
space. We added the off-diagonal residual
$\|(I-\widehat P)(\mathcal A^*h)\widehat P\|_{\rm op}$, below
$10^{-12}$ in every case, to the numerator of \eqref{eq:postsplit}.

\subsection{Reconstruction protocols for the QST-CGAN comparisons}\label{app:ahmed}
For the experimental data we draw permutations of the 4,281 sites using PCG64 with seed 20261219. For each prefix we recompute $B$ and reconstruct the state from those sites alone. For each subspace we minimize the squared residual over positive semidefinite matrices of trace one by projected gradient, with at most 800 steps. In Table~\ref{tab:ahmed} the primary estimate uses $d'=16$ and
$\eta=1$. The controls omit the $k=1$ term in \eqref{eq:gram} or use the first 16 Fock states.
For the subsequent calibration we select the dimension and spectral
power separately on each subset and the full disk
(Appendix~\ref{app:decoder}). We compute squared Uhlmann fidelities
to each method's full estimate and to the primary full estimate.

For the simulated cat state we follow the code for Fig.~3(b) in \cite{data}. We exponentiate the displacement generator in 32 levels to form both the even cat state and the coherent projectors. We draw the radius uniformly on $[0,5]$ and the phase independently and uniformly on $[-\pi,\pi]$ (PCG64, seed 20261220). At each displacement the observation is $|\langle\beta|\psi\rangle|^2/\pi$. We use the subspaces in \eqref{eq:gram} with $65^2$ probes on $[-3,3]^2$, $s=0.26$, $\epsilon=0.03$ and dimensions $10,20,32$. Starting with the leading eigenvector of the sum of the measurement operators weighted by the observations, we take up to 25 least squares evaluations in each of the first two subspaces and 60 in the last. The alternative start is the leading eigenvector of the positive semidefinite least squares estimate in 32 levels. We refine this vector in the full space with the same limit of 60 evaluations. Table~\ref{tab:ahmed} reports both starts and the solution with
the smaller squared residual at the input sites.

\subsection{Sparse regression and independent test circuits}\label{app:external}
We implement the real Laguerre and Gabor dictionaries in \cite[Eqs.~(21)--(25), (44)--(48)]{tang}. For Laguerre we take the real lower triangle and the imaginary strict lower triangle of the Wigner measurement matrix at cutoff $4,6,8,10,12,16,20,24$ or $30$. The Gabor window is $e^{-\pi |x|^2}$ in $x=(\Re\beta,\Im\beta)$. Translation indices have sup norm at most $K$ and spacing $a$, frequency indices at most $N$ and spacing $b$, with
\[
 (K,a)\in\{(3,0.75),(4,0.55)\},\qquad
 (N,b)\in\{(1,0.5),(1,0.75),(2,0.4),(2,0.6)\}.
\]
We drop duplicate real atoms. For a design $X$ and $m$ inputs, we minimize $\norm{Xc-y}_2^2/(2m)+\lambda\norm c_1$ without an intercept. The twelve values of $m\lambda/\norm{X^\top y}_\infty$ are geometrically spaced from $0.25$ to $0.002$. Fivefold MAE on the 437 input sites selects cutoff 8 and $(K,a,N,b)=(4,0.55,1,0.5)$, both at fraction $0.007463$.

For the simulated circuits we select the dictionary and penalty by minimizing mean RMSE against the known fields at the cell centers of 60 development circuits at the stated shot budget. We obtain cutoff 12 at fraction $0.043194$ and $(3,0.75,1,0.5)$ at $0.027848$. Some candidates reach the limit of 1,500 coordinate descent iterations in the development search. Refitting the four leading settings in each family with tighter tolerances preserves both choices. Final fits allow 30,000 iterations and have normalized dual gaps below $10^{-6}$. Test circuits and shot records use separate seeds 492781 and 490913. The three pure-state subspace fits use the dimension rule in Appendix~\ref{app:decoder} without further tuning.

For maximum likelihood \cite{ml,bolduc} put $p_i=\tfrac12(1+\Tr(A_i\rho))$ for the ideal parity operator $A_i$. For observed even fractions $r_i$ we minimize
\[
 \ell(\rho)=-\sum_i\{r_i\log p_i+(1-r_i)\log(1-p_i)\}
\]
over $30$-level density matrices. Each accelerated gradient step projects the eigenvalues onto the probability simplex. All 120 fits satisfy $\Tr(\rho\nabla\ell)-\lambda_{\min}(\nabla\ell)<10^{-6}$, an objective gap bound by convexity. The objective can have several minimizers.

\subsection{Uncertainty in paired comparisons}\label{app:uncertainty}
For the ion scans let $f,g$ be predictions fixed by the input records. At $m$ test sites with independent $\pm1$ shots, $M_0$ per site, the difference
\[
 D=m^{-1}\sum_i\{(g_i-y_i)^2-(f_i-y_i)^2\}
\]
has conditional expectation equal to the difference in mean squared errors relative to the true parity expectations. The random part is linear in the shots, since $y_i^2$ cancels. Hoeffding's inequality \cite{hoe} and a union bound give simultaneous half-widths
\[
 \frac{2\norm{f-g}_2}{m}\sqrt{\frac{2\log(2J/0.05)}{M_0}} .
\]
The $J=40$ contrasts cover two scans, four alternatives to the SB Wigner
estimator with derivatives and five grid strides $2,\ldots,6$. We condition
on the inputs of each split separately, then apply the union bound
unconditionally. The intervals account for shot noise for the given
preparation.

For the experimental SNAP scan, we resample nonempty square tiles with replacement 20,000 times and divide each sum of paired absolute-error differences by its resampled site count. Tiles start at index zero and have side 6, 9 or 12. We average errors over initializations before resampling. On a single spatially inhomogeneous map, the resulting percentiles describe sensitivity to regional weighting.

For the circuit comparisons in Secs.~\ref{sec:ablate} and~\ref{sec:verify} we resample each circuit together with its shot record within depth~\cite{efron}, 10,000 times for Figure~\ref{fig:circuits} and 50,000 times for Table~\ref{tab:test}. We report pointwise percentile intervals for mean differences. The two-sided exact sign tests condition on the number of nonzero differences. Under equal win probabilities at each depth, independent signs give a binomial count with probability $1/2$. We apply Holm's step-down correction \cite{holm} to all seven comparisons with the estimator using values and first derivatives.

\section{Regression features and lattice parameters}\label{app:design}
\subsection{Fock penalties and the probability of a single SNAP layer}
Let $p_j=|\tilde c_j|^2$, $b_{0j}(t)=\sqrt{b_j(t)}$,
$b_{1j}(t)=(j-t)b_{0j}(t)/\sqrt t$ and
$N_\ell(t)=\sum_kV_k|b_{\ell k}(t)|^2$ for $t>0$.
The regressor uses the Fock index $j$, $\log M$, $\log V_j$,
$\log(1+p_k/V_k)$ for $j-2\le k\le j+2$, the mean photon number
and the largest population. For $\ell=0,1$ it also uses
$\log(1+E_\ell/N_\ell)$ at $t=i+1/2$ for $i=j,j\pm3$ and
$Q_\ell/(E_\ell^2+10^{-30})$ at $t=j+1/2$.
We clip neighboring indices to $[0,29]$. Together with the
variances, the inputs over all $j$ determine the moments in
\eqref{eq:angular}.

Displacing the vacuum once and applying a SNAP gate gives
Poisson populations satisfying $(j+1)p_{j+1}=\lambda p_j$. To test how
closely the estimated populations follow this recurrence, we average
both sides with Poisson weights. At $s_i=i/4$, $0\le i\le28$, put
$x_i(p)=\sum_{j=0}^{28}b_j(s_i)p_j$ and
$y_i(p)=\sum_{j=0}^{28}b_j(s_i)(j+1)p_{j+1}$, taking $0^0=1$.
Write $x=x(p)$, $y=y(p)$, $X=x(V)$ and $Y=y(V)$. We use
\[
 \lambda=\min\{2.25,x^\top y/(x^\top x)\},\qquad
 z_i=\frac{y_i-\lambda x_i}
 {\sqrt{(\lambda x_i+X_i)(\lambda X_i+Y_i)+Y_i^2}}.
\]
The classifier uses $\log M$, $\lambda$, $z$, its Euclidean norm
and the maximum of $|z_i|$ over each of $i<10$ and $i\ge10$.

We use histogram gradient boosting for both models. The regressor
for $H_j$ and the classifier for $g$ use, respectively, 130 and
100 trees, at most 27 and 12 leaves per tree, minimum leaf sizes
of 90 and 48, learning rates of 0.12 and 0.09 and unit quadratic
penalties. We clip the predictions of the shared regressor to
$H_j\in[0.001,0.999]$. In \eqref{eq:learn} the line search tries
$1,1/2,1/4,1/8$ in order and stops if all four steps increase
the penalized loss. The Poisson fit allows up to six steps with
free phases and $0.001\le\sqrt\lambda\le1.5$.

\subsection{Locating the lattice centers}
The experimental grid has $27^2$ input sites with coordinates
$(k-40)\,0.08\sqrt2$, $k=0,3,\ldots,78$, on each axis.
For angle $\theta$ and translation $(b,c)$ the lattice coordinates are
\[
 (\xi,\eta)=(x\cos\theta+p\sin\theta-b,-x\sin\theta+p\cos\theta-c).
\]
Write $(x_\theta,p_\theta)$ for the rotated coordinates before
translation. To initialize the fit, we vary $\theta$ from
$-25^\circ$ to $25.5^\circ$ in steps of $0.5^\circ$ and compute the Fourier coefficients of $Y^2$
\[
 Z_x=\sum_i Y_i^2 e^{2\pi i x_{\theta,i}/l_x},\qquad
 Z_p=\sum_i Y_i^2 e^{2\pi i p_{\theta,i}/h},
\]
with $l_x=2h$ on the coarse lattice and $h$ on the fine lattice.
We start at the angle maximizing $|Z_x|+|Z_p|$,
$b=l_x\arg Z_x/(2\pi)$, $c=h\arg Z_p/(2\pi)$ and peak width $s_0=0.252$.

Let $A$ be the Gaussian design matrix at the current lattice
parameters. We minimize
\[
      \tfrac12\min_z\{\norm{Az-Y}_2^2+0.003\norm z_2^2\}
\]
over $\theta,b,c,s_0$ in at most 28 L-BFGS-B iterations, with
$|\theta|\le 0.48$ radians, $0.135\le s_0\le 0.40$ and
$|c|\le0.44$. The bound on $|b|$ is $0.80$ on the coarse lattice
and $0.44$ on the fine lattice. We solve the inner problem at each
iterate. Since the derivative with respect to $z$ vanishes at the
minimum, differentiating $A$ alone gives the gradient.

For the SB Wigner estimator we start with centers $(2ih,jh)$,
$|i|\le2$, $|j|\le5$. In each coordinate let $z$ denote the signed
distance from a center in units of $s_0$. The scaled Hermite functions
are $\varphi(z)=e^{-z^2/2}$ and $\gamma z\varphi(z)$ with $\gamma=0.20$.
For each reflected pair of centers we take the sum of the Gaussian
columns and the difference of the derivative columns, each divided
by $\sqrt2$. At zero we use only the Gaussian. The tensor product
has $5\times11=55$ columns, including mixed derivatives.
If \eqref{eq:switch} holds, we reestimate the geometry with centers
$(ih,jh)$, $|i|,|j|\le5$. Each of the 121 centers contributes a
Gaussian and its two scaled first partial derivatives, giving
363 columns at $\gamma=0.12$. In the two least squares fits the
ridge penalties multiply the squared coefficient norms by $0.02$
and $0.05$, respectively.

\emph{Angle and lattice controls.}
To isolate the effect of the lattice angle, we set $\theta=0$ in
both the Fourier initialization and the optimization and reestimate
$b,c,s_0$ with the same coarse basis. In cycle order, the RMSE
differences (fixed minus estimated angle, in $10^{-3}$) are
$(1.5305,0.6375,0.5614,0.3361,0.3988)$ for logical zero and
$(-0.0192,0.6595,0.4197,0.2984,0.4179)$ for logical one.
With predictions $U_0,U_\theta$ fixed, the difference in squared
errors averaged over unsaturated test cells changes by at most
$2h_0\operatorname{mean}|U_0-U_\theta|$ under reference color
rounding. Seven of the ten differences favor angle estimation
throughout these intervals. Applying \eqref{eq:switch} to all
ten scans selects the fine lattice four times and gives mean RMSE $0.026046$, $43.95\%$
below the DNN.

\section{Additional controls and numerical details}\label{sec:refit}
\subsection{Paired tests, cat states and angular moments}\label{app:phase}
For the state and lattice comparisons we report pointwise percentile
intervals from 20,000 paired bootstrap samples within circuit depth
or test distribution~\cite{efron}. For Table~\ref{tab:transfer} we resample
300 records per group with the regressor and classifier fixed.
For Table~\ref{tab:gabl} we resample profiles within each preparation.
The two-sided exact sign tests exclude absolute differences below
$10^{-14}$ as ties. We apply Holm's correction~\cite{holm} to the
21 field comparisons.

\emph{Restart criterion for cat states.}
We restart when
$\frac{M}{324}\sum_i\frac{(y_i-\hat\mu_i)^2}{\max(1-\hat\mu_i^2,0.015)}>1.25$, where
$\hat\mu_i=\hat c^*A_i\hat c$. Starting at $I/30$, we take 100
projected gradient steps on $\frac12\|\mathcal A(\rho)-y\|_2^2$
over density matrices, with step $1/\|\mathcal A\|_{\mathrm{Frob}\to2}^2$.
We use the leading eigenvector of the resulting density matrix
to initialize up to ten steps in
\eqref{eq:learn} with $\omega_j=1.4(j/29)^2$ and a line search.
We choose the state with higher binomial likelihood. On 600 cats the
mean increase in fidelity is $0.00639$ with a paired $95\%$ bootstrap
interval of $[0.00151,0.01241]$.

\emph{Indistinguishability on the measurement grid.}
For the pair of orthogonal cats in Sec.~\ref{sec:transfer}, we
normalize the even and odd subsequences of $\alpha^j/\sqrt{j!}$ for $j<30$.
If $p_i,q_i$ are their even-parity probabilities, the two distributions of the measurement records have affinity
$B=\prod_i(\sqrt{p_iq_i}+\sqrt{(1-p_i)(1-q_i)})^{1000}
\simeq0.9991644$ by \eqref{jet}. Since $P_++P_-\le I$, the two
infidelities of any given estimate sum to at least one. Integrating
over the common part of the laws gives mean infidelity at least
$(1-\sqrt{1-B^2})/2>0.479$.

\emph{Phase sensitivity.}
In Sec.~\ref{sec:phasecontrol} we differentiate the normalized
fourth moments analytically and check the Jacobians by convolution using
\eqref{eq:convolutions} in extended precision. The two $60\times28$
Jacobians have median condition numbers $6.41\times10^9$ for the
vacuum alone and $2.52\times10^3$ with the one-photon amplitude.
At the 30 fixed radii the median smallest singular values for
$\ell=0$ and $\ell=1$ separately are $3.38\times10^{-13}$ and
$7.69\times10^{-10}$. At 55-digit precision
we checked the seven spectra giving the minimum and bracketing the
10th, 50th and 90th percentiles for $\ell=0$.

\emph{Rotation experiment.}
Let $I_{\ell,1}$ denote the first Fourier coefficient of
$|j_\ell(z)f|^2$ with the convention $e^{-i\theta}$. We drew 250
independent SNAP circuits at each depth from one to six and simulated
1,000 parity shots at each of the $18^2$ settings independently for
each state and its $\pi$ rotation. All estimators used the same
measurement records and the same 3,000 independent training circuits.

We varied four inputs to the regression for $H_j$, keeping the leaf
and iteration limits, classifier and likelihood update fixed. The
control used \(\log(1+E_\ell/N_\ell)\) at indices $j\pm6$ for
$\ell=0,1$, clipped to $[0,29]$. The alternative used the real and
imaginary parts of $I_{\ell,1}/E_\ell$ at $t=j+1/2$. To randomize
the angular origin we also multiplied both harmonics at all radii
by $e^{i\phi}$, drawing $\phi$ uniformly on $[0,2\pi)$ for each
record. This gave mean infidelity $0.005307$. For the intervals
in Sec.~\ref{sec:phasecontrol} we resample entire rotation pairs
within depth, conditional on the trained models.

\subsection{Trapped-ion data}\label{app:ion}
Jeon et al.~\cite{jeon,iondata} measured joint parity for $\ket{1,1}$
and $\ket{2,1}$ on $(x,y)\in\{-30,\ldots,30\}^2/12$.
Each scan comprised $61\times61$ settings with 300 shots per setting,
for a total of $2{,}232{,}600$ shots across both scans. We estimate
parity by averaging $1-2\mathbf 1_{\rm bright}$ at each setting.
More than one fluorescence count signals a bright ion and odd joint
motional parity. The spin readout does not resolve individual phonon numbers.

To test reflection symmetry on the real plane, we pair sites related
by reflection across each axis, excluding sites on that axis.
Under equal bright probabilities at a pair of sites, the count at
one site conditional on the total $k$ has the hypergeometric law for
$300$ draws without replacement from $600$ trials with $k$ bright
outcomes. We sum the squared count differences over pairs and use
$10{,}000$ conditional randomizations per axis with a plus-one correction.
The $p$-values for $\ket{1,1}$ are $0.614$ and $0.168$. For $\ket{2,1}$
both are $1/10{,}001$, significant after Bonferroni correction for
four tests. Preparation, displacement and readout errors can each
break reflection symmetry.

The contrast measurements in the archive began after both scans,
so we allow an unknown offset and attenuation in \eqref{finite}.
The scans alone do not bound the population above the cutoff.
Table~\ref{tab:bounds} shows how the fidelity bounds depend on
the assumed cutoff and the allowed systematic error. At
$d=5,6,8,10,12$ the witnesses give no positive lower bound for
either target, even at $\delta=0$.

\begin{table}[!htb]
\caption{Conditional lower bounds on the fidelity $F_P$ for the specified cutoff in each mode. We use $J=42$ weight vectors and a simultaneous one-sided $95\%$ confidence level under the stated measurement model. $\delta$ bounds the systematic error in mean parity at each site. A zero means that these witnesses give no positive bound.}\label{tab:bounds}
\centering\small
\begin{tabular}{@{}lrrrrrr@{}}\toprule
&\multicolumn{3}{c}{$\delta=0$}&\multicolumn{3}{c}{$\delta=0.01$}\\
\cmidrule(lr){2-4}\cmidrule(l){5-7}
Target&$d=3$&$d=4$&$d=5$&$d=3$&$d=4$&$d=5$\\\midrule
$\ket{1,1}$&0.718&0.301&0&0.565&0.184&0\\
$\ket{2,1}$&0.598&0.252&0&0.542&0.168&0\\\bottomrule
\end{tabular}
\end{table}

\emph{Prediction within the measured plane.}
Using every third point along each axis gives 441 input sites and
3,280 test sites per scan. For $\ket{1,1}$ and $\ket{2,1}$, respectively,
the SB Wigner estimator with even Hermite functions and derivative weights ($\tau=1$) gives RMSEs
of $0.05989$ and $0.06214$, close to the estimated shot noise of
$0.05738$ and $0.05748$. Relative to bilinear interpolation, the MSE
reductions in units of $10^{-3}$ are $1.528$ and $1.423$, with
intervals $[1.244,1.812]$ and $[1.107,1.740]$.
Using values alone ($\tau=0$) gives slightly smaller RMSEs of
$0.05985$ and $0.06207$. In units of $10^{-6}$, the differences
$\mathrm{MSE}_{0}-\mathrm{MSE}_{1}$ are $-5.45$ and $-7.92$, with
intervals $[-7.96,-2.93]$ and $[-12.66,-3.17]$. All intervals
account for independent shot noise in these scans at a simultaneous
$95\%$ confidence level over 40 comparisons (Appendix~\ref{app:uncertainty}).

\Needspace{7\baselineskip}
\subsection{Noise, loss and model error}\leavevmode\par\nopagebreak[4]
\subsubsection{Peak width, photon loss and counting noise}
We use the six widths and sampling budgets read from Fig.~6 of
Tang et al.~\cite{tang}. In \eqref{eq:comb} we set $c_j=0$ for odd
$j$ and $c_j=A_\sigma\exp(-\pi\sigma^2j^2/2)$ for even $j$ with
$|j|\le J$. We take $J=4$ for the first three widths in
Table~\ref{tab:widths} and $J=6$ for the other three. The positive
constant $A_\sigma$ normalizes the wave function, including the
packet overlaps $\langle g_j,g_k\rangle=\exp[-\pi(j-k)^2/(4\sigma^2)]$.
Both the input grid and the $128^2$ evaluation grid are uniform on
$[-3,3]^2$ in $(x,p)$ and include the endpoints.

For pure loss at transmissivity $e^{-0.02}$ we convolve the
contracted field with the vacuum Gaussian. On a $13^2$ grid the
largest difference from an independent number-basis calculation
in QuTiP is below $1.35\times10^{-6}$. In \eqref{eq:switch} we
replace 729 by the number of input sites and 1,000 by the number of
shots per site. For exact inputs we use 1,000 in the threshold.

\begin{table}[htbp]
\caption{Grid-state RMSE in units of $10^{-3}$ on the full $128^2$ grid. Clean and Loss use exact Wigner values without and with photon loss, respectively. The last three columns give mean RMSE over ten independent scans without loss at the indicated number of shots per site. Dashes mark cases with exact inputs only.}\label{tab:widths}
\centering\small
\begin{tabular}{@{}crrrrrr@{}}\toprule
$\sigma$&Sites, clean/loss&Clean&Loss&50&1,000&5,000\\\midrule
0.50&324/324&3.39&3.50&22.17&6.05&4.04\\
0.35&625/529&2.15&3.17&14.66&3.74&2.52\\
0.23&961/784&1.95&2.75&10.96&2.88&2.20\\
0.18&1,521/1,089&5.54&2.34&---&---&---\\
0.15&2,025/1,225&19.24&2.24&20.37&19.55&19.32\\
0.11&3,025/1,521&32.23&3.02&32.91&32.36&32.25\\\bottomrule
\end{tabular}
\end{table}

At $\sigma=0.11$, $G(W,W)$ is $0.24589$ without loss and $0.09516$
with loss on this window. The estimated width reaches the lower
limit $0.135$ for the three narrowest noiseless profiles. Replacing
this limit by half the grid spacing in a subsequent calculation
reduced the error at $\sigma=0.11$ from $0.03223$ to $0.00679$.

\subsubsection{Reconstruction from Wigner and Husimi observations}
We use the state families and sample sizes in Fig.~2 of
Dugan et al.~\cite{dugan}. For each state $\psi$ we sample the
Wigner function or the Husimi $Q$ function
$Q(\beta)=|\langle\beta|\psi\rangle|^2/\pi$, where $\ket\beta$
is a coherent state. We evaluate each function exactly in batches
of 100. The first batch is uniform on $[-5.5,5.5]^2$ in displacement
coordinates. For subsequent batches we mix the uniform density in
equal proportions with a density proportional to smoothed absolute
observations on a $48^2$ partition. The least squares weights are the
reciprocals of the sampling densities. We generate the observations
with 120 levels and estimate a pure state using the successive
dimensions 10, 20 and 30.

\begin{table}[htbp]
\caption{Fidelity from exact Wigner ($F_W$) or Husimi ($F_Q$) values.
The budgets count function evaluations per state. For the GKP state,
$(0.3,20)$ gives the Gaussian envelope parameter and the largest
absolute lattice index along either axis of the coherent-state sum.
The last column uses a positive semidefinite initialization examined
after the original Husimi fits.}\label{tab:queries}
\centering\small
\begin{tabular}{@{}lrrrrr@{}}\toprule
State&$W$ queries&$Q$ queries&$F_W$&$F_Q$&$F_Q$ after restart\\\midrule
Even and odd cats, $|\alpha|=2$ &5,000&5,000&1&1&1\\
$\sqrt{17}$ code, $\ket{u_0}$ &5,000&5,000&1&1&1\\
$\ket{10}$ &40,000&5,000&1&0.000034&1\\
Binomial $(5,2)$ &10,000&5,000&1&0.242515&1\\
GKP $(0.3,20)$ &40,000&10,000&0.997025&0.996965&0.996965\\\bottomrule
\end{tabular}
\end{table}

All fidelities from exact Wigner values satisfy $F_W\ge0.9970$ to four decimals. For the GKP state the total probability $0.997032$ in the first 30 levels bounds the fidelity of any estimate in that subspace. For the binomial state the first Husimi fit gives cosine similarity $0.99989$ and state fidelity $0.242515$. The low fidelities for this state and $\ket{10}$ motivated the restart in Table~\ref{tab:queries}.

For the even cat with $|\alpha|=2$, Table~\ref{tab:ahmed} reports a separate Husimi experiment with 100 points drawn according to the sampling law of Ahmed et al.~\cite{data}.

For the five-mode test based on Dugan et al.~\cite[Fig.~4]{dugan},
we use a product of an even cat of amplitude $1.5$, $\ket2$, $\ket{u_0}$,
an even cat of amplitude $i$ and $\ket{u_1}$. Our two Fock superpositions
are $\ket{u_b}=\sqrt{1-p_b}\ket b+\sqrt{p_b}\ket{b+3}$, with
$p_b=(\sqrt{17}-1-2b)/6$ for $b=0,1$. In both multimode examples
we assume a product state and estimate each factor separately.
For five modes we take 16,000 joint $Q$ values per coordinate with
the others fixed at $0.73+0.41i$. The product of the five fidelities
is $0.98211$. For $\ket{u_0}^{\otimes 10}$ we obtain $0.93245$
with the same total of 80,000 evaluations.

\subsection{Resonator reconstruction times}\label{app:cost}
For the 437 inputs in Table~\ref{tab:snap}, median times over
three runs on one logical CPU were $6.23$ s for the calibrated
state with cached geometry and $15.14$ s for the SB Wigner estimator.
Both include model selection and prediction and exclude imports.
\FloatBarrier

\endgroup

\end{document}